\documentclass{revtex4-2}

\usepackage{graphicx}
\usepackage{amsmath}

\usepackage[T2A,T1]{fontenc} 

\newcommand{\Sha}{\mbox{\usefont{T2A}{\rmdefault}{m}{n}\CYRSH}}

\usepackage{booktabs}
\usepackage{multirow}
\usepackage{threeparttable}
\usepackage{makecell}

\begin{document}

\title{Small-angle scattering by ordered mesoporous materials}

\author{Cedric J. Gommes$^{1}$} \email{cedric.gommes@uliege.be}
\author{Ali Haidar$^{1}$}%
\author{Alexandre F. L\'eonard$^{2}$}%

\affiliation{$^1$Department of Chemical Engineering, University of Li\`ege, Li\`ege 4000, Belgium}
\affiliation{$^2$CARPORVISU - Department of Chemical Engineering, University of Li\`ege, Li\`ege 4000, Belgium}

\date{\today}

\begin{abstract}
Ordered mesoporous materials are widely used in small-angle scattering studies because the periodicity of their mesoporous structure leads to sharp scattering peaks, with well-understood structural interpretation. These materials, however, can be structurally more complex than generally acknowledged. Any deviation from geometrical ideality has a specific scattering signature, which carries structural information and can be quantitatively analyzed.

Here, we present a comprehensive multiscale structural model for the small-angle scattering analysis of ordered mesoporous materials, which accounts for the microporous, mesoporous, and large-scale grain structures. The focus is on the contribution of structural disorder to the scattering signal. This holds in particular for the mesopores, which are allowed to be polydispersed and positioned on the nodes of a distorted lattice. Our analysis generalizes existing models, by allowing mesopore sizes and the random components of their positions to be spatially correlated. The presentation follows deductively from the first principles of scattering theory in the Born approximation, and proceeds by progressively increasing the structural complexity and realism of the model. This notably enables us to discuss the underlying assumptions of classical data analysis approaches, which are presented here as particular cases. 

The methods are illustrated with the small-angle x-ray scattering analysis of SBA-15 and SBA-16 mesoporous silica, which are representative of broader classes of materials with two-dimensional and three-dimensional periodicity. The data are analyzed in the light of independent nitrogen sorption characterization of the materials. We notably show that spatially-uncorrelated lattice deformation and mesopore size distribution leads to an unrealistically strong scattering background. Spatially-correlated deformations and sizes, however, reduces the background scattering to the experimentally observed values. They also quantitatively explain the strongly asymmetric shape of the first scattering peak in SBA-16.
\end{abstract}

\maketitle

\section{Introduction}

Ordered Mesoporous Materials (OMMs) are a broad class of nanostructured solids synthesized by a liquid-crystal templating, which are characterized by a regular, periodic arrangement of pores with diameters in the mesopore range, {\it i.e.} from 2 to 50 nanometers \cite{Kresge:1992,Zhao:1998,Ciesla:1999,Ren:2012}. Because of their well-controlled nanostructure, these materials have found numerous applications in catalysis \cite{Munnik:2015}, energy-storage and conversion devices \cite{Li:2016}, separation and adsorption technologies \cite{Zhang:2024}, health care \cite{ValletReg:2022}, among others. 

The properties of OMMs also make them extremely suitable for small-angle scattering studies because pore sizes in the mesopore range match the resolution of most small-angle scattering instruments \cite{Gommes:2021}. Moreover, the long-range order with well-defined geometric patterns - hexagonal, cubic, etc. - gives rise to sharp scattering peaks with a clear structural significance. Ordered mesoporous materials have thus been used for a wide variety of in-situ scattering studies including but not limited to adsorption and capillary condensation \cite{Hofmann:2005}, cavitation \cite{Hofmann:2016}, capillary-induced deformation \cite{Prass:2009}, and the freezing of confined liquids \cite{Erko:2012,Stefanutti:2019}.

Historical models for the small-angle scattering analysis of OMMs focused on the relative amplitudes of the various scattering peaks. This was notably used to infer the actual density profile of the mesopores in dry SBA-15 materials \cite{Imperor:2000} in relation also to their pore sizes \cite{Beurer:2023,Haidar:2024}. Similar data analysis methods were also used to analyze in-situ SAXS measured during the formation of SBA-15 \cite{Flodstrom:2004}, and also to study the nanometer structure of adsorbed liquids in these via in-situ SAXS \cite{Hofmann:2005,Zickler:2006}, also in SBA-16 \cite{Miyasaka:2012}.

More recent modeling efforts endeavored to analyze the complete scattering patterns of OMMs, including both the scattering peaks and the continuous backgrounds. Such models were notably developed to analyze the formation of the SBA-15 structure through in-situ SAXS \cite{Manet:2011}, the spatial distribution of catalytically active phase confined in the pores of SBA-15 \cite{Gommes:2015,Gommes:2016}, or the detailed mesopore size distribution using a Monte Carlo analysis \cite{Tan:2023}. Although these models successfully describe the experimental scattering data, none of them is fully satisfactory because they partially rely on empirical approaches. For example all the mentioned models use an empirical Voigt-like function to describe the scattering peaks. This naturally prevents one from gaining structural insight from the shape of the peaks in experimental scattering patterns. Moreover, empirical terms often reduce the robustness of the overall data analysis because they introduce parameters that are loosely defined from a structural point of view. More importantly, empirical approaches may also lead to inconsistencies because structural characteristics seldom have a unique scattering consequence. This is notoriously the case for size polydispersity, which simultaneously modifies the relative intensity of the scattering peaks and contributes to a continuous background scattering \cite{Pedersen:1997,Forster:2005}. These and similar effects are not always consistently accounted for in existing structural models.

Here, we develop a comprehensive model for the small-angle scattering by ordered mesoporous materials, which aims at quantitatively describing both the peaks and the continuous background contributions to the scattering pattern, in terms of parameters that all have precise structural significance. We proceed in a rigorously deductive way, starting from the general expression of the scattering cross-section as the Fourier transform of a correlation function, and we introduce structural complexity and/or mathematical assumptions one step at a time. Some aspects of the model have already been discussed elsewhere ({\it e.g.} by \cite{Forster:2005} and by \cite{Gommes:2016}), but our discussion is more systematic. This enables us to discuss some scattering effects that have not been analyzed so far, related notably to the spatial correlations of mesopore sizes and of lattice distortion. 

The structure of the paper is the following. The first section, Sec.2, is experimental and is focused on the SBA-15 and SBA-16 mesoporous silica that are used throughout the paper to illustrate the models. A thorough characterization of the materials with nitrogen sorption is presented to provide independent evaluations of the size and volume of the materials' meso- and micro-pores. A classical analysis of the SAXS peaks intensities is also presented to estimate mesopore sizes. The central part of the paper is Sec. 3, which is devoted to the development of a comprehensive model for the SAXS analysis of OMMs. It proceeds in a purely deductive way, starting from the general expression of the scattering cross-section as the Fourier transform of a correlation function, and introducing structural complexity and simplifying assumptions one at a time. The discussion section, Sec. 4, is devoted to the critical analysis of the SAXS of SBA-15 and SBA-16 with the new model, in the light also of the nitrogen sorption data. The paper comes with four appendices, which gather some more technical aspects of the developments.

\section{Experimental Section}

\subsection{Synthesis of the Ordered Mesoporous Materials}
\label{sec:synthesis}

The SBA-15 and SBA-16 materials are synthesized following the classical three-step liquid-crystal templating procedure~\cite{Kresge:1992}. This process involves preparing an aqueous surfactant solution, adding a silica precursor, followed by an aging step, and finally washing and calcining the resulting gel. During the condensation process, silica species assemble around the surfactant micelles, which act as structure-directing templates. The final calcination step removes the organic surfactant by thermal decomposition, leaving behind an ordered mesoporous silica network that is generally thought of as the negative replica of the micellar structure.

The key difference between the two materials lies in the self-assembly behavior of the surfactant template, which determines the final pore geometry. In the case of SBA-15, Pluronic P123 forms cylindrical micelles that direct the formation of cylindrical mesopores arranged in a two-dimensional hexagonal structure (\textit{p6mm})~\cite{Zhao:1998}. In contrast, for SBA-16, Pluronic F127 in the presence of butanol and KCl promotes the formation of spherical micelles, leading to a three-dimensional cubic arrangement (\textit{Im}\={3}\textit{m}) of interconnected spherical pores~\cite{Sakamoto:2000}.

The synthesis of SBA-15 begins with dissolving 3.6 g of the surfactant Pluronic P123 (Sigma-Aldrich) in 115 ml of a 0.8 mol/l aqueous H$_2$SO$_4$ solution. The mixture is stirred at room temperature for 24~h to obtain a homogeneous micellar solution, which is then transferred into a Teflon container. Subsequently, 10 g of the silica precursor tetrakis(2-hydroxyethyl) orthosilicate (EGMS) is added, corresponding to a precursor-to-surfactant molar ratio of 1:0.0165\cite{Cao:2009}. The container is sealed, and the mixture is vigorously stirred for 1~h, followed by static aging at 45 $^\circ$C for 24~h to allow hydrolysis and condensation of the precursor. This step is followed by a hydrothermal treatment at 100~$^\circ$C for 48~h. At this stage, the reaction mixture transforms into a gel. The resulting gel is recovered and washed by centrifugation twice with water and once with ethanol. Finally, the material is calcined in air at 550~$^\circ$C for 6~h to remove the surfactant and obtain the SBA-15 powder.

The synthesis of SBA-16 starts with the preparation of 120~ml of a 2~mol/l HCl solution. To this solution, 2~g of the surfactant Pluronic F-127 (Sigma-Aldrich) and 5~g of potassium chloride (KCl) are added. The mixture is stirred at 38~$^\circ$C for 2~h to ensure complete dissolution and homogenization. Afterward, 6~g of butanol is introduced, and the solution is stirred for an additional 10~min. The resulting mixture is then transferred into Teflon containers, followed by the addition of 8.3~g of tetraethyl orthosilicate (TEOS), corresponding to a precursor-to-surfactant molar ratio of 1:0.004~\cite{Cao:2016}. The reaction mixture is maintained at 38~$^\circ$C for 24~h to allow hydrolysis, followed by a hydrothermal treatment at 100~$^\circ$C for an additional 24~h. After cooling, the formed gel is collected and washed by centrifugation twice with water and once with ethanol. The washed material is dried at 80~$^\circ$C for 6~h and subsequently calcined in air at 550~$^\circ$C for 6~h to remove the organic template, yielding the final SBA-16 material.

\subsection{Characterization}
\label{sec:characterization}

\subsubsection{Microscopy}

\begin{figure}
\centering
\includegraphics[width=7.5cm]{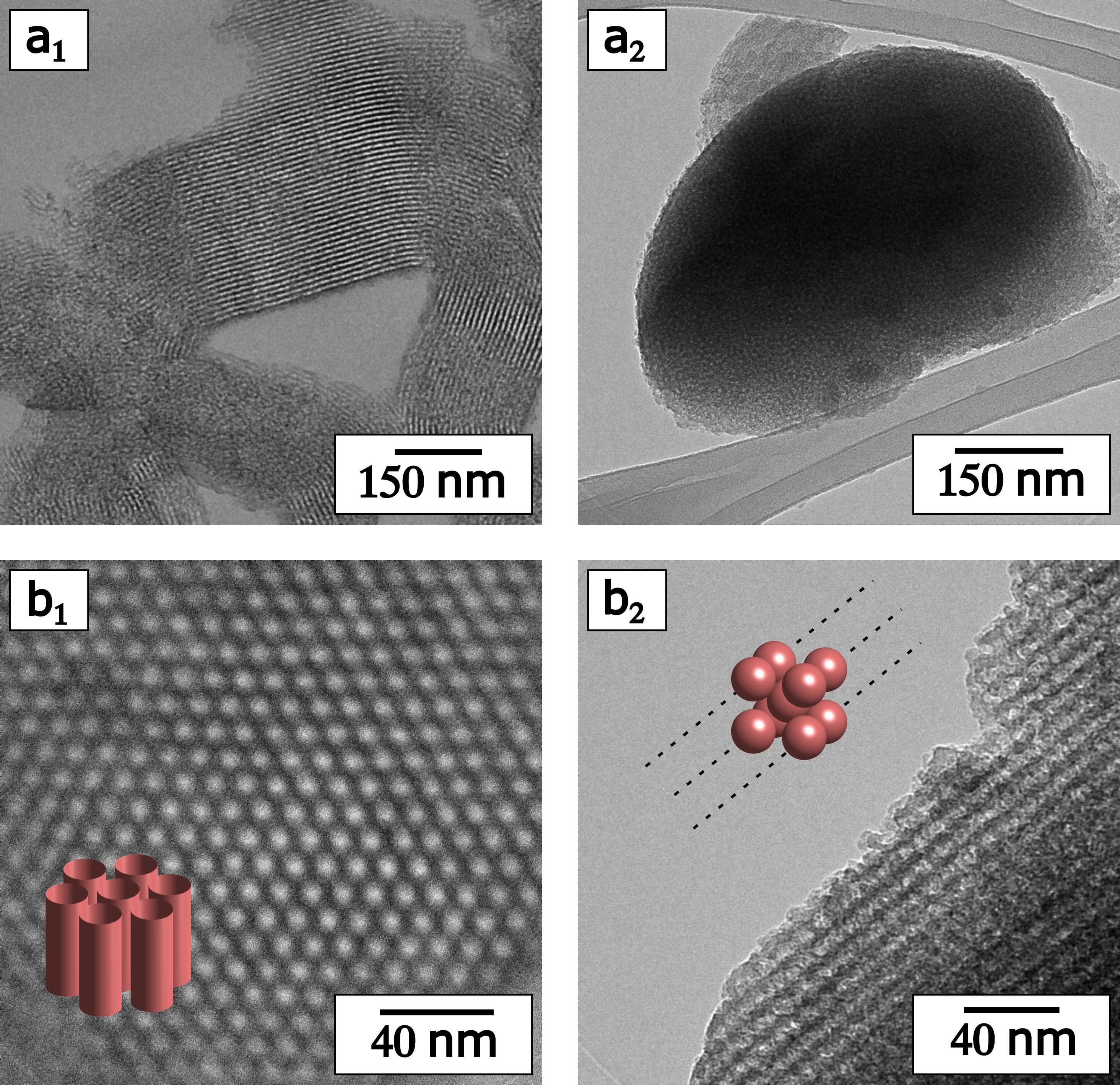}
\caption{Transmission electron microscopy (TEM) images of SBA-15 (a$_1$, b$_1$) and SBA-16 (a$_2$, b$_2$) samples. The top and bottom panels show the large-scale grain morphology and mesoporous structure, respectively. The overlays in b$_1$ and b$_2$ highlight the hexagonal and body-centred cubic mesopore structure.}
\label{fig:TEM}
\end{figure}

The as-synthesized materials consist in a powder made up of millimeter-sized aggregates. The preparation of the samples for electron microscopy consisted in crushing the aggregates in a mortar into a fine powder, and dispersing it in ethanol via sonication. The suspension was let to rest for a few hours and a drop of the supernatant was deposited onto a copper grid (PELCO\textregistered TEM grid, 200 mesh) and evaporated. The grid was then observed on a FEI Tecnai F20–S-TWIN microscope run using an acceleration voltage of 200 kV.

Figure \ref{fig:TEM} displays so-obtained micrographs of the SBA-15 and SBA-16 materials, displaying both the large-scale grains (a$_1$, a$_2$) and the mesopores (b$_1$, b$_2$). In the case of SBA-15, the hexagonal structure of the mesopores is clearly visible. In the case of SBA-16, the projection effects inherent to transmission microscopy make it impossible to unambiguously identify the pore structure. The overlay in Fig. \ref{fig:TEM}b$_2$, however, illustrates how the bright streak in the micrographs can be interpreted in the context of a BCC structure. The BCC structure of SBA-16 is well documented in the literature, and unambiguously confirmed by SAXS. 

The approximate grain size $L_g$, lattice parameter $a$, and mesopore size $d_m$ are reported in Tab. \ref{tab:structure}. In the case of SBA-16, the apparent spacing between neighboring pores $\bar a$ visible in the TEM is converted to lattice spacing via $a = \bar a /\sqrt{2}$, corresponding to the projection shown in Fig. \ref{fig:TEM}b$_2$. These values are marred by large uncertainties, and they contribute to the critical discussion in Sec. \ref{sec:discussion}. 



\begin{table}
\centering
\caption{Structural characteristics obtained from TEM, N$_2$ adsorption and SAXS.
$L_g$ and $L_c$ denote the grain and crystallite sizes, respectively; $a$ is the
mesopore lattice parameter; $\sigma_a$ the Debye--Waller disorder parameter;
$d_m$ the mesopore diameter; $\sigma_m$ its standard deviation;
$\phi_\mu$ the micropore volume fraction in the mesopore wall; and
$d_\mu$ the micropore size.}
\label{tab:structure}

\renewcommand{\arraystretch}{1.15}

\begin{threeparttable}

\begin{tabular}{lllcccccccc}
\toprule

\textbf{Sample} &
\textbf{Method} &
\textbf{Analysis} &
\makecell{$L_g$\\(nm)} &
\makecell{$L_c$\\(nm)} &
\makecell{$a$\\(nm)} &
\makecell{$\sigma_a$\\(nm)} &
\makecell{$\phi_m$ \\ (-)} &
\makecell{$d_m\pm\sigma_m$\\(nm)} &
\makecell{$\phi_\mu$ \\ (-)} &
\makecell{$d_\mu$\\(nm)}\\

\midrule

\multirow{7}{*}{\rotatebox{90}{\textbf{SBA-15}}}

& TEM
&
& $290\pm60$
& --
& $11.1\pm0.7$
& --
& --
& $5.2\pm0.8$
& --
& -- \\

\addlinespace

& N$_2$, DBdB
& Cylindrical pores
& --
& --
& --
& --
& --
& $10\pm1.0$
& --
& -- \\

\addlinespace

& \multirow{2}{*}{SAXS peaks}
& Debye-Waller
& --
& $56\pm3$
& 11.9
& 0.9
& --
& 9.2
& --
& -- \\

&
& Polydispersed
& --
& $56\pm3$
& 11.9
& 0.8
& --
& $9.0\pm0.4$
& --
& -- \\

\addlinespace

& SAXS + N$_2$
& General
& 100
& --
& --
& --
& 0.59
& 5.5\tnote{a} / 9.8\tnote{b}
& 0.21
& 1.5 \\

& SAXS 
& Complete 
& 290
& 290
& 11.9
& 1.2
& --
& $9.0 \pm 0.9$
& 0.21
& 1.5 \\

\midrule

\multirow{7}{*}{\rotatebox{90}{\textbf{SBA-16}}}

& TEM
&
& $540\pm110$
& --
& $13.2\pm1.2$
& --
& --
& $5.4\pm1.0$
& --
& -- \\

\addlinespace

& N$_2$, DBdB
& Spherical pores
& --
& --
& --
& --
& --
& $8.0\pm1.0$
& --
& -- \\

\addlinespace

& \multirow{2}{*}{SAXS peaks}
& Debye-Waller
& --
& $46\pm11$
& 12.7
& 1.1
& --
& 8.2
& --
& -- \\

&
& Polydispersed
& --
& $46\pm11$
& 12.7
& 1.1
& --
& $8.2\pm0.2$
& --
& -- \\

\addlinespace

& SAXS + N$_2$
& General
& 350
& --
& --
& --
& 0.34
& 5.1\tnote{a} / 8.8\tnote{b}
& 0.12
& 1.5 \\

& SAXS 
& Complete
& 5000
& 200
& 12.7
& 1.3
& --
& $7.6\pm0.8$
& 0.12
& 1.5 \\

\bottomrule

\end{tabular}

\begin{tablenotes}[flushleft]
\footnotesize
\item[a] Volume-to-surface ratio; \item[b] Volume-based estimate.
\end{tablenotes}

\end{threeparttable}
\end{table}



\subsubsection{Nitrogen Sorption}
\label{sec:N2}

Nitrogen adsorption and desorption isotherms were measured at 77 K using a Micromeritics ASAP 2420MP volumetric analyzer. Prior to analysis, the samples were outgassed under high vacuum (< $2 \ 10^{-3}$ mmHg) for 5~h at ambient temperature, followed by an additional 5~h at 270~$^\circ$C.  

\begin{figure}
\centering
 \includegraphics[width=8cm]{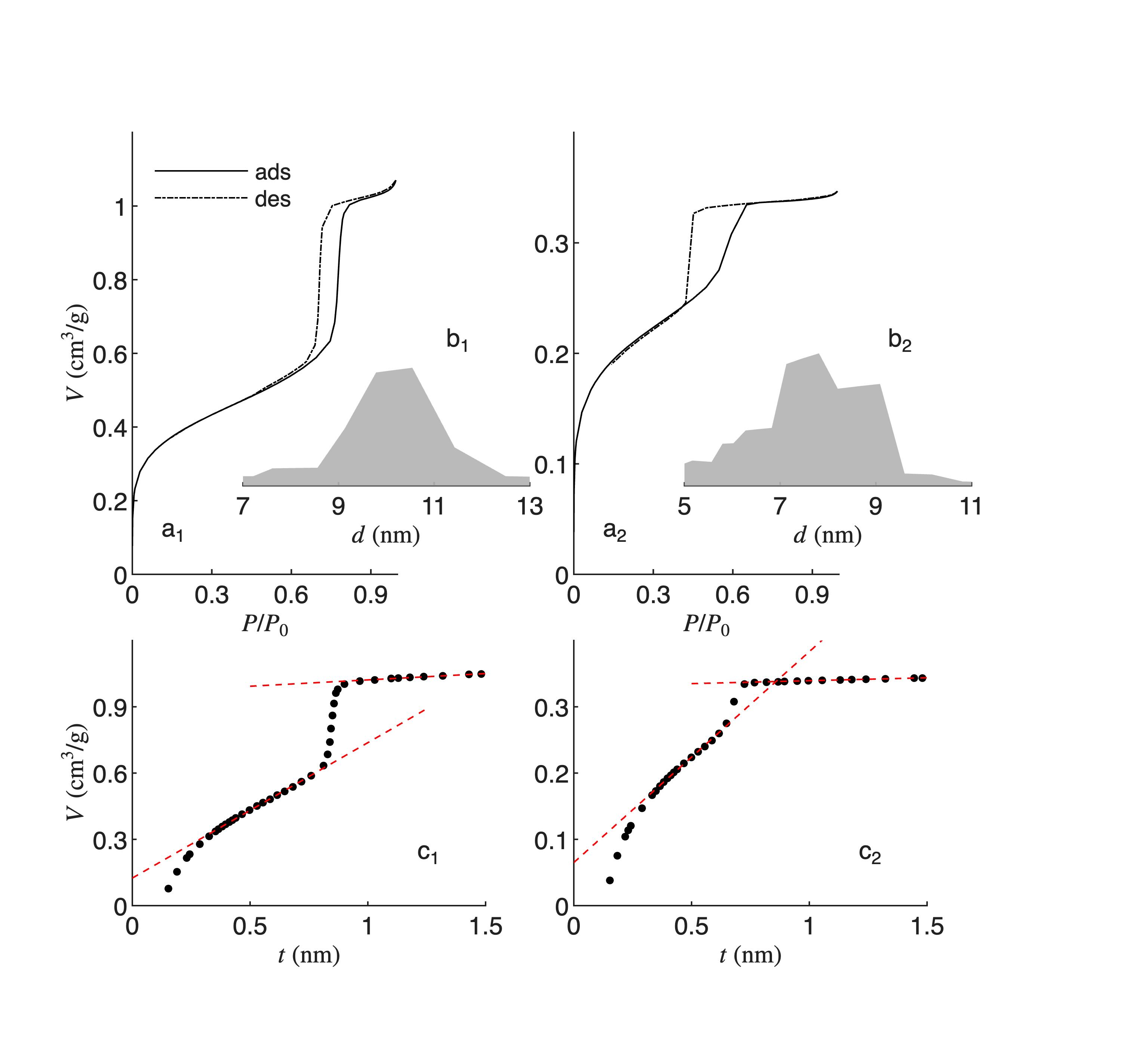}
 \caption{Nitrogen adsorption and desorption isotherms at 77 K of SBA-15 (a$_1$) and of SBA-16 (a$_2$), with their corresponding mesopore size distributions (b$_1$ and b$_2$), and their $t$-plots (c$_1$ and c$_2$). In b$_1$/b$_2$ the distributions are obtained from the adsorption branch, assuming equilibrium condensation, for cylindrical and spherical pores, respectively. In c$_1$/c$_2$ the two straight lines correspond to multilayer adsorption in the mesopores and on the outer surface of the grains.}
 \label{fig:sorption}
\end{figure}

The sorption isotherms are reported in Fig. \ref{fig:sorption}a$_1$ and b$_1$ for SBA-15 and SBA-16, respectively. They exhibit the characteristic shape of materials that are both micro- and meso-porous \cite{Gregg:1991,Rouquerol:1994}. The isotherms exhibit strong adsorption at low pressure ($P/P_0 < 0.05$) corresponding to the filling of micropores. This is followed by multilayer adsorption on the mesoporous and external surface of the grain at intermediate pressure ($0.1 < P/P_0 < 0.3$). And capillary condensation in the mesopores occurs at higher pressure, exhibiting distinctive adsorption-desorption hysteresis. Here we follow the porous materials nomenclature of the International Union of Pure and Applied Chemistry (IUPAC) and refer to the pores with diameters between 2 nm and 50 nm as mespores, to smaller pores as micropores, and to larger pores as macropores \cite{Rouquerol:1994}.

Standard textural characteristics were extracted from the sorption isotherms. The total pore volume was estimated from the adsorbed amount measured near saturation (at $P/P_0 = 0.98$). The specific surface area $S_{BET}$ was determined using the BET method~\cite{Brunauer:1938}. A $t$-plot analysis was also performed ~\cite{Lippens:1965,Gregg:1991}, whereby the adsorbed volume is plotted against the statistical thickness of the nitrogen layer adsorbed on a chemically identical, yet non-porous, material. This is shown in Fig. \ref{fig:sorption}c$_1$/c$_2$, with LiChrospher as a reference material \cite{Jaroniec:1999,Gommes:2007,Galarneau:2014,Haidar:2024}. The $t$-plots of both SBA-15 and SBA-16 exhibit two linear portions, corresponding to the multilayer sorption in the mesopores and on the outer surface of the grains. The slopes and intercepts of these lines are converted to the micropore and mesopore volumes $V_{\mu}$ and $V_{m}$, as well as to the mesopore and external surface areas $S_{m}$ and $S_{ext}$. The values are reported in Table~\ref{tab:N2}. 

\begin{table}
\centering
\caption{\label{tab:N2} Textural properties obtained from nitrogen sorption: $S_{BET}$, BET surface area; $V_m$ and $V_\mu$, mesopore and micropore volumes; $S_m$ and $S_{ext}$, mesopore and external surface area.}
\begin{tabular}{l*{6}c}\hline
Sample  & $S_{BET}$  & $C_{BET}$ &  $V_m$ & $V_\mu$ & $S_m$  & $S_{ext}$ \cr
   & (m$^2$/g)  & (-) & (cm$^3$/g)  & (cm$^3$/g)  & (m$^2$/g) & (m$^2$/g)  \cr
\hline
SBA-15 & 924 & 163 & 0.84 & 0.12 & 613  & 57 \cr
SBA-16 & 483 & 157 & 0.27 & 0.06 & 318 & 9 
\end{tabular}
\end{table}

The intermediate-pressure part of the isotherms, corresponding to capillary condensation, were analyzed with a Derjaguin-Broekhoff-de Boer (DBdB) model to determine the mesopore size distribution \cite{Broekhoff:1968a,Ustinov:2005,Kowalczyk:2005}. This particular choice offers flexibility in the analysis, concerning the shape of the pores (cylindrical or spherical) and the physical nature of the adsorption and desorption branches (metastable or equilibrium) \cite{Haidar:2024}. In the DBdB approach the adsorption free energy is expressed as a function of the distance $r$ from the center of the pore to the radial position of the adsorbate free surface
\begin{equation}  \label{eq:DBdB}
  \bar{\Omega} =
    \ln\!\left(\frac{P}{P_0}\right) r^n
    + n\,\lambda\, r^{n-1}
    + n\, I_R^{(n)}(r),
\end{equation}
where $n=2$ for cylindrical pores, relevant to SBA-15, and to $n=3$ for spherical pores, relevant to SBA-16. The first term in Eq. (\ref{eq:DBdB}) is the difference in bulk chemical potential between the vapor and liquid phases. The second term accounts for the surface tension of the adsorbate free surface with length $\lambda = \gamma v_m / k_BT$, where $\gamma$ is the liquid surface tension, $v_m$ is the molecular volume of the adsorbate, and $k_B T$ is the thermal energy. The relevant value for nitrogen at 77 K is $\lambda = 4.87$ \AA. The third term in Eq. (\ref{eq:DBdB}) accounts for the van-der-Waals interaction between the adsorbate and the pore wall. For a pore with radius $R$, it is calculated as
\begin{equation}
  \label{eq:IR}
  I_R^{(n)}(r) =
    \int_{R-r}^{R}
      (R - t)^{n-1}\, F(t)\;\mathrm{d}t
\end{equation}
where $F(t)$ is the so-called standard isotherm, obtained as $F(t)=\ln(P/P_0)$ where $t$ is the thickness of the adsorbed layer measured at pressure $P/P_0$ on the same LiChrospher reference as used for the $t$-plot.
 
Equation (\ref{eq:DBdB}) enables one to analyze the adsorption-desorption isotherm with various pore shapes (spherical or cylindrical) and various physical assumptions. The pore size distributions inferred from the adsorption branch of the isotherms assuming equilibrium adsorption are shown in Fig. \ref{fig:sorption}b$_1$ for SBA-15 assuming cylindrical pores, and in Fig. \ref{fig:sorption}b$_2$ for SBA-16 assuming spherical pores. The corresponding estimated average mesopore sizes are reported in Tab.~\ref{tab:structure}.

\subsubsection{Small-Angle X-ray Scattering}
\label{sec:simple_models}

Small-angle X-ray scattering (SAXS) measurements on the SBA-15 and SBA-16 materials were carried out at the Flemish beamLine for Advanced Materials Exploration (FLAME, BM26) at the European Synchrotron Radiation Facility (ESRF, Grenoble). The isotropic two-dimensional scattering patterns were azimuthally integrated to obtain one-dimensional scattering profiles using the \textsc{pyFAI} software package~\cite{Kieffer:2013}, with Silver Behenate for angular calibration. The data are expressed as a function of the scattering wave-vector $q = 4 \pi/\lambda \sin(\theta/2)$ where $\theta$ is the scattering angle, with wavelength $\lambda = 0.8856$~\AA ~ in the used configuration.

\begin{figure}
  \centering
  \includegraphics[width=7cm]{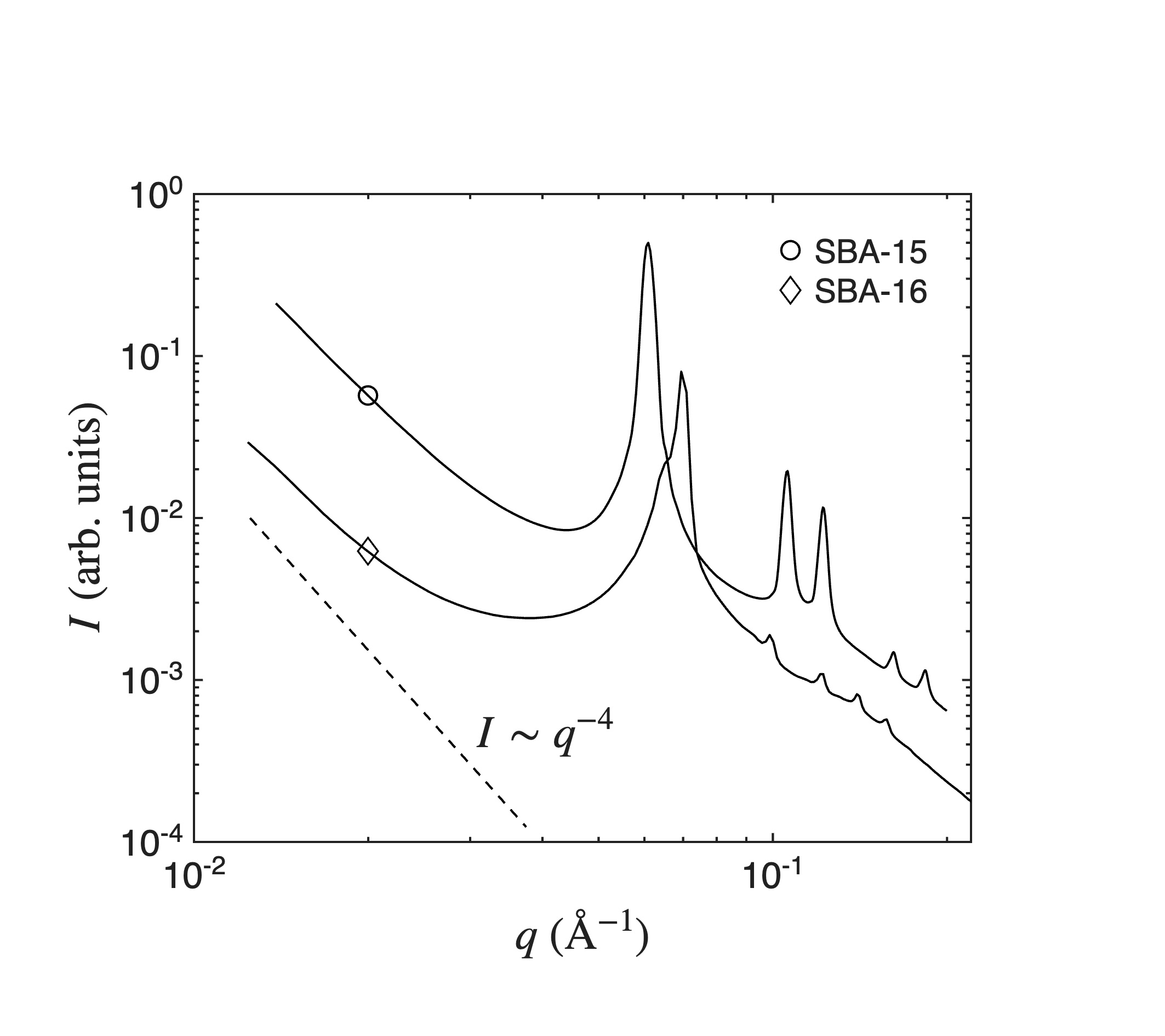}
  \caption{SAXS patterns of SBA-15 and SBA-16 (b). The dashed line is the $q^{-4}$ power-law scattering, which contributes to the discussion.}
  \label{fig:SAXS_data}
\end{figure}

\begin{figure}
  \centering
  \includegraphics[width=8cm]{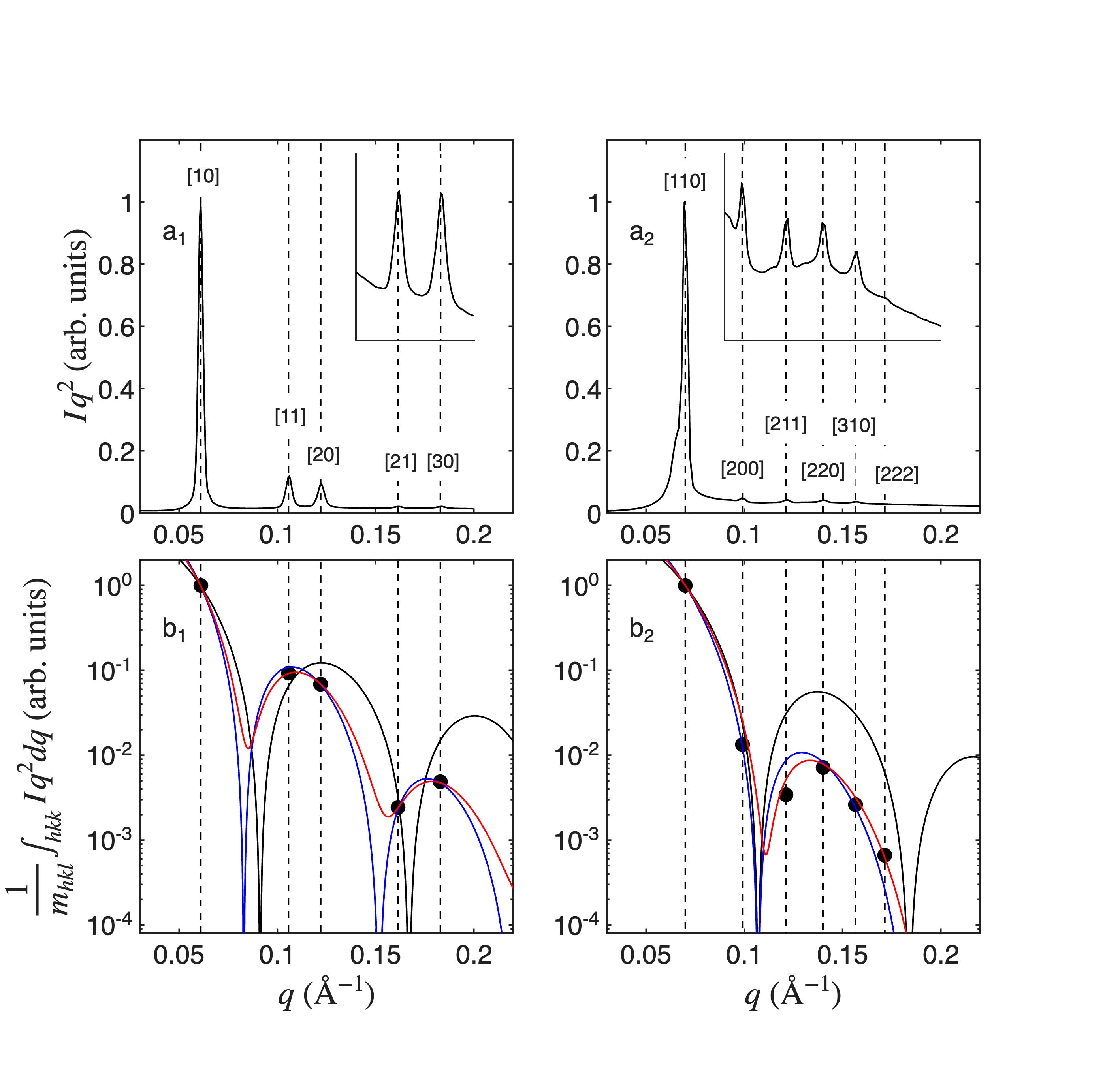}
  \caption{Analysis of the scattering peaks with same data as in Fig. \ref{fig:SAXS_data} plotted here on linear scale, with the insets showing the weaker higher-order peaks (SBA-15 a$_1$, and SBA-16 a$_2$). The dashed lines highlight the indexing of the peaks though Eqs. (\ref{eq:SBA15_Miller}) and (\ref{eq:SBA16_Miller}). Panels b$_1$ and b$_2$ plot the normalized integrated intensities of the peaks ($\bullet$) and compares them with various mesopore models: monodispersed pores in back (cylindrical for SBA-15, or spherical for SBA-16), monodispersed pores with Debye-Waller disorder in blue, and polydispersed pores with Debye-Waller disorder in red.}
  \label{fig:SAXS_peaks} 
\end{figure}

The SAXS patterns of SBA-15 and SBA-16 are plotted in Fig. \ref{fig:SAXS_data}. They exhibit a series of scattering peaks corresponding to the crystallographic order of the mesopores. If the structure of the materials consisted in an infinite array of perfectly periodic and mono-dispersed pores carved in an otherwise dense and homogeneous silica, the peaks would be the only contributions to the scattering. The SAXS in Fig. \ref{fig:SAXS_data} exhibit significant background and continuous scattering between the Bragg peaks, which testifies to significant structural disorder. Analyzing the latter disorder is the main subject of the manuscript, and it is addressed in a later section. Focusing here on the periodic structure and on the scattering peaks, there are two distinctly different structural informations present in the SAXS. The first concerns the position of the peaks, in relation with the spatial position of the mesopores, and the second concerns the relative intensities of the peaks, in relation with their size \cite{Imperor:2000,Hofmann:2005}. These two aspects are addressed in Fig. \ref{fig:SAXS_peaks}, and discussed hereunder. 

In the case of SBA-15, the pores are cylindrical and positioned according to a two-dimensional hexagonal lattice with \textit{p6mm} symmetry. The peak positions are indexed with only two Miller indices $(hk)$, namely 
\begin{equation} \label{eq:SBA15_Miller}
q_{hk} = \frac{4\pi}{a\sqrt{3}} \sqrt{h^2 + hk + k^2},
\end{equation}
where $a$ is the lattice parameter. In the case of SBA-16, the positions of the peaks are consistent with a body-centered cubic structure with \textit{Im}\={3}\textit{m} symmetry. The peak positions are 
\begin{equation} \label{eq:SBA16_Miller}
q_{hkl} = \frac{2\pi}{a} \sqrt{h^2 + k^2 + l^2},
\end{equation}
where $a$ is the cubic lattice parameter and $(hkl)$ are the three Miller indices, with the allowed reflections being those for which $h+k+l$ is even. The values of the lattice parameters are reported in Tab. \ref{tab:structure}. In the case of SBA-15, the lattice parameter coincides with the distance between neighboring mesopores. In the case of SBA-16, the closest distance between mesopores is $ \sqrt{3}/2$ times the lattice parameter, corresponding to half the diagonal of the cubic unit cell. 

The connection between the Bragg intensities and the mesopore size results from the following relation \cite{Imperor:2000,Forster:2005,Zickler:2006,Miyasaka:2012,Gommes:2009,Haidar:2024}.
\begin{equation} \label{eq:I_simple_cases}
\int_{[hkl]} I(q)\, 4 \pi q^2\, \mathrm{d}q = K \times m_{hkl} \times \langle F_m(q_{hkl}) \rangle^2 \times e^{-(q_{hkl}\sigma_a)^2}
\end{equation}
where the integral on the left-hand side is over a $q$ range corresponding to a specific peak, and $4\pi q^2 \textrm{d}q$ is the infinitesimal volume in three-dimensional reciprocal space. In the right-hand side : the factor $K$ is an irrelevant constant that depends on the amount of material crossed by the beam, and on its intensity; $m_{hkl}$ is the multiplicity of the peak in the considered lattice; the function $\langle F_m(q) \rangle^2 $ characterizes the shape and size of the mesopore; and the exponential is a Debye-Waller factor, where $\sigma_a$ characterizes the random deviation between the mesopore actual positions and the exact lattice site. The multiplicities of the first peaks of the hexagonal and BCC lattices are given in Tab. \ref{tab:multiplicities}.

\begin{table}
\centering
\begin{tabular}{ccccc}
\multicolumn{2}{c}{Hexagonal} & & \multicolumn{2}{c}{BCC} \cr
\cline{1-2} \cline{4-5}
Miller ind. & $m_{hk}$ & & Miller ind. &  $m_{hkl}$ \cr
$[1 0]$ & 6  & & $[1 1 0]$ &  12 \cr
$[1 1]$ &  6 & & $[2 0 0]$ &  6 \cr
$[2 0]$ &  6 & & $[2 1 1]$ &  24 \cr
$[2 1]$ &  12 & & $[2 2 0]$ &  12 \cr
$[3 0]$ &  6 & & $[3 1 0]$ &  24 \cr
$[2 2]$ &  6 & & $[2 2 2]$ &  8 \cr
\end{tabular}
\caption{Miller indices and multiplicities of the first scattering peaks of the hexagonal and body-centred cubic structures relevant to SBA-15 and SBA-16, respectively. For the BCC structures only the active peaks are given, corresponding to even values of $h+k+l$.}
\label{tab:multiplicities}
\end{table}

In the case of mesopores with radius density distribution $f(R) \textrm{d}R$, the function $\langle F_m(q) \rangle^2 $ is calculated as
\begin{equation} \label{eq:Pm_tilde}
\langle F_m(q) \rangle^2 =  \left| \int_0^\infty F_m(q) \ f(R)  \textrm{d}R \right|^2
\end{equation}
where $F_m(q)$ is the scattering amplitude of the mesopore with radius $R$. In the case of a spherical mesopore, this is calculated as
\begin{equation} \label{eq:A_sphere}
F_m(q)= \frac{4}{3} \pi R^3 \times 3 \frac{\sin(qR)-qR\cos(qR)}{(qR)^3}
\end{equation}
and for a cylindrical mesopore with radius $R$, the amplitude is
\begin{equation} \label{eq:A_cylinder}
F_m(q) = \pi R^2 \times \frac{2J_1(qR)}{qR} 
\end{equation}
where $J_1()$ is the Bessel function of the first kind and of order 1. 

Note that the function $\langle F_m(q) \rangle^2$ that controls the scattering peak intensities in Eq. (\ref{eq:I_simple_cases}) is not the form-factor of the mesopores, which is defined as $\langle F^2_m(q) \rangle$ \cite{Pedersen:1997,Forster:2005}. As we discuss in Sec. \ref{sec:polydispersity}, using the form-factor in the present context, would be equivalent to assuming that all mesopores in a given grain/crystallite have the same size, and that the size distribution characterizes the inter-grain variability. The usual assumption is that mesopores with various sizes coexist within any given grain/crystallite.

Figures \ref{fig:SAXS_peaks}b$_1$ and \ref{fig:SAXS_peaks}b$_2$ plot the integrated peak intensities of SBA-16 and SBA-15, normalized by their multiplicities. Three models are also shown in the figure, corresponding to fits of Eqs. (\ref{eq:A_cylinder}) or (\ref{eq:A_sphere}) with increasing number of adjustable parameters. For the mono-dispersed pores, the size distribution $f(R)$ is set to a delta function centered on $R_m$, and $\sigma_a$ is set to $0$. This simple model cannot account for the observed intensities of the scattering peaks, neither in SBA-15 nor in SBA-16 (black lines in Figs. \ref{fig:SAXS_peaks}b$_1$ and b$_2$). In the second model, Debye-Waller disorder is included by allowing finite values of $\sigma_a$ (blue lines in Figs. \ref{fig:SAXS_peaks}b$_1$ and b$_2$). The third model is identical to the second, with a Gaussian size distribution having the mean radius $R_m$ and standard deviation $\sigma_R$ as adjustable parameters (red lines in Figs. \ref{fig:SAXS_peaks}b$_1$ and b$_2$). The values of the fitted parameters of the last two models are given in Tab. \ref{tab:structure}, and they are globally similar to those obtained from nitrogen sorption.

In addition to the evaluation of the peak intensities in Fig. \ref{fig:SAXS_peaks}, their full width at half maximum $\Delta q$ was also determined. Assuming that the width of the peaks is controlled by size-broadening, this value can be converted to a crystallite size using Scherrer's inverse relation between peak width and crystal size \cite{Sivia:2011}. Here, we write it as
\begin{equation}
L_c \simeq \frac{2}{\Delta q}
\end{equation}
where the numerical factor $2$ is motivated in Sec. \ref{sec:structure_factor}, and enables one to interpret $L_c$ as an average chord length of the crystallite. The so-obtained values of $L_c$ are reported in Tab. \ref{tab:structure} for SBA-15 and SBA-16, where the uncertainties result from the different width of the peaks with various orders. The so-obtained values of $L_c$ are slightly smaller than the grain sizes inferred from TEM. This hints either at polycrystalline grains, or at other mechanisms of peak broadening in addition to size-broadening. 

\subsection{General analysis of the SAXS and sorption data}

\begin{figure}
\centering
\includegraphics[width=5cm]{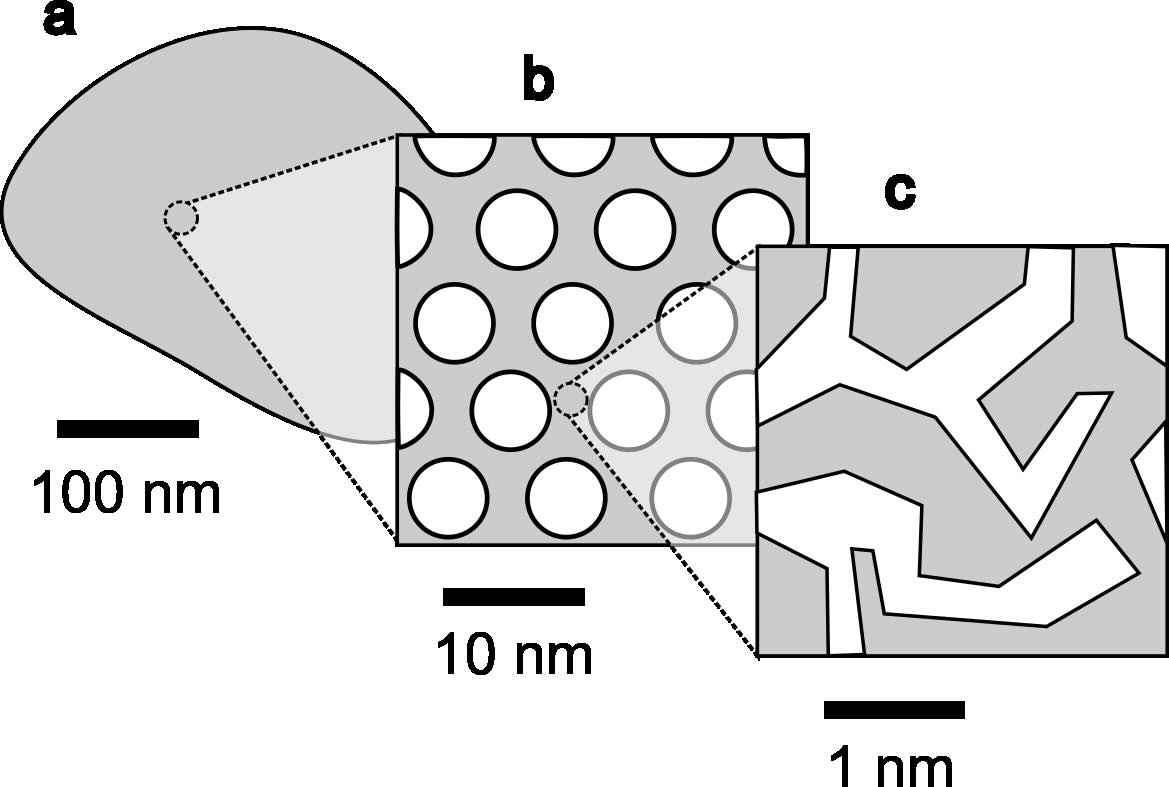}
\caption{\label{fig:sketch} Qualitative sketch of the hierarchical structure of the ordered mesoporous materials, with large-scale grain structure (a), intermediate mesopore structure (b), and small-scale micropore structure (c).}
\end{figure}

We here put together the various pieces of structural information obtained from sorption and SAXS, which are gathered in Tab. \ref{tab:structure} and Tab. \ref{tab:N2}, and analyze them based on the general hierarchical structure sketched in Fig. \ref{fig:sketch}. The largest structure is that of grains, similar to Fig. \ref{fig:TEM}a$_1$ or a$_2$. The intermediate scale is that of the mesopores, similar to Fig. \ref{fig:TEM}b$_1$ or Fig. \ref{fig:TEM}b$_2$. The smallest scale is that of the micropores in the solid wall between the mesopores. That structure is too small to be resolved by TEM, but its existence is ascertained by nitrogen sorption. We assume the skeletal density of silica, corresponding to the grey areas in Fig. \ref{fig:sketch}c to be $\rho_S = 2.2$ g.cm$^{-3}$. 

The density of the material at the scale of the grain $\bar \rho$ is smaller than the skeletal density $\rho_S$, because of the meso- and microporosity. Expressing that the volume of the grain (per unit mass) is the sum of the solid, mesopore, and micropore contributions, the relation to the skeletal density is $1/\bar \rho =  1/\rho_S + V_m + V_\mu $. Assuming then that the external surface area $S_{ext}$ obtained from the $t$-plot corresponds to the outer surface of the grain, the grain size can be quantified through the following volume-to-area ratio
\begin{equation} \label{eq:L_g}
L_g \simeq \frac{4}{\bar \rho S_{ext}}
\end{equation}
where the specific factor 4 is introduced for later convenience, and makes $L_g$ equivalent to an average chord length. The values for SBA-15 and SBA-16 are reported in Tab. \ref{tab:structure} on the "SAXS+N$_2$" line. The values are slightly smaller than those inferred from TEM, but the orders of magnitude are comparable. 

The structure of the materials at intermediate scale is that of the mesopores. Their volume fraction in the grain can be estimated as
\begin{equation} \label{eq:phi_m}
\phi_m = \frac{V_m}{1/\rho_S + V_m + V_\mu}
\end{equation}
which values are reported on the on the "SAXS+N$_2$" line of Tab. \ref{tab:structure}. The size of the mesopores can be estimated as a volume-to-surface ratio. Because the mesopores have a well-defined shape, their diameters are calculated as 
\begin{equation} 
d_m = 2 n \times \frac{V_m}{S_m}
\end{equation}
where the factor is $n=2$ for cylindrical mesopores, and $n=3$ for spherical mesopores. The so-determined values are also on the "SAXS+N$_2$" lines of Tab. \ref{tab:structure}. 

As an alternative to the volume-to-size ratio, the mesopore size can also be estimated based on the unit size $a$ obtained from SAXS. Indeed, the mesopore fraction $\phi_m$ - known from Eq. (\ref{eq:phi_m}) - can also be expressed as the ratio of the mesopore volume to the unit cell volume. For SBA-15, this writes
\begin{equation} \label{eq:phi_m_SBA15}
\phi_m = \frac{\pi/4 \times d_m^2}{\sqrt{3}a^2/2}
\end{equation} 
And for SBA-16, this writes
\begin{equation} \label{eq:phi_m_SBA16}
\phi_m = \frac{\pi/6 \times d_m^3}{a^3/2}
\end{equation} 
where the factor $1/2$ in the denominator accounts for the fact that there are two spherical mesopores in one BCC unit cell. Combining equations Eqs. (\ref{eq:phi_m_SBA15}) and (\ref{eq:phi_m_SBA16}) with Eq. (\ref{eq:phi_m}) provides the second estimated mesopore sizes reported in Tab. \ref{tab:structure} on line "SAXS+N$_2$".

At the smallest scale, the pore wall between neighboring mesopores is microporous, corresponding to the sketch in Fig. \ref{fig:sketch}c. The porosity of the wall is calculated from the sorption data as
\begin{equation}
\phi_\mu = \frac{V_\mu}{1/\rho_S + V_\mu}
\end{equation}
and the values are reported in Tab. \ref{tab:structure}. Note that $\phi_\mu$ should not be confused with the volume fraction of micropores in the grain as a whole, which is calculated as $(1-\phi_m) \times \phi_\mu$. Assuming that the difference between the BET and mesopore surface areas is due to micropores, the micropore size can be estimated as
\begin{equation} \label{eq:d_mu_0}
d_\mu = \frac{4 V_\mu}{S_{BET}-S_m}
\end{equation}
The values are reported in Tab. \ref{tab:structure}, and are compatible with the general definition of micropores as having their sizes smaller than 2 nm.

\section{Comprehensive model for small-angle scattering of ordered mesoporous materials}

In the Born approximation, the small-angle scattering intensity is calculated as the Fourier transform of the scattering-length density correlation function, namely \cite{Sivia:2011,Glatter:2018,Lindner:2024}
\begin{equation} \label{eq:Fourier}
I(\mathbf{q}) = \iiint  \exp[-i \mathbf{q} \cdot \mathbf{r}] C_b(\mathbf{r}) \textrm{d}V_r
\end{equation}
where the correlation function is defined as
\begin{equation} \label{eq:correlation}
C_b(\mathbf{r}) = \langle b(\mathbf{x}) b(\mathbf{x}+ \mathbf{r}) \rangle 
\end{equation}
and the brackets stand either for a spatial average over $\mathbf{x}$, or as for an ensemble average in the case of stochastic models \cite{Gommes:2018}. We use here the notation $b(\mathbf{x})$ for the scattering-length density, to avoid any confusion with the density $\rho(\mathbf{x})$. In the case of x-ray scattering, $b(\mathbf{x})$ is proportional to the local electron density in the material, and for neutron scattering it is calculated from the scattering length of all chemical elements present in the considered phase \cite{Squires:2012}.

Equations (\ref{eq:Fourier}) and (\ref{eq:correlation}) are written in vectorial form, to allow the orientation-dependence to capture the anisotropy of the real-space structure and of the scattering. The scattering from a single grain/crystallite of OMM depends on the vectorial values of the scattering wave-vector $\mathbf{q}$, spanning the entire 3D reciprocal space. The experimental scattering pattern shown in Fig. \ref{fig:SAXS_data} are powder scattering patterns, expressed in terms of the modulus $q= |\mathbf{q}|$. This corresponds to the average of Eq. (\ref{eq:Fourier}), calculated over randomly oriented crystallites. The powder scattering intensity $I(q)$ can be equivalently understood as the average of $I(\mathbf{q})$ over spheres with radius $q$. In the case of statistically isotropic structure, Eq. (\ref{eq:Fourier}) can be written as the following one-dimensional integral
\begin{equation} \label{eq:Fourier_isotropic}
I(q) = \int_0^\infty  \frac{\sin(q |\mathbf{r}|)}{q|\mathbf{r}|} C_b(r) 4 \pi r^2 \textrm{d}r
\end{equation}
where the correlation function depends only on the modulus $r = |\mathbf{r}|$, and the cardinal-sine is the rotational average of the complex exponential $\exp[-i \mathbf{q} \cdot \mathbf{r}]$. 

To derive the scattering by the type of structure shown in Fig. \ref{fig:sketch}, we proceed in two steps. We first discuss the scattering by an ideal OMM with monodispersed mesopores, positioned exactly on the nodes of a crystallographic lattice. We afterwards generalize the analysis to allow for the presence of micropores between the mesopores, for mesopore polydispersity, and for random deviation between the mesopores positions and the lattice. The symbolic expressions of scattering in reciprocal space are formally identical for any type of lattice, which includes SBA-15 and SBA-16. However, the rotational averaging needed to calculate powder scattering patterns are different. In order not to distract the reader with technicalities, the coming sections are focused on the case of 3D lattices, relevant to SBA-16. Some numerically-important yet conceptually-minor differences with a 2D lattice are addressed in Appendix \ref{sec:2D} 

\subsection{Ideal ordered mesoporous grain}
\label{sec:minimal_model}

A model of structurally-ideal OMM material is constructed by starting from a grain with homogeneous scattering-length density $b_S$ (S for solid), and carving mesopores out of it. This is mathematically formalized as 
\begin{equation} \label{eq:model_0}
b(\mathbf{x}) = b_S \mathcal{I}_g(\mathbf{x}) \left[1 - \mathcal{I}_m(\mathbf{x}) \right]
\end{equation}
where $\mathcal{I}_g(\mathbf{x})$ and $\mathcal{I}_m(\mathbf{x})$ are the indicator functions of the grain and of the mesopores. By definition, the indicator function of any phase $\mathcal{I}_A(\mathbf{x})$ is equal to 1 if point $\mathbf{x}$ belongs to phase $A$ and to 0 otherwise. A central assumption in the model is that the grain and mesopore structures are independent of one another \cite{Gommes:2008,Gommes:2016}. In other words, the position where the surface of the grain intersects the mesopore structure is random.

The correlation function $C_b(\mathbf{r})$ is obtained by applying the general definition in Eq. (\ref{eq:correlation}) to the scattering-length density is  Eq. (\ref{eq:model_0}), which leads to 
\begin{equation} \label{eq:C_model_0}
C_b(\mathbf{r}) = b_S^2 \Big\{ (1 - 2 \phi_m) C_g(\mathbf{r}) + C_g(\mathbf{r}) C_m(\mathbf{r}) \Big\}
\end{equation}
where
\begin{equation} \label{eq:phim}
\phi_m = \langle \mathcal{I}_m(\mathbf{x}) \rangle
\end{equation}
is the volume fraction of the mesopores (defined as if that structure extended to the entire space), and 
\begin{equation} \label{eq:Cm}
C_m(\mathbf{r}) = \langle \mathcal{I}_m(\mathbf{x}) \mathcal{I}_m(\mathbf{x} + \mathbf{\mathbf{r}}) \rangle 
\end{equation}
is the covariance of the mesopores. A similar definition applies to the covariance of the grain $C_g(\mathbf{r})$, based on the indicator function of the grains $\mathcal{I}_g(\mathbf{x})$. The covariance of the mesopores $C_m(r)$ defined in Eq. (\ref{eq:Cm}), is interpreted as the probability for two random points at vectorial distance $\mathbf{r}$ from one another to belong to the mesopores. The independence of the grain and mesopore structures is central when deriving Eq. (\ref{eq:C_model_0}), because it allows one to factor out the contributions of the two structures in the overall correlation function.

The small-angle scattering of the two-scale structure (with grains and mesopores) is then obtained from the Fourier transform of Eq. (\ref{eq:C_model_0}) through Eq. (\ref{eq:Fourier}). Equation (\ref{eq:C_model_0}) is quite general and applies to any two-scale structure \cite{Gommes:2007}. We now address specifically the mathematical forms of the grain and mesopore correlation functions $C_g(\mathbf{r})$ and $C_m(\mathbf{r})$ relevant to ordered mesoporous materials. 

\subsubsection{Grain covariogram and form factor}

\begin{figure}
\centering
\includegraphics[width=5cm]{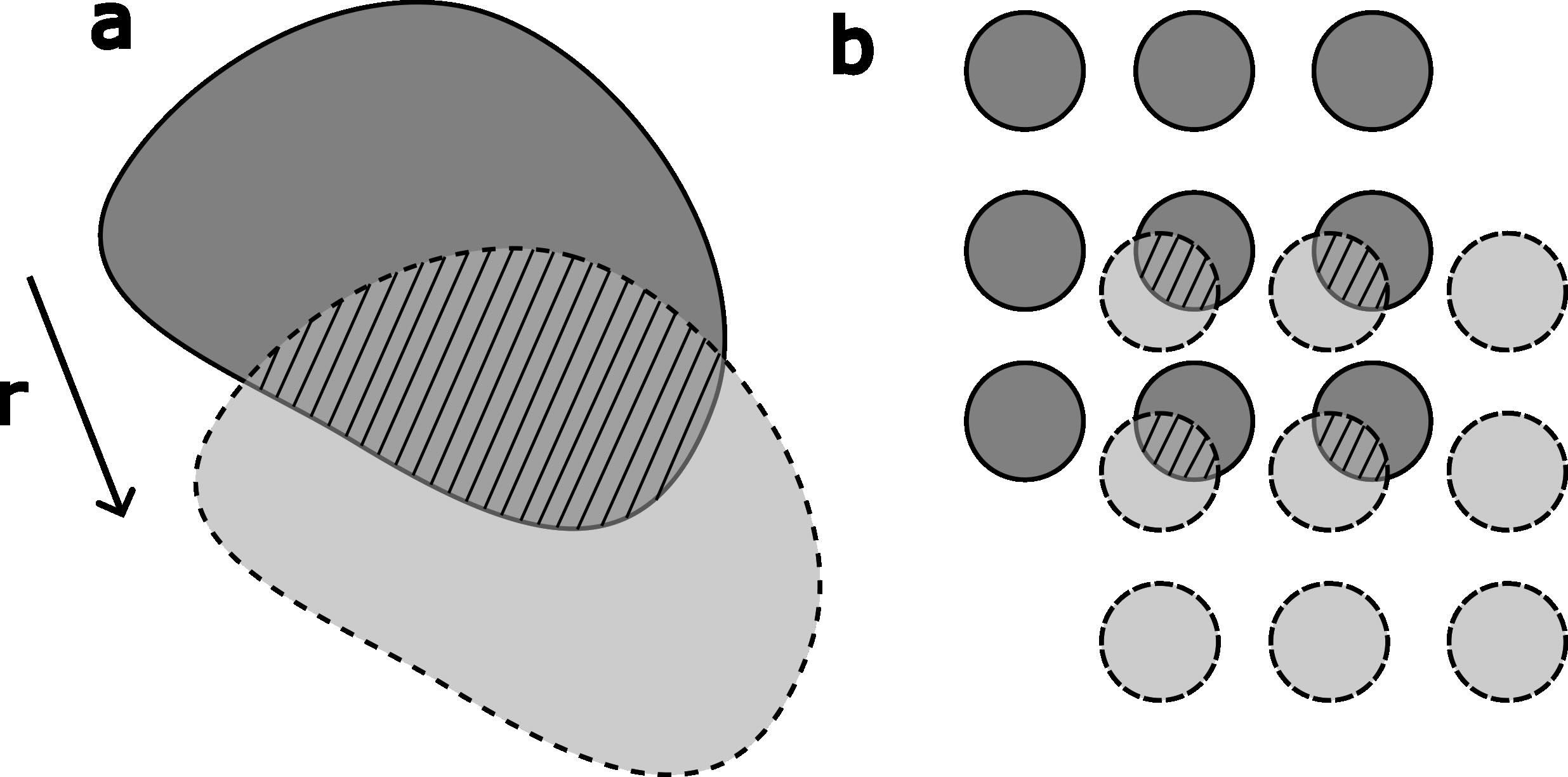}
\caption{The covariogram of the grain $K_g(\mathbf{r})$ (a) and the covariance of the mesopores $C_m(\mathbf{r})$ (b), seen as the intersection of the structure and a copy translated to distance $\mathbf{r}$. For a single object the relevant measure of the intersection is the volume; for an infinite structure the relevant measure is the volume fraction.}
\label{fig:covariogram}
\end{figure}

In actual OMMs, the grains may pack into complicated arrangements but this is relevant only to values of $|\mathbf{r}|$ larger than the grains. In most small-angle scattering setups the lowest measured $q$ corresponds to a distance $2 \pi/q < 100$ nm, {\it i.e.} smaller than the grains. Therefore, one can assume a model where the grains are randomly positioned and oriented with respect to each other, with no consequence for the $q$-range of SAXS. Mathematically, this is equivalent to writing the grain correlation function as
\begin{equation}
C_g(\mathbf{r}) = \theta_g K_g(\mathbf{r}),
\end{equation}
where $\theta_g$ is the average number of grains per unit volume of the material, and $K_g(\mathbf{r})$ is their so-called geometrical covariogram. The covariogram is defined as the overlapping volume of an individual grain and a copy of it translated to a distance $\mathbf{r}$ (see Fig. \ref{fig:covariogram}a). In the case of randomly-sized and -shaped grains, $K_g(\mathbf{r})$ is an average value calculated over all grains. Moreover, for randomly-oriented grains, the dependence on $\mathbf{r}$ is only through the modulus $r =|\mathbf{r}|$.

It is important at this stage to insist on the different concepts of correlation function, covariance, and covariogram, because we use them very specifically. The words ``correlation function'' refer exclusively to $C_b(\mathbf{r})$; this is a physical quantity having the dimensions of a squared scattering-length density. The concept of ``covariance'' is a geometrical one, and it characterizes an infinite two-phase structure such as the mesopores or the ensemble of grains (both assumed to extend to infinity). A covariance like $C_m(r)$ or $C_g(r)$ is a probability. The concept of ``covariogram'', like $K_g(r)$, is also a geometrical one but it characterizes a finite object, like a single grain or a single mesopore. It is dimensionally a volume.

Independently of the grain shape, the three-dimensional integral of the covariogram satisfies
\begin{equation} \label{eq:Vg2_integral}
\iiint K_g(\mathbf{r})\,\mathrm{d}V_r  = \langle V_g^2 \rangle
\end{equation}
where $\langle V_g^2 \rangle$ is the average squared volume of the grains. The Fourier transform of the covariogram is proportional to the form factor of the grain $P_g(\mathbf{q})$ \cite{Pedersen:1997,Sivia:2011}, namely
\begin{equation} \label{eq:Pg}
P_g(\mathbf{q}) = \frac{1}{\langle V_g^2 \rangle } \iiint \exp[- i \mathbf{q}\cdot\mathbf{r}] K_g(\mathbf{r})\,\mathrm{d}V_r ,
\end{equation}
where the factor $1/\langle V_g^2 \rangle$ ensures the normalization $P_g(0)=1$, as usual in the context of small-angle scattering. 

As mentioned earlier, the only characteristics of the grains relevant to most small-angle scattering experiments are those coded in $K_g(\mathbf{r})$ at small distances $|\mathbf{r}|$. The small-distance expansion of the covariogram of any randomly-oriented grain obeys the following general relation \cite{Debye:1957,Serra:1982,Lantuejoul:2002}
\begin{equation} \label{eq:Kg_small_r}
K_g(r) \simeq \langle V_g \rangle - \frac{\langle A_g \rangle}{4} r + \ldots
\end{equation}
where $\langle V_g \rangle $ and $\langle A_g \rangle $ are the average volume and outer area of the grains. The universal small-$r$ behavior in Eq. (\ref{eq:Kg_small_r}) converts to the following universal high-$q$ behavior of the grain form factor
\begin{equation} \label{eq:Pg_Porod}
P_g(q) \simeq \frac{1}{\langle V_g^2 \rangle} \ \frac{2\pi \langle A_g \rangle}{q^4} + \ldots
\end{equation}
which is referred to as Porod's law. Because of the large size of the grains in OMMs, only their Porod scattering can be resolved on most small-angle scattering instruments. This means that the higher-order terms in Eq. (\ref{eq:Kg_small_r}) capture geometrical characteristics of the grains that are largely irrelevant to small-angle scattering.

Although only the small-$r$ values of $K_g(r)$ are relevant to SAS, it later proves convenient to have an analytical model that extends to all $r$'s. We then assume the following exponential dependence
\begin{equation} \label{eq:Kg_exp}
K_g(r) = \langle V_g  \rangle \exp[-r/L_g]
\end{equation}
with $L_g = 4 \langle V_g \rangle/ \langle A_g \rangle$, identical to the average chord length defined in Eq. (\ref{eq:L_g}). The Fourier transform of Eq. (\ref{eq:Kg_exp}) is the following Debye-Bueche form-factor \cite{Debye:1949}
\begin{equation} \label{eq:Pg_3D}
P_g(q)=\left[1+(q L_g)^2\right]^{-2}
\end{equation}
To ensure consistency, the average volume and area of the grains must have a very specific dependence on parameter $L_g$. The relations are the following
\begin{equation} \label{eq:Vg}
\langle V_g \rangle = \frac{6}{\pi} L_g^3 \quad \textrm{and} \quad \langle A_g \rangle = \frac{24}{\pi} L_g^2
\end{equation}
and
\begin{equation} \label{eq:Vg2}
\langle V_g^2 \rangle = 48 L_g^6
\end{equation}
which are justified in Appendix \ref{sec:Poisson_polyhedra}. Note in particular the difference between $\langle V_g^2 \rangle $ and $\langle V_g \rangle^2$, which testifies to the polydispersity of the grains inherent to assuming Eq. (\ref{eq:Kg_exp}). 

\subsubsection{Mesopore covariance, and their structure- and form-factors}
\label{sec:mesopores}

The covariance of the mesopores $C_m(\mathbf{r})$ is defined probabilistically in Eq. (\ref{eq:Cm}), as the probability for a randomly positioned segment of length $\mathbf{r}$ to have both its ends in a mesopore, not necessarily in the same mesopore. This concept should not be confused with the covariogram of a single mesopore $K_m(\mathbf{r})$. 

 From a mathematical point of view, Eq. (\ref{eq:Cm}) is equivalent to considering the infinite network of mesopores and a translated copy of it in direction $\mathbf{r}$, as sketched in Fig. \ref{fig:covariogram}b. The mesopore covariance $C_m(\mathbf{r})$ is then numerically equal to the volume fraction of the intersection of the two infinite sets. For $\mathbf{r}=0$ the so-calculated covariance reduces to the volume fraction of the mesopores $\phi_m$, which is indeed the probability for one random point to be in a mesopore. And the same value of $C_m(\mathbf{r})$ is obtained for any $\mathbf{r}$ that matches a periodicity of the mesopore lattice.

To keep the discussion general, we borrow a concept from signal processing and introduce the function \cite{Cordoba:1989} 
\begin{equation}  \label{eq:Sha}
\Sha(\mathbf{x}) = \sum_{n} \delta(\mathbf{x} - \mathbf{x}_n)
\end{equation}
as an infinite sum of Dirac's functions, centred on the positions of the mesopores $\mathbf{x}_n$, with one of them shifted to the origin. The choice of the Cyrillic letter ``Sha'' is motivated by its comb-like shape, reminiscent of the shape of the function itself. The crystallographic structure of the mesopore lattice is coded in the function $\Sha(\mathbf{x})$, which can also be thought of as describing the set of all distances between mesopores $\Sha(\mathbf{r})$ . With this notation, and assuming for now that all mesopores are identical in size and shape, the covariance of the mesopores can be written as the following convolution
\begin{equation} \label{eq:CmSha}
C_m(\mathbf{r}) =
\frac{1}{v} \left( \Sha \ast K_m \right) (\mathbf{r})
\end{equation}
where $K_m(\mathbf{r})$ is the geometrical covariogram of a single mesopore, and $v$ is the volume of the unit cell. 

\begin{figure}
\centering
\includegraphics[width=6cm]{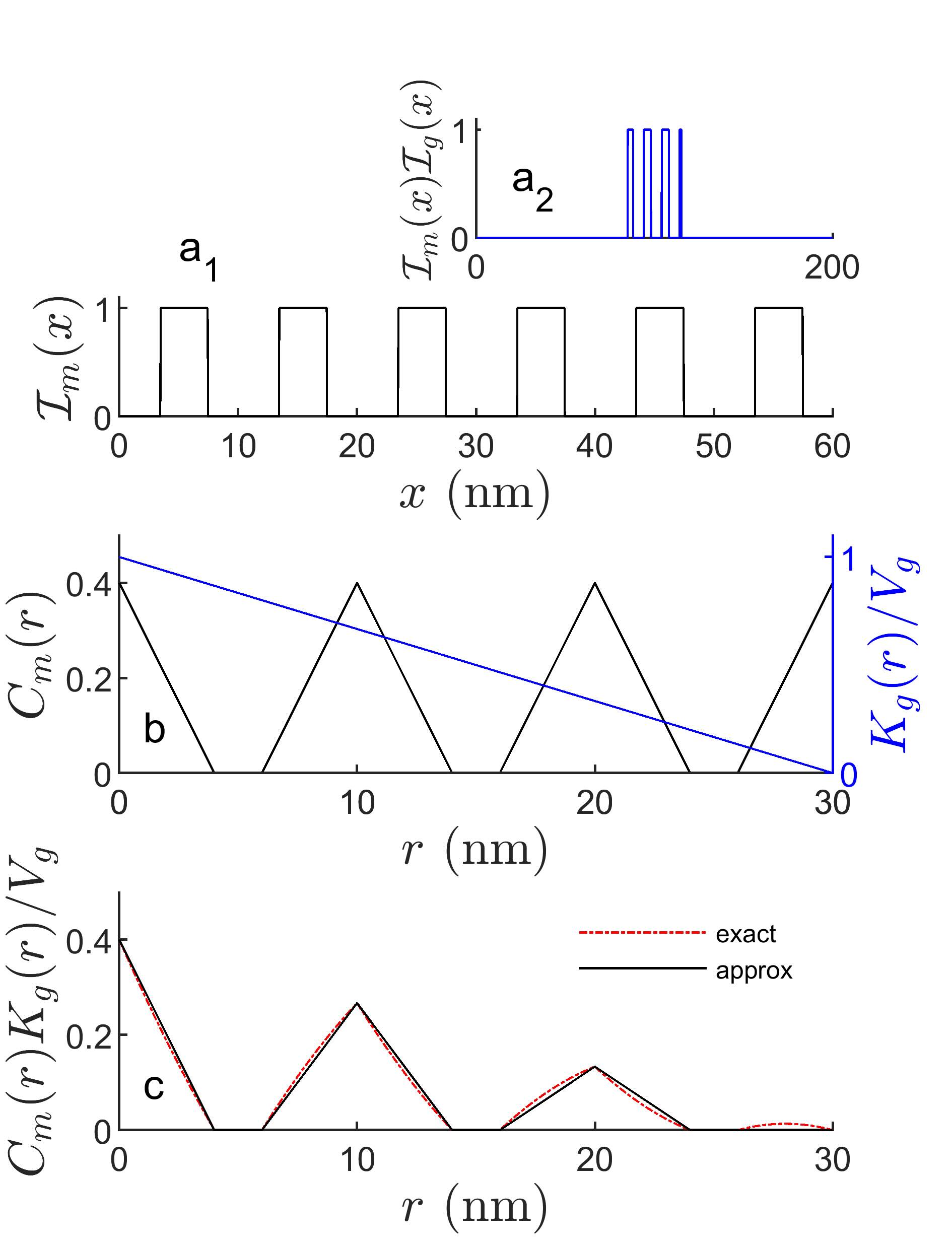}
\caption{ \label{fig:Cm_model_0} One-dimensional illustration of the mesopore covariance from Eq. (\ref{eq:CmSha}) to Eq. (\ref{eq:junk_1}), for mesopore diameter $d=4$ nm and spacing $a=10$ nm, and barely larger grain with diameter 30 nm. The exact and approximate values refer to Eqs. (\ref{eq:junk_0}) and (\ref{eq:junk_1}), respectively.}
\end{figure}

The meaning of Eq. (\ref{eq:CmSha}) is illustrated in Fig. \ref{fig:Cm_model_0}, using a one-dimensional structure as an example. In that case, the indicator function of an individual mesopore is a rectangular function with width equal to the diameter of the pore $d$ (Fig. \ref{fig:Cm_model_0}a$_1$). Its covariogram is a triangular function with width $2d$ and maximum $K_m(0)=V_m$, where $V_m$ is the volume of a single mesopore. The convolution with $\Sha$ replicates copies of $K_m$ at regular intervals of $r$ (Fig. \ref{fig:Cm_model_0}b). The necessity of the factor $1/v$ in Eq. (\ref{eq:CmSha}) can be understood by noting that $C_m(0)$ should be equal to the volume fraction of the mesopores $\phi_m$, {\it i.e.} that $C_m(0) = K_m(0)/v$. 

For further purposes, it is useful to mention the reciprocal-space representation of the $\Sha$ function
\begin{equation}  \label{eq:Sha_G}
\Sha(\mathbf{r}) = \frac{1}{v} \sum_{hkl} e^{i \mathbf{q}_{hkl} \cdot \mathbf{r}}
\end{equation}
where the sum is on all nodes $\mathbf{q}_{hkl}$ of the reciprocal lattice \cite{Kittel:2005}, symbolically identified through their Miller indices. It is also useful to mention that the Fourier transform of $\Sha (\mathbf{r})$ is also a sum of Dirac peaks, centered now on the nodes of the reciprocal lattice
\begin{equation} \label{eq:Sha_FT}
\iiint \exp\left[ -i \mathbf{q} \cdot \mathbf{r} \right] \Sha (\mathbf{r})  \ \textrm{d}V_r
 = \frac{(2 \pi)^3}{v} \sum_{hkl} \delta(\mathbf{q} - \mathbf{q}_{hkl})
\end{equation}
where the factor $(2\pi)^3/v$ is the volume of the unit cell of the reciprocal lattice. 


In the expression of the correlation function $C_b(\mathbf{r})$ in Eq. (\ref{eq:C_model_0}), the mesopore structure contributes to the scattering via the product
\begin{equation} \label{eq:junk_0}
C_g(\mathbf{r}) C_m(\mathbf{r})
= \frac{\theta_g}{v} K_g(\mathbf{r}) \times
\left( \Sha \ast K_m \right) (\mathbf{r})
\end{equation}
Because the Fourier transform of this expression has to be evaluated to calculate the scattering intensity, the product is cumbersome as it converts to a convolution in reciprocal space. In the case of OMMs, however, this can be simplified because the grains are much larger than the mesopores. As a consequence, the covariogram of the grain $K_g(\mathbf{r})$ is approximately a constant over the range of each replica of $K_m(\mathbf{r})$ (see Fig. \ref{fig:Cm_model_0}b). This enables us to write the following approximation 
\begin{equation} \label{eq:junk_1}
C_g(\mathbf{r}) C_m(\mathbf{r})
\simeq \frac{\theta_g}{v}
\left[ \left( K_g \Sha \right) \ast K_m \right] (\mathbf{r})
\end{equation}
The effect of this approximation is illustrated in Fig. \ref{fig:Cm_model_0}c in the case of a one-dimensional model. Even for the very small grain considered in the figure, the distortion resulting from Eq. (\ref{eq:junk_1}) is minimal.

Moving the grain covariogram $K_g(\mathbf{r})$ into the convolution when passing from Eq. (\ref{eq:junk_0}) to Eq. (\ref{eq:junk_1}) is a significant mathematical simplification, because the convolution converts to a regular product in reciprocal space. With the approximation of Eq. (\ref{eq:junk_1}), the Fourier transform of $C_g(\mathbf{r}) C_m(\mathbf{r})$ takes the form
\begin{equation} \label{eq:I_meso_0}
I_m (\mathbf{q}) =  b_S^2 \frac{\theta_g}{v} \langle V_g \rangle |F_m(\mathbf{q})|^2  Z^{+}_g(\mathbf{q})
\end{equation}
where $F_m(\mathbf{q})$ is the scattering amplitude of a single mesopore, which is obtained here as
\begin{equation} \label{eq:Pm}
|F_m(\mathbf{q})|^2 = \iiint \exp\left[ -i \mathbf{q} \cdot \mathbf{r} \right] K_m(\mathbf{r}) \ \textrm{d}V_r
\end{equation}
In the case of a spherical mesopore, $F_m(\mathbf{q})$ is the classical expression given in Eq. (\ref{eq:A_sphere}). The second factor in Eq. (\ref{eq:I_meso_0}) is the following
\begin{equation} \label{eq:Zg_0}
Z^{+}_g(\mathbf{q}) = \frac{1}{\langle V_g \rangle } \iiint \exp\left[ -i \mathbf{q} \cdot \mathbf{r} \right] K_g(\mathbf{r}) \Sha(\mathbf{r}) \ \textrm{d}V_r
\end{equation}
The notation $Z_g^{+}(\mathbf{q})$ highlights the fact that this function is slightly different from the usual definition of the structure factor $Z_g(\mathbf{q})$ \cite{Forster:2005}, as we discuss shortly. 

\begin{figure}
\centering
 \includegraphics[width=5cm]{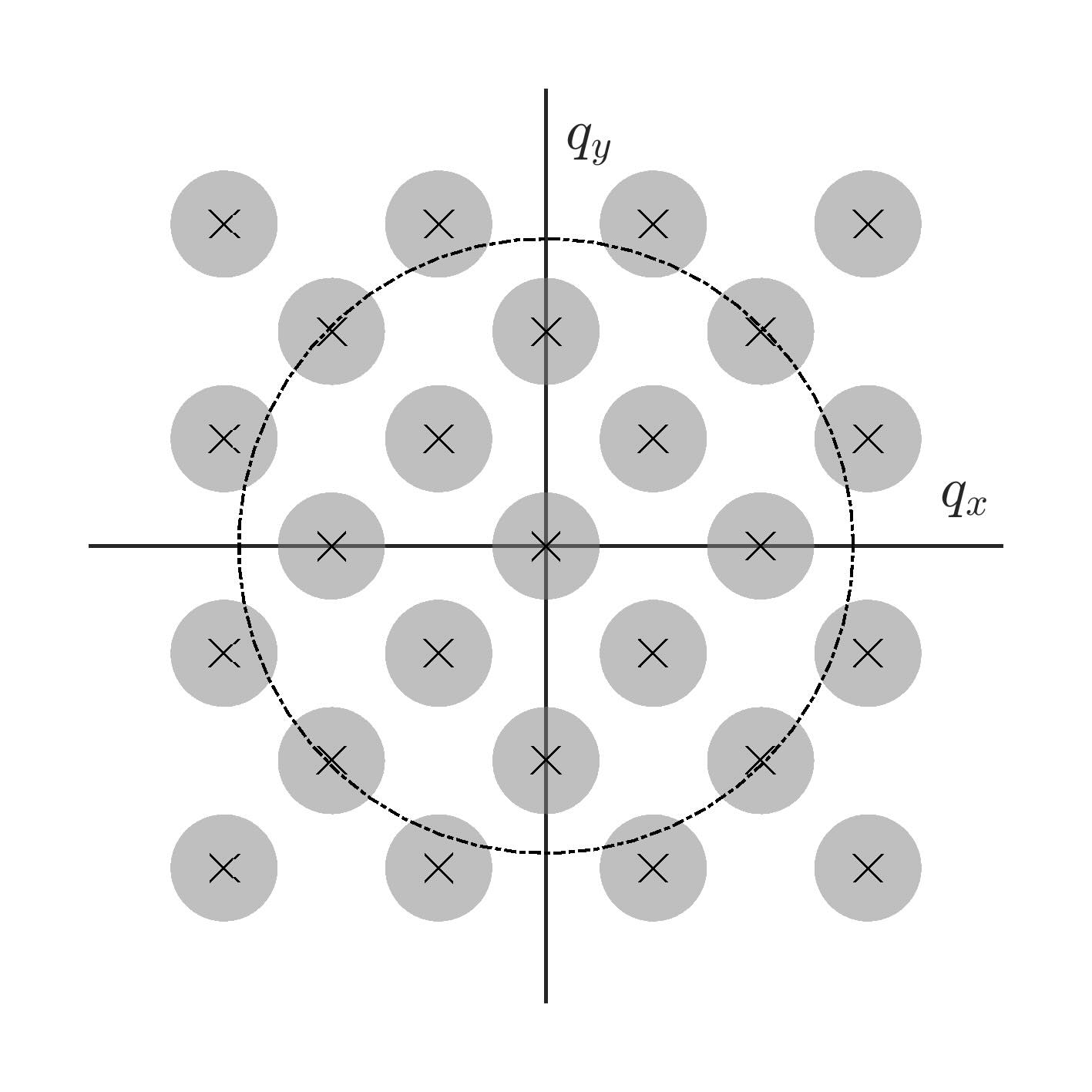}
 \caption{Two-dimensional illustration of the function $Z^{+}_g(\mathbf{q})$ through Eq. (\ref{eq:Zg_1}). Translated copies of the grain form factor $P_g(\mathbf{q})$ (grey) are pasted on each node $\mathbf{q}_{hkl}$ of the reciprocal lattice. The rotationally-averaged $Z^{+}_g(q)$, relevant to powder scattering, is obtained by integrating $Z^{+}_g(\mathbf{q})$ over a sphere in reciprocal-space with radius $q$, illustrated in this 2D example as a dashed circle. The structure factor $Z_g(\mathbf{q})$ is obtained by removing the copy of $P_g(\mathbf{q})$ centered on the origin.}
 \label{fig:Z_2D}
\end{figure}

A more intuitive expression of $Z^{+}_g(\mathbf{q})$ is obtained from Eq. (\ref{eq:Zg_0}) using the Fourier representation of the function $\Sha(\mathbf{r})$ in Eq. (\ref{eq:Sha_G}). This leads to 
\begin{equation} \label{eq:Zg_1}
Z^{+}_g(\mathbf{q}) =
\frac{\langle V_g^2 \rangle }{\langle V_g \rangle v} \sum_{hkl} P_g(\mathbf{q}-\mathbf{q}_{hkl})
\end{equation}
where $\mathbf{q}_{hkl}$ are all the nodes of the reciprocal lattice. A 2D sketch is provided in Fig. \ref{fig:Z_2D}, illustrating how Eq. (\ref{eq:Zg_1}) fills the reciprocal space with infinitely many copies of the grain form factor $P_g(\mathbf{q})$, each centered on a node of the reciprocal lattice. An important characteristic of $Z^{+}_g(\mathbf{q})$ is that its average value, calculated over the entire reciprocal space, is equal to one. This can be understood from Fig. \ref{fig:Z_2D} by noting that the integral of each copy of $P_g(\mathbf{q})$ is $(2\pi)^3 \langle V_g \rangle /\langle V_g^2 \rangle$. And there is one copy per unit cell of the reciprocal lattice, each of which has a volume $(2\pi)^3/v$. The ratio of these two values cancel out with the factor in Eq. (\ref{eq:Zg_1}), which ensures an average value of 1. 

The notation $Z_g^{+}(\mathbf{q})$ highlights the fact that the sum  in Eq. (\ref{eq:Zg_1}) includes the origin. This differs from the  structure factor $Z_g(\mathbf{q})$, which is obtained without the central peak, namely
\begin{equation}
Z_g(\mathbf{q})=Z^{+}_g(\mathbf{q}) - \frac{\langle V_g^2 \rangle}{\langle V_g \rangle v} P_g(\mathbf{q})
\end{equation}
Separating the peak at the origin from the others, is mathematically convenient when considering the product $Z_g^{+}(\mathbf{q}) \times |F_m(\mathbf{q})|^2$ in the expression of the mesopore scattering $I_m(\mathbf{q})$ in Eq. (\ref{eq:I_meso_0}). Indeed, because the grains are much larger than the mesopores, $F_m(\mathbf{q})$ is approximately a constant equal to the mesopore volume $V_m$ over the values of $\mathbf{q}$ where $P_g(\mathbf{q})$ takes finite values. As a consequence, the following approximation holds $|F_m(\mathbf{q})|^2 P_g(\mathbf{q}) \simeq V^2_m P_g(\mathbf{q})$. With that in mind, the mesopore contribution to the scattering in Eq. (\ref{eq:I_meso_0}) can be written as
\begin{equation} \label{eq:I_meso_1}
I_m (\mathbf{q}) =  \theta_g b_S^2  \left\{ \phi_m^2 \langle V^2_g \rangle P_g(\mathbf{q}) + \frac{\langle V_g \rangle }{v} |F_m(\mathbf{q})|^2  Z_g(\mathbf{q}) \right\}
\end{equation}
where the mesopore fraction $\phi_m$ appears here as the ratio $V_m/v$, and the ratio $\langle V_g \rangle /v$ in the second term can be thought of as the average number of mesopores in one grain. 

\subsubsection{Powder scattering patterns}
\label{sec:structure_factor}

Combining the grain and mesopore contributions into Eq. (\ref{eq:C_model_0}) yields the following expression for the scattering intensity
\begin{equation} \label{eq:I_model_0}
I(\mathbf{q}) = \theta_g b_S^2 \left\{ (1 - \phi_m)^2 \langle V_g^2 \rangle  P_g(\mathbf{q}) + \frac{\langle V_g \rangle}{v}| F_m(\mathbf{q})|^2 Z_g(\mathbf{q}) \right\}
\end{equation}
This expression results deductively from Eq. (\ref{eq:Fourier}) but it also has an intuitive structural interpretation. Indeed, the first term in the brackets accounts for the scattering by the grain as a whole. It is proportional to $P_g(\mathbf{q})$ and to the average squared volume of the grain $\langle V_g^2 \rangle$. Moreover, $b_S^2 (1-\phi_m)^2$ is nothing but a contrast factor, because $b_S (1-\phi_m)$ is the average scattering-length density of the mesoporous grain. The second term in Eq. (\ref{eq:I_model_0}) is the classical product of structure and form factor. The important aspect of Eq. (\ref{eq:I_model_0}) is that the absolute value of each term is captured, so that structural information can eventually be inferred from their relative values. 

In order to calculate the powder scattering pattern resulting from a large number of randomly-oriented grains, the expression in Eq. (\ref{eq:I_model_0}) has to be averaged over all directions of reciprocal space. The first term accounting for the scattering by the grain as a whole is not problematic, and we referred to its rotational-average as $P_g(q)$. We hereafter focus on the mesopore term and we consider specifically the case of a three-dimensional lattice, relevant to SBA-16. The case of two-dimensional lattices, relevant to SBA-15, is qualitatively similar and is addressed in Appendix \ref{sec:2D}. 

\begin{figure}
\centering
 \includegraphics[width=6.5cm]{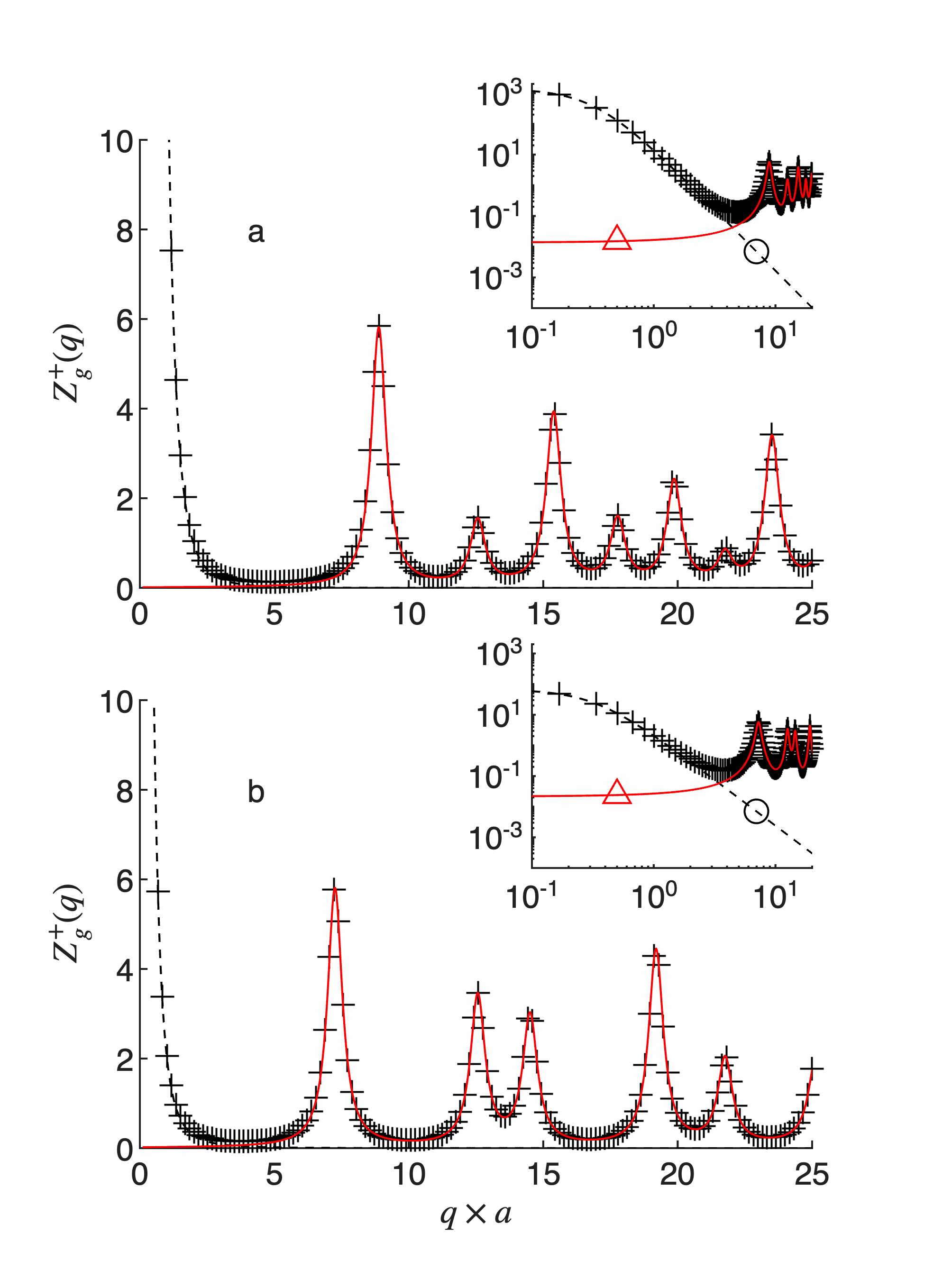}
 \caption{Structure factors $Z^{+}_g(q)$ of the BCC (a) and 2D hexagonal (b) lattices. The crosses are the direct calculations from Eq. (\ref{eq:Zg_avg}) (Eq. (\ref{eq:Zg_avg_2D}) in 2D). The dashed back line is the central peak $\langle V^2_g \rangle / (v \langle V_g \rangle) \times P_g(q)$ ($\circ$ in the inset), the solid red line ($\triangle$ in the inset) is the structure factor $Z_g(q)$ calculated from Eq. (\ref{eq:Zg}) (Eq. (\ref{eq:Zg_2D}) in 2D). The figure was obtained with an exponential covariogram of the grain, with size $L_g = 3a$. }
 \label{fig:Zg_model_0}
\end{figure}

The mesopores in SBA-16 are spherical so that the scattering amplitude $F_m(q)$ requires no rotational averaging. The rotational-averaging of the structure factor is obtained directly from its definition in Eq. (\ref{eq:Zg_0}) as
\begin{equation} \label{eq:Zg_avg}
Z^{+}_g(q) = \frac{1}{\langle V_g \rangle } \sum_n K_g(r_n) m_n \frac{\sin(q r_n)}{q r_n}
\end{equation}
where the cardinal-sine function is the rotational-average of the complex exponential $\exp[-i \mathbf{q}\cdot \mathbf{r}]$. The sum on all vectorial distances in the definition of $\Sha(\mathbf{r})$ becomes here a sum on the scalar distances $r_n$, with their corresponding multiplicities $m_n$. The values calculated from Eq. (\ref{eq:Zg_avg}) with all the distances of a BCC lattice, and assuming the exponential grain covariogram in Eq. (\ref{eq:Kg_exp}), are plotted as crosses in Fig. \ref{fig:Zg_model_0}a. For the figure, the distances and multiplicities were obtained numerically, by creating a BCC lattice and counting the distances.

For the purpose of separating the central peak contribution to $Z^{+}_g(q)$ and evaluating $Z_g(q)$, the rotational averaging is easier done by starting from the view of Fig. \ref{fig:Z_2D}. From that perspective, the contribution of the peak at the origin is simply $\langle V_g^2 \rangle /(\langle V_g \rangle v ) \times P_g(q)$, which is plotted in Fig. \ref{fig:Zg_model_0}a as a dashed black line. The contribution of the remaining peaks can be approximated as follows
\begin{equation} \label{eq:Zg}
Z_g(q) = \frac{\langle V_g^2 \rangle }{\langle V_g \rangle v} \sum_{[hkl] \neq 0} m_{hkl} \ \Lambda_g \left(q, q_{hkl}\right)
\end{equation}
where $q_{hkl} = |\mathbf{q}_{hkl}|$ is the radial position of the node in reciprocal space, $m_{hkl}$ is its multiplicity, and $\Lambda_g \left( q,q_{hkl}\right)$ is the average value of $P_g(\mathbf{q}-\mathbf{q}_{hkl})$ over the sphere with radius $q$ (sketched as a circle in Fig. \ref{fig:Z_2D}). In the case of a grain with exponential  covariogram, corresponding to the form factor in Eq. (\ref{eq:Pg_3D}), the following exact form is derived in Appendix \ref{sec:peak_shape}
\begin{equation}
\Lambda_g(q,q_{hkl}) = \frac{1}{\left[ 1 + (qL_g)^2 + (q_{hkl} L_g)^2\right]^2 - 4 (qL_g)^2 (q_{hkl} L_g)^2}
\end{equation}
In the limit of large values of $q_{hkl}L_g$, that is for either large grains or large scattering orders, this function converges to the following Lorentzian
\begin{equation}
\Lambda_g(q,q_{hkl}) \simeq \frac{1}{4 (q_{hkl} L_g)^2} \times \frac{1}{ 1 + (q-q_{hkl})^2 L_g^2}
\end{equation}
This approximation captures nicely the exact values calculated through Eq. (\ref{eq:Zg_avg}), as illustrated by the red line in Fig. \ref{fig:Zg_model_0}a. The powder scattering pattern is then obtained directly from Eq. (\ref{eq:I_model_0}), by replacing all the orientation-dependent functions by their rotational averages.

\begin{figure}
\centering
 \includegraphics[width=8cm]{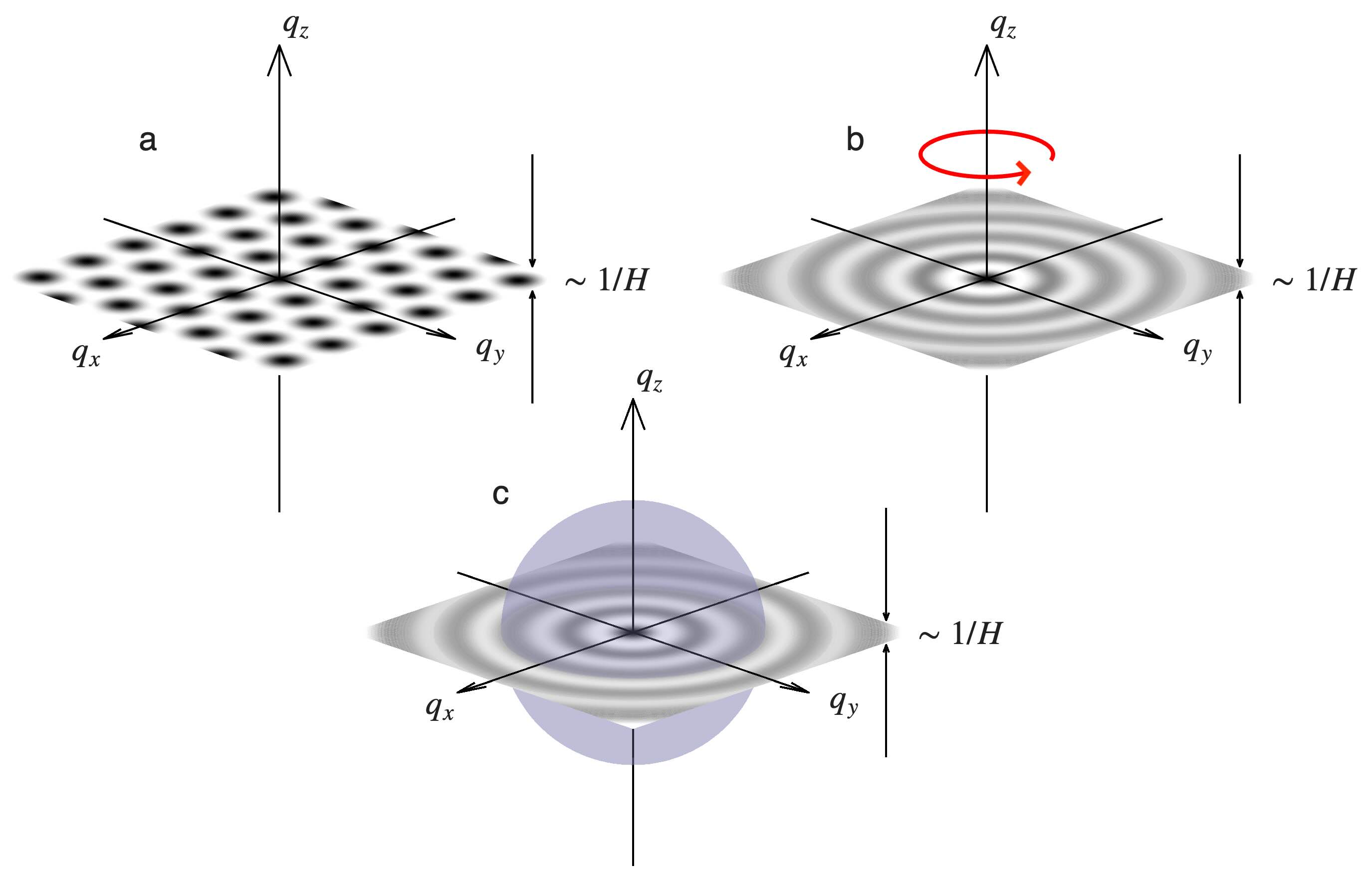}
 \caption{For elongated mesopores with height $H$ is direction $z$, the scattering takes place in a thin layer of reciprocal space with thickness $\sim 1/H$ centered on the $[q_x,q_y]$ plane (a). The powder scattering is evaluated in two step, by first averaging over all orientations of the 2D in-plane lattice (b), followed by the spreading the so-averaged intensity over the entire sphere with area $4 \pi q^2$ (c). }
 \label{fig:Z_2D_avg}
\end{figure}

The case of SBA-15 is different. The overall scattering by one SBA-15 grain in three-dimen\-sional reciprocal space is as illustrated in Fig. \ref{fig:Z_2D_avg}, where $[q_x,q_y]$ the plane of the 2D hexagonal lattice, and direction $q_z$ is parallel to the mesopores. Because real-space structures are elongated along $z$, the scattering is restricted to a thin layer in reciprocal space centered on $[q_x,q_y]$. Typically, if the length of the mesopores or the height of the grain is $H$, the thickness of the scattering layer in reciprocal space scales like $1/H$. When a powder scattering pattern is measured, two distinct rotational averagings are involved: the first one is over all orientations of the lattice within the $[q_x,q_y]$ plane (Fig. \ref{fig:Z_2D_avg}b), and the second is over all possible orientations of $q_z$ in the 3D reciprocal space (Fig. \ref{fig:Z_2D_avg}c).

The calculation of the in-plane rotational averaging proceeds similarly to SBA-16, with only minor modifications that are detailed in Appendix \ref{sec:2D}. In particular, the cardinal-sine in Eq. (\ref{eq:Zg_avg}) is replaced by a Bessel function, but the overall expression of the structure factor in Eq. (\ref{eq:Zg}) as a sum of Lorentzian peaks, with factors ensuring an average value of one, is preserved. The so-obtained 2D structure factor of a hexagonal lattice is illustrated in Fig. \ref{fig:Zg_model_0}b.

The second averaging step is the one sketched in Fig. \ref{fig:Z_2D_avg}c, and it is specific to materials having elongated grains like SBA-15. We show in Appendix \ref{sec:2D} that the averaging is equivalent to a multiplication of the 2D scattered intensity by $\pi H /q$. This leads to the following final expression for the powder scattering of the ideal OMM structure
\begin{equation} \label{eq:I_final}
I(q) = \theta_g b_S^2 \left[ \frac{\pi H}{q} \right] 
\left\{ 
(1-\phi_m)^2 \langle V^2_g \rangle P_g(q) + \frac{\langle V_g \rangle }{v} | F_m(q)|^2 Z_g(q)
\right\}
\end{equation}
where the factor between square brackets is omitted in the case of 3D structures, like SBA-16. In that case: (i) the grain form factor $P_g(q)$ is given by Eq. (\ref{eq:Pg}), (ii) the mesopore scattering amplitude $F_m(q)$ is that of a sphere from Eq. (\ref{eq:A_sphere}), and (iii) the structure factor $Z_g(q)$ is  calculated from Eq. (\ref{eq:Zg}). In the case of 2D structures like SBA-15, the square bracket is kept and (i) the grain form factor $P_g(q)$ is given by Eq. (\ref{eq:Pg_2D}), (ii) the mesopore scattering amplitude is that of a cylinder from Eq. (\ref{eq:A_cylinder}), and (iii) the structure factor $Z_g(q)$ is  calculated from Eq. (\ref{eq:Zg_2D}). Moreover, all the volumes in Eq. (\ref{eq:I_final}) have to be understood as areas. For example, $\langle V_g \rangle $ is the average cross section area of the grain and $v$ is the area of the 2D unit cell. 

\begin{figure}
\centering
\includegraphics[width=7cm]{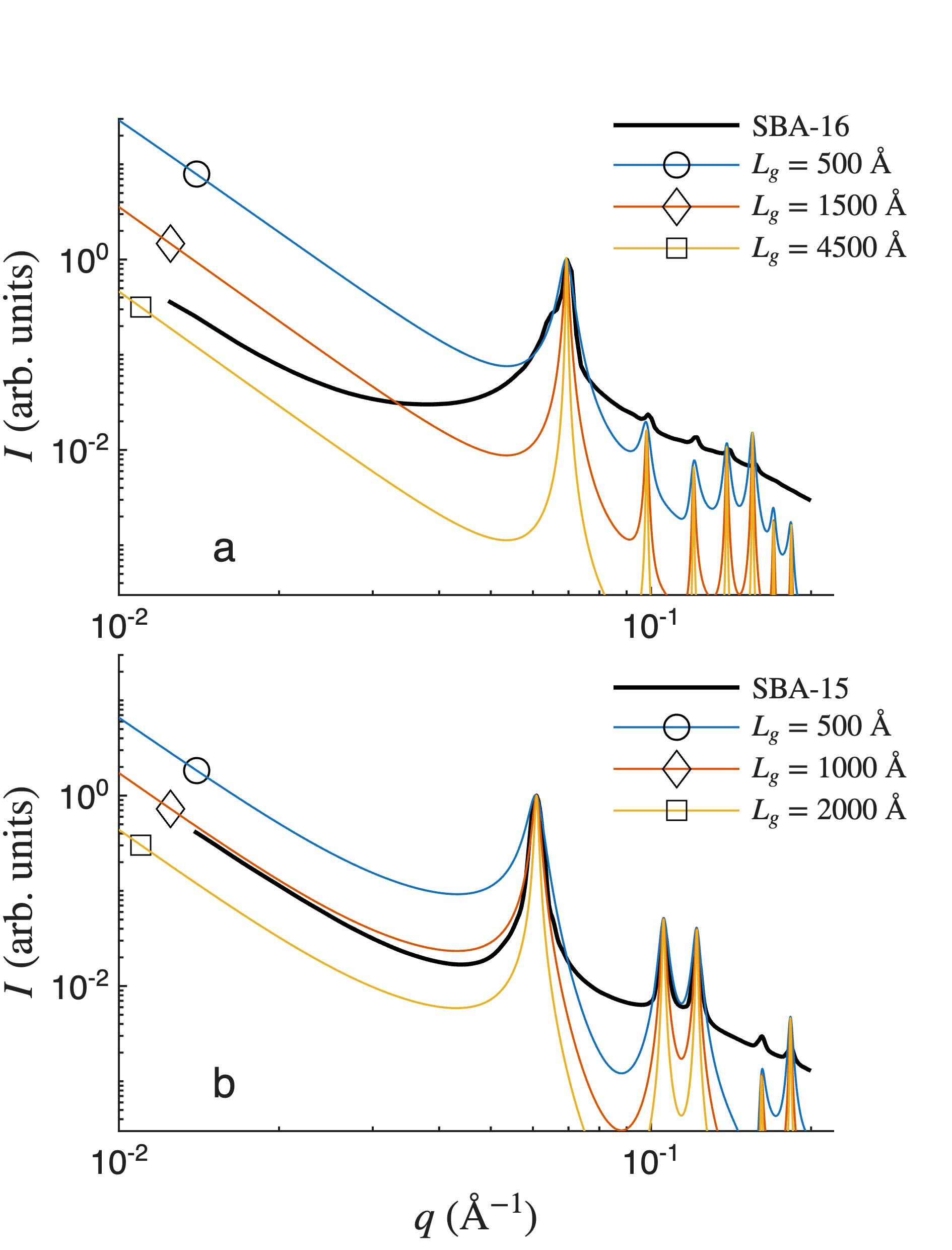}
\caption{Small-angle scattering patterns of SBA-16 (a) and SBA-15 (b) along with the values calculated from Eq. (\ref{eq:I_final}). In both cases the lattice parameter $a$ and mesopore radius $R$ are taken from Tab. \ref{tab:structure}, and various grains sizes $L_g$ are considered. The data and models are normalized so that the intensity of the first order peak is set to one.}
\label{fig:SAXS_model_0}
\end{figure}

The scattering patterns calculated from Eq. (\ref{eq:I_final}) with the lattice parameter $a$ and mesopore size from Tab. \ref{tab:structure}, are shown in Fig. \ref{fig:SAXS_model_0}, for a variety of possible grain sizes $L_g$. For both SBA-16 and SBA-15, the model in Eq. (\ref{eq:I_final}) underestimates the SAXS on the right of the main scattering peak. This results from all small-scale structures, {\it e.g.} the microporosity, being ignored in Eq. (\ref{eq:I_final}). By contrast, the SAXS of SBA-15 is relatively well captured by Eq. (\ref{eq:I_final}) on the left of the main scattering peak. In particular grain sizes around $L_g \simeq 1000$ \AA ~ are seen to correctly describe both the width of the peaks, and the low-$q$ Porod scattering of the grain. This is not the case for SBA-16, for which the grain size that could explain the width of the peaks, $L_g \simeq 500$ \AA, severely overestimates the Porod scattering of the grain, and vice versa. This suggests that some important large-scale structural characteristics of SBA-16 are also ignored in the simple geometrical model underlying Eq. (\ref{eq:I_final}).


\subsection{Structural non-idealities and their scattering consequences}
\label{sec:Model_refinements}

\subsubsection{Microporosity}

The first structural non-ideality we consider is the presence of micropores in the silica wall between the mesopores, in line with the overall structural picture of Fig. \ref{fig:sketch}. According to nitrogen sorption, the silica wall is about 10 \% microporous in SBA-16 and 20 \% in SBA-15 (see the values of $\phi_\mu$ in Tab. \ref{tab:structure}). We here analyze the scattering consequences of that structure.

We introduce the micropore indicator function $\mathcal{I}_\mu(\mathbf{x})$, which takes the value 1 if $\mathbf{x}$ is in the micropores and 0 otherwise. Note that $\mathcal{I}_\mu(\mathbf{x})$ is here defined as if the microporous structure extended over the entire space, while in reality it is limited to within the grains and outside the mesopores. In the same spirit as Eq. (\ref{eq:model_0}), the scattering-length density of the complete structure with grains, meso- and micro-pores is the following \cite{Gommes:2016}
\begin{equation} \label{eq:model_mu}
b(\mathbf{x}) = b_S \mathcal{I}_g(\mathbf{x}) \left[1 - \mathcal{I}_m(\mathbf{x}) \right] \left[1 - \mathcal{I}_\mu(\mathbf{x}) \right]
+ b_\mu \mathcal{I}_g(\mathbf{x}) \left[1 - \mathcal{I}_m(\mathbf{x}) \right]  \mathcal{I}_\mu(\mathbf{x})
\end{equation}
The first term assigns the solid scattering-length density $b_S$ to all points $\mathbf{x}$ that are simultaneously inside the grain (where $\mathcal{I}_g(\mathbf{x})=1$), outside the mesopores (where $\mathcal{I}_m(\mathbf{x})=0$), and outside the micropores (where $\mathcal{I}_\mu(\mathbf{x})=0$). For the sake of generality, the second term allows the micropore-filling phase to have non-vanishing scattering-length density $b_\mu$. The value relevant to empty micropores is $b_\mu=0$, but non-zero values are expected if the micropores contain moisture captured from the environment.

Proceeding similarly to Sec. (\ref{sec:minimal_model}) and assuming that the micropore structure is uncorrelated with the mesopore and grain structures, one reaches the following expression for the correlation function of the three-scale - micro, meso, grain - structure \cite{Gommes:2016}
\begin{align} \label{eq:C_model_mu}
C_b(\mathbf{r}) = & \Big\{ (1 - 2 \phi_m) C_g(\mathbf{r}) + C_g(\mathbf{r}) C_m(\mathbf{r}) \Big\} \cr
& \times \Big\{ [b_S + \phi_\mu (b_\mu-b_S)]^2  + [b_\mu-b_S]^2 (C_\mu(r) - \phi_\mu^2) \Big\}
\end{align}
where $\phi_\mu = \langle \mathcal{I}_\mu(\mathbf{x}) \rangle$ is the volume fraction of the micropores, and $C_\mu(r)$ is their covariance defined as
\begin{equation} \label{eq:Cmu}
C_\mu(r) = \langle \mathcal{I}_\mu(\mathbf{x}) \mathcal{I}_\mu(\mathbf{x} + \mathbf{r}) \rangle
\end{equation}
Because the micropores have no long-range order their covariance $C_\mu(r)$ converges asymptotically to $\phi_\mu^2$ for distances $r$ larger than a typical micropore size. Moreover, because the latter size is much smaller than both the grain and the mesopores, one can approximate $C_g(\mathbf{r}) \simeq \theta_g V_g$ and $C_m(\mathbf{r}) \simeq \phi_m$ whenever they are multiplied by $C_\mu(r)-\phi_\mu^2$. Starting from Eq. (\ref{eq:C_model_mu}), this eventually leads to the following expression for the scattering by the three-scale structure
\begin{align} \label{eq:I_final_mu}
I(q) & =
\theta_g \left[ b_S+\phi_\mu(b_\mu-b_S) \right]^2 \left[ \frac{\pi H}{q} \right]
\left\{ (1-\phi_m)^2 \langle V^2 _g \rangle P_g(q)
+ \frac{V_g}{v} | F_m(q)|^2  Z_g(q) \right\} \cr
& + \theta_g \langle V_g \rangle (1-\phi_m) [b_S-b_\mu]^2 I_\mu(q)
\end{align}
where $I_\mu(q)$ is the Fourier transform of $C_\mu(\mathbf{r})-\phi_\mu^2$. That is, $I_\mu(q)$ is the scattering that would be observed if the micropores were the only structure. As usual, the factor $[\pi H/q]$ is relevant only for 2D structures like SBA-15. In that case, all $q$-dependent quantities in the curled brackets are 2D Fourier transforms, and the volumes have to be interpreted as areas in the 2D cross-section of the grains.

Compared to Eq. (\ref{eq:I_final}), the micropores are seen to have two contributions to the scattering. On the first hand, they modify the relevant scattering-length density relevant to the grain and mesopore scattering, and replace $b_S$ by the average value $b_S + \phi_\mu (b_\mu - b_S)$. On the second hand, they have a scattering contribution of their own, proportional to $I_\mu(q)$ and scattering-length contrast $[b_\mu-b_S]^2$. That contribution is found to be multiplied by  $\theta_g V_g (1-\phi_m)$, which is the fraction of the entire space that the microporous structure actually occupies. 

Concerning the specific microporous structure, we do not attempt to develop an accurate model for it because it is inherently disordered. Instead we suggest using the Teubner-Strey empirical model \cite{Teubner:1987}, which can be written as
\begin{equation} \label{eq:TS}
I_\mu(q) = \frac{8 \pi l_\mu^3 \phi_\mu(1-\phi_\mu)}{(1+\nu^2)^2 + 2 (1-\nu^2) (q l_\mu)^2 + (q l_\mu)^4}
\end{equation}
where the parameter $l_\mu$ is a characteristic length of the structure, and $\nu$ is a dimensionless order parameter.  For $\nu$ larger than 1 the function $I_\mu(q)$ exhibits a maximum at $q = \nu/l_\mu$. Values of $\nu$ relevant to disordered porous materials are smaller than 1, and Eq.  (\ref{eq:TS}) reduces to the classical Debye-Bueche model for $\nu = 0$ \cite{Debye:1949}. In the rest of the paper, we use $\nu = 1$. In order to capture the absolute value of the scattering, the numerator in Eq. (\ref{eq:TS}) was chosen so that the integral of $I_\mu(q)$ over the entire 3D reciprocal space is equal to Porod's invariant $(2\pi)^3 \phi_\mu (1- \phi_\mu)$ \cite{Sivia:2011}. 

Identifying the high-$q$ limit of Eq. (\ref{eq:TS}) with Porod's asymptotic scattering $2 \pi a_\mu /q^4$, where $a_\mu$ is the specific surface area of the micropores, one finds 
\begin{equation} \label{eq:a_mu}
a_\mu = \frac{4 \phi_\mu (1-\phi_\mu)}{l_\mu}
\end{equation}
which provides a clear structural significance for parameter $l_\mu$. In particular, the micropore size $d_\mu$ calculated from nitrogen sorption as a volume-to-area ratio in Eq. (\ref{eq:d_mu_0}) is identical to $d_\mu = 4 \phi_\mu/a_\mu$. This provides the following relation 
\begin{equation} \label{eq:d_mu}
l_\mu = (1-\phi_\mu) d_\mu
\end{equation}
between the micropore size $d_\mu$ and the characteristic size $l_\mu$ relevant to scattering.

\begin{figure}
\centering
\includegraphics[width=12cm]{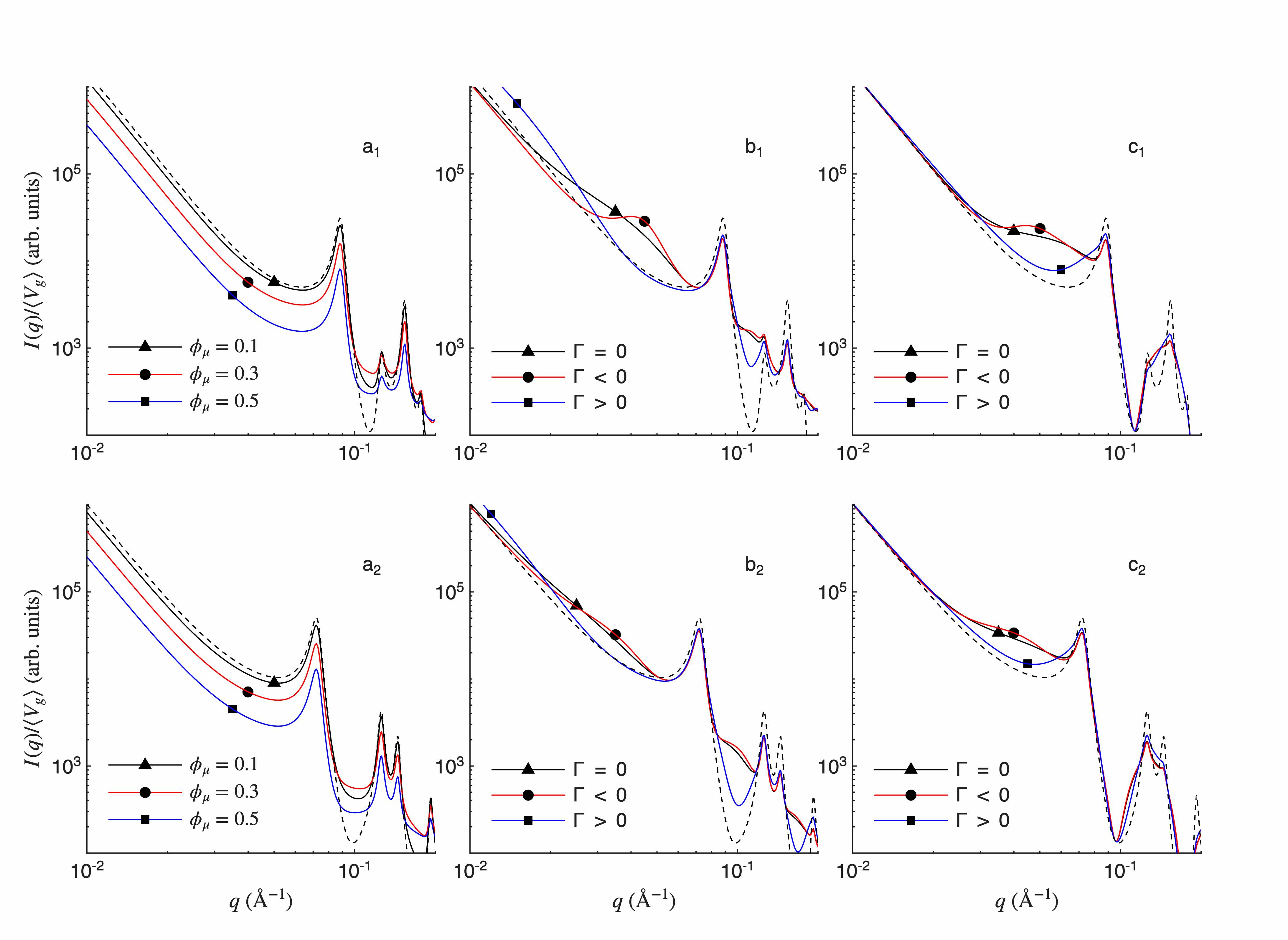}
\caption{Scattering effect of three types of structural non-idealities: microporosity (left, a$_1$ and a$_2$), mesopore size distribution (middle, b$_1$ and b$_2$), and lattice distortion (right, c$_1$ and c$_2$). The top row is for SBA-16 (a$_1$ to c$_1$) and the bottom row for SBA-15  (a$_2$ to c$_2$). 
In a$_1$ and a$_2$, the micropore size is imposed to $d_\mu=15$ \AA, and various porosities $\phi_\mu$ are assumed. In b$_1$ and b$_2$, Gaussian mesopore sizes are assumed with $\sigma_R/R_m = 0.2$ and various spatial correlations $\Gamma$. In c$_1$ and c$_2$, Gaussian mesopore displacements are assumed with $\sigma_a/a = 0.1$ and various spatial correlations $\Gamma$. The scattering of the ideal lattice with $a=100$ \AA, $R_m=40$ \AA, and $L_g = 3 a$ is plotted as a dashed line in all frames.}
\label{fig:I_OMM_disorder}
\end{figure}

Figures \ref{fig:I_OMM_disorder}a$_1$ and  \ref{fig:I_OMM_disorder}a$_2$ illustrates the effect of microporosity on the small-angle scattering of SBA-16 and SBA-15, respectively. For the figure the microporous size was imposed to $d_\mu = 15$ \AA, the order parameter to $\nu=1$, the micropores are assumed to be empty $b_\mu=0$, and various porous fractions $\phi_\mu$ were considered. The first scattering effect of microporosity is an overall reduction of the scattered intensity by a factor $(1-\phi_\mu)^2$, corresponding to a reduced average scattering-length density of the solid from $b_S$ to $b_S\times (1-\phi_\mu)$. The second effect, is an additional background scattering that modifies the shape of the scattering curves at high $q$ through Eq. (\ref{eq:TS}). Note how the $\phi_\mu$-dependence of the two effects is different, which leads to inverted orders of the scattering curves at low and high $q$.

\subsubsection{Mesopore size distribution}
\label{sec:polydispersity}

\begin{figure}
\centering
\includegraphics[width=7cm]{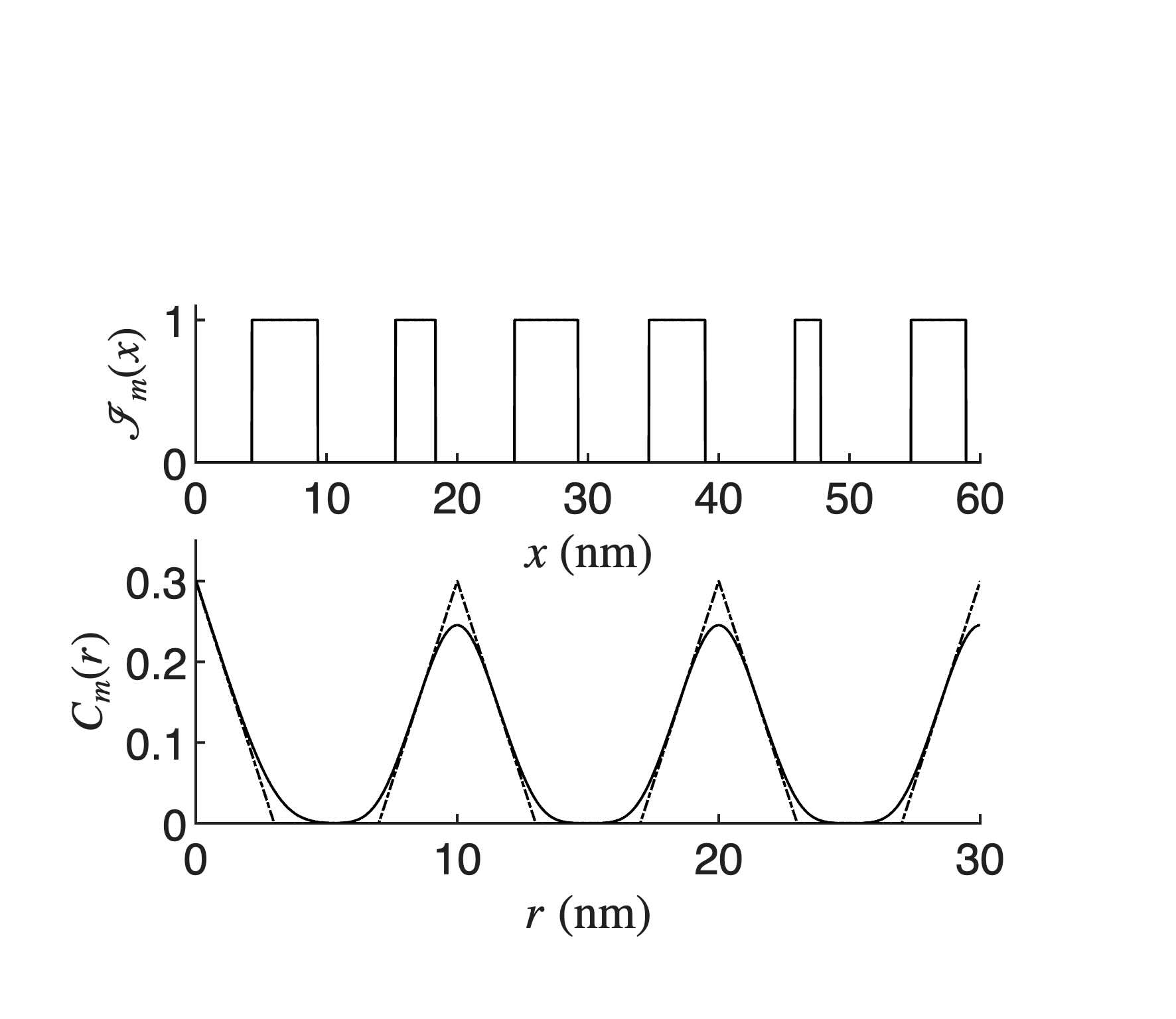}
\caption{One-dimensional sketch of polydispersed mesopore structure $\mathcal{I}_m(x)$ (top), with the corresponding covariance $C_m(r)$ (bottom). The dashed line in the bottom graph is the value of $C_m(r)$ for monodispersed mesopores with identical average size (same as Fig. \ref{fig:Cm_model_0}b).}
\label{fig:Cm_polydispersed}
\end{figure}

The second structural non-ideality we consider is the mesopore size polydispersity, to which the nitrogen sorption data in Fig. \ref{fig:sorption} clearly testifies. A classical approximation in small-angle scattering consists in assuming that all the scattering objects obey the same size distribution, and that the sizes of two different objects are uncorrelated \cite{Pedersen:1997}. This assumption was also used to analyze OMM scattering \cite{Forster:2005,Gommes:2016}. Figure \ref{fig:Cm_polydispersed} illustrates how this type of polydispersity modifies the mesopore covariance $C_m(\mathbf{r})$, using the same one-dimensional example as in Fig. \ref{fig:Cm_model_0}b. The central peak centered on $\mathbf{r}=0$ is the self-correlation of one randomly-sized mesopore. The other peaks are centered on the periodicities $\mathbf{r}_n$ of the lattice, and they correspond to the cross-correlation of two mesopores with random yet uncorrelated sizes.

\begin{figure}
\centering
\includegraphics[width=7.5cm]{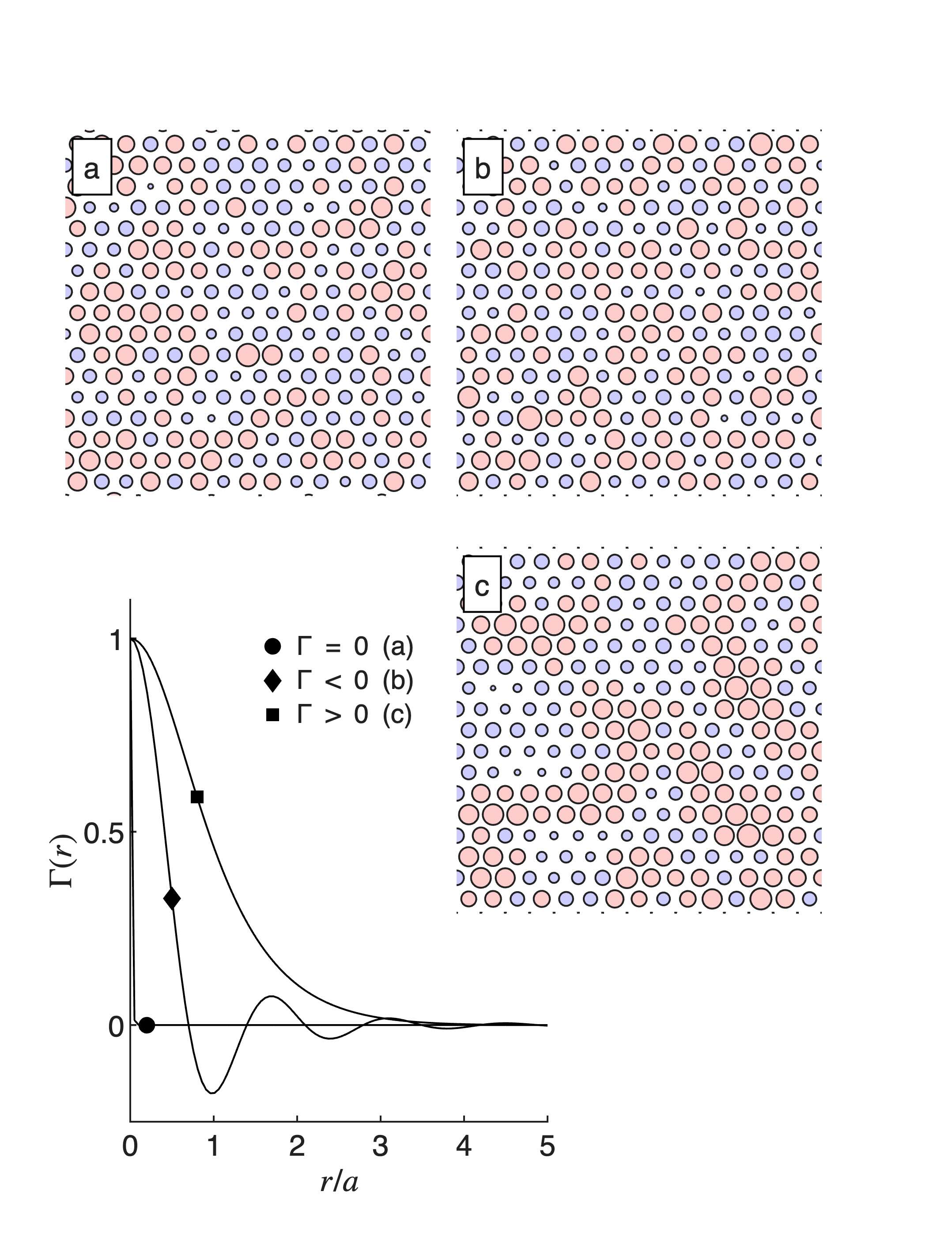}
\caption{Examples of polydispersed mesopore networks, with no spatial correlation (a), negative correlations between first neighbors (b), and positive correlations (c), together with the corresponding spatial dependence of the size correlation $\Gamma(r)$. In the realizations, pores larger or smaller than the average size are colored in red or blue, respectively, to make the correlations more visible.}
\label{fig:polydispersed_correlated}
\end{figure}

Here, we consider a more general situation where the sizes of neighboring mesopores may be correlated. This notably enables us to address situations where large mesopores would be preferentially surrounded by smaller ones as in Fig. \ref{fig:polydispersed_correlated}b, or where mesopores with different sizes would be spatially segregated as in Fig. \ref{fig:polydispersed_correlated}c. The correlation between the sizes of two mesopores with radii $R_1$ and $R_2$ is quantified by a correlation coefficient defined as
\begin{equation} \label{eq:Gamma_def}
\Gamma = \frac{1}{\sigma^2_R} \langle (R_1 - R_m) (R_2 - R_m) \rangle
\end{equation}
where $R_m$ is the average value of the radius and $\sigma_R$ its standard deviation. 

In the situations of interest to us, the size correlation depends on the distance between the considered mesopores, say $\Gamma(r)$. Because the size of a given mesopore is necessarily perfectly correlated with itself, $\Gamma(0)=1$, and $\Gamma(r)$ converges to 0 over large distances $r$. The function $\Gamma(r)$ can in principle take any value between +1 and about -0.217 in three-dimensional space, but there are strict constraints that a function must satisfy to be a realizable spatial correlation function \cite{Lantuejoul:2002}. For example, strong anti-correlations between first-neighbor mesopores necessarily induce positive correlations between second neighbors, etc. so that the only possible way to achieve strong anti-correlations is through an oscillatory $\Gamma(r)$. In the rest of the paper, we use the following model \cite{Gommes:2008,Gommes:2018B}
\begin{eqnarray} \label{eq:Gamma_r}
\Gamma(r) = \frac{\sin( 2 \pi r/\xi_R)}{2 \pi r/\xi_R} \times \frac{1}{\textrm{cosh}(r/l_R)}
\end{eqnarray}
which is realizable in both 3D and 2D and comes with two parameters $l_R$ and $\xi_R$. The first factor in Eq. (\ref{eq:Gamma_r}) controls the positive or negative nature of the first-neighbor correlation, depending on the sign of $\sin(2\pi a /\xi_R)$. The second factor controls the range of the correlation through parameter $l_R$. The structure with negative correlations in Fig. \ref{fig:polydispersed_correlated}b, was obtained by setting $\xi_R \simeq 1.4 a $  so that the first negative lobe of $\Gamma(r)$ is centered on $r=a$, and with the large value $l_R \simeq 6 \xi_R$ so as not to dampen the oscillations. Positively correlated sizes in Fig. \ref{fig:polydispersed_correlated}c were obtained with a large value $\xi_R \simeq 100 \times a$ to ensure $\sin( 2 \pi a/\xi_R)/(2 \pi a/\xi_R)\simeq 1 $, and limiting the correlation range to $l_R \simeq a$. The case of un-correlated sizes in Fig. \ref{fig:polydispersed_correlated}a is a particular case of positively-correlated sizes, with correlation range much shorter than the inter-pore spacing $l_R \simeq a/100$.

To calculate the scattering of correlated structures like in Fig. \ref{fig:polydispersed_correlated}, the mesopore covariogram $K_m(\mathbf{r})$ introduced in Sec. \ref{sec:mesopores} has to be generalized (see also Fig. \ref{fig:covariogram}). We use the notation $K_m^{\{\Gamma\}}(\mathbf{r})$ for the intersection volume of two randomly-sized mesopores at distance $\mathbf{r}$ from one another, where $\Gamma$ is their size correlation coefficient. With this notation, the mesopore correlation function from Fig. \ref{fig:Cm_polydispersed} can be written as
\begin{align} \label{eq:CmSha_2}
C_m(\mathbf{r}) &= \frac{1}{v} \left( \Sha \ast K^{\{ 0 \})}_m \right) (\mathbf{r}) \cr
&+ \frac{1}{v} \sum_{\mathbf{r}_n } \left[ K^{\{\Gamma(\mathbf{r}_n) \}}_m(\mathbf{r}-\mathbf{r}_n) - K^{\{0\}}_m(\mathbf{r}-\mathbf{r}_n) \right]
\end{align}
where the first term assigns the uncorrelated value $K^{\{ 0\}}_m(\mathbf{r})$ to all periodicities, and the sum on the second line is a correction to that default value. In the classical assumption of uncorrelated sizes, the sum reduces to its first term $[K^{(1)}_m(\mathbf{r}) - K^{\{0\}}_m(\mathbf{r})]$ because $\Gamma(\mathbf{r}_n) = 0$ for all finite $\mathbf{r}_n$ \cite{Forster:2005,Gommes:2016}. In the case of non-trivial size correlations, the sum contains infinitely many terms, the magnitude of which decreases to 0 over increasing distances $\mathbf{r}_n$ as described by the function $\Gamma(|\mathbf{r}_n|)$. In practice, size correlations are not expected to extend beyond the first few neighbors, so that only the first few terms in the sum are expected to be significant. 

The generalized covariogram $K_m^{\{ \Gamma \} }(\mathbf{r})$ results from the convolution of two pores with radii, say $R_1$ and $R_2$, averaged over a bivariate size distribution $f_\Gamma(R_1,R_2)$. The Fourier transform of $K_m^{\{ \Gamma \} }(\mathbf{r})$ is therefore the average of a product, for which we introduce the notation
\begin{equation} \label{eq:generalized_formfactor}
\langle F^2_m(q) \rangle_{\Gamma} = \iint F_m(q,R_1) F_m(q,R_2)  f_\Gamma(R_1,R_2) \textrm{d}R_1 \textrm{d}R_2 
\end{equation}
where $F_m(q,R)$ is the scattering amplitude of a mesopore with size $R$. A particular case of that definition is $\langle F^2_m(q) \rangle_0 = \langle F_m(q) \rangle^2$, which is the function that enters Eq. (\ref{eq:I_simple_cases}). And for the specific value $\Gamma=1$ the function $\langle F^2_m(q) \rangle_1$ coincides with the mesopore form factor. An efficient procedure for the calculation of $\langle F^2_m(q) \rangle_{\Gamma}$ for bivariate Gaussian distribution and arbitrary $\Gamma$ is presented in Appendix \ref{sec:Mehler}, based on an expansion of the bivariate distribution $f_\Gamma(R_1,R_2)$ as a series of Hermite polynomials.

With the notation $\langle F^2_m(q) \rangle_{\Gamma}$, the expression of the scattering cross-section in Eq. (\ref{eq:I_final}) eventually takes the following modified form 
\begin{align} \label{eq:I_final_poly}
I(q) &= \theta_g b_S^2 \left[ \frac{\pi H}{q} \right] 
 \Bigg\{
(1- \langle \phi_m \rangle )^2 \langle V_g^2 \rangle P_g(q) + \frac{\langle V_g \rangle}{v} \langle F^2_m(q) \rangle_0  Z_g(q) \cr
& + \frac{\langle V_g \rangle }{v} \sum_{n} m_n  \frac{\sin(q r_n)}{q r_n} \left[ \langle F^2_m(q) \rangle_{\Gamma(r_n)} -  \langle F^2_m(q) \rangle_0 \right]
\Bigg\}
\end{align}
where $\langle \phi_m \rangle^2 = \langle F^2_m(0) \rangle_0/v^2$ is the squared average mesopore fraction in each unit cell. In the third term, the sum on $n$ is on all distances in the lattice, including the origin, and $m_n$ is their multiplicities (identical to Eq. \ref{eq:Zg_avg}).  When writing the third term in this equation, we have assumed that the grains are much larger than the mesopores - same as in Eq. (\ref{eq:I_final}) - and that the size correlations extend over distances shorter than the grains. Should the latter assumption not hold, the factor $\langle V_g \rangle $ should be moved into the sum and replaced by the grain covariogram $K_g(r_n)$. In the case of a 3D lattice, the factor $\pi H/q$ in Eq. (\ref{eq:I_final_poly}) is removed. In the case of a 2D lattice, that factor is kept and the cardinal sine function is replaced by the Bessel function $J_0(q r_n)$.

\begin{figure}
\centering
\includegraphics[width=8.0cm]{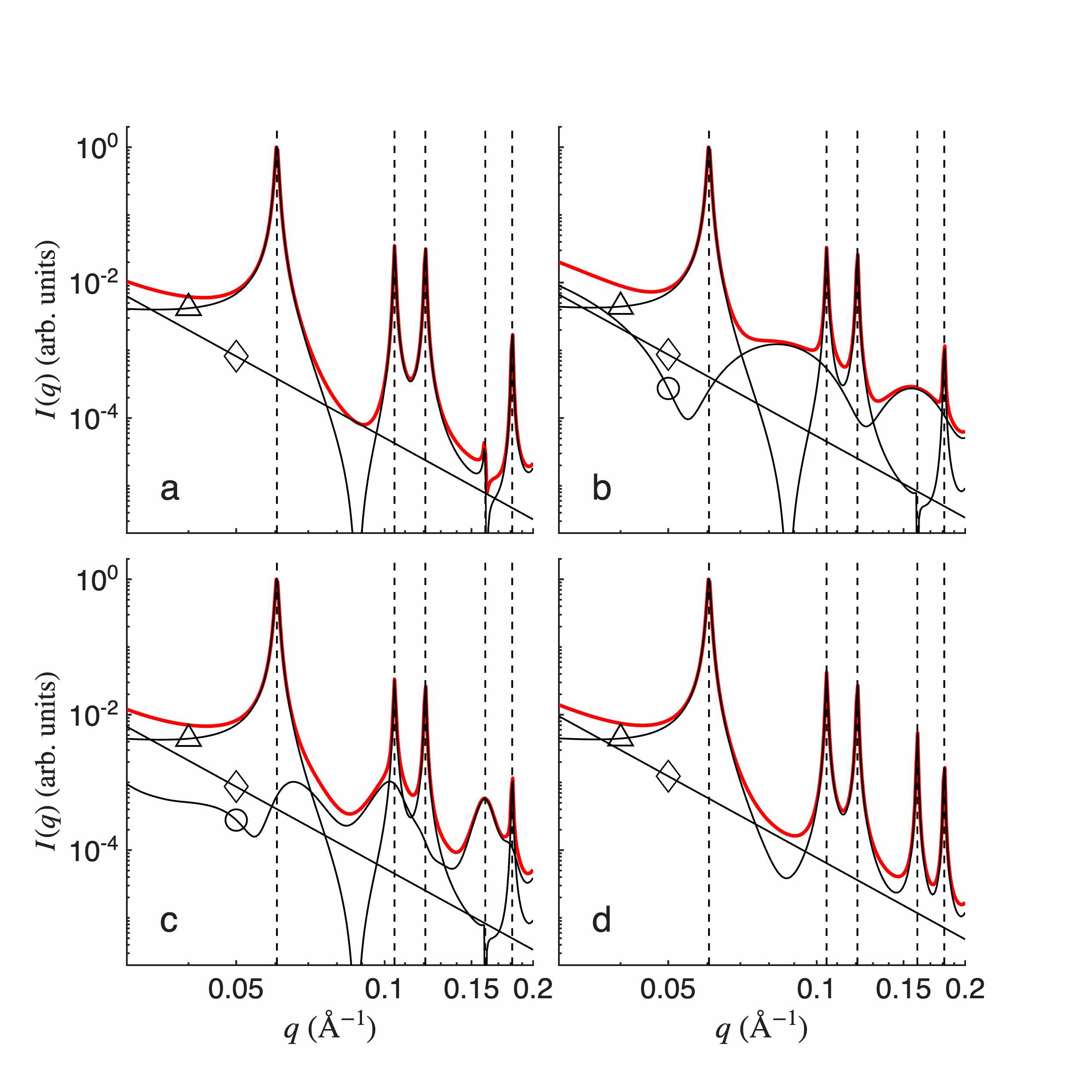}
\caption{Effect of spatially-correlated mesopore size distribution on scattering peak intensities. (a): Monodisperesed mesopores with hexagonal lattice with $a=120$ \AA \ and $R_m=43.6$ \AA, tuned to extinguish the fourth scattering peak; (b): same as (a) with $\sigma_R/R_m = 0.1$ and uncorellated sizes; (c): same as (b) with positively correlated sizes with $l_R = a$; (d): case of inter-grain size polydispersity, corresponing to $l_R \to \infty$. The three contributions to the scattering (solid red line) are those from the grain ($\diamond$), the mesopores ($\triangle$), and the background ($\circ$), corresponding to the third term in Eq. (\ref{eq:I_final_poly}), when relevant. The vertical dashed lines are the expected position of the Bragg peaks. }
\label{fig:I_polydispersity}
\end{figure}

To illustrate the scattering consequences of polydispersity and of mesopore-size correlation, consider the case of a hexagonal lattice in Fig. \ref{fig:I_polydispersity}. The case of monodispersed mesopores is shown in Fig. \ref{fig:I_polydispersity}a, where the radius $R_m$ was chosen so that the zero of $\langle F^2_m(q) \rangle_0$ matches the fourth peak in $Z_g(q)$. In other words, the fourth scattering peak is deliberately extinguished. When polydispersity is added, the main difference is in the background scattering, corresponding to the third term in Eq. (\ref{eq:I_final_poly}). In the case of uncorrelated sizes (Fig. \ref{fig:I_polydispersity}b), the sum is limited to $n=0$ because $\Gamma(r_n)=0$ for any other $n$. For spatially-correlated sizes all the terms in the series are active. The case of positive correlation is illustrated in (Fig. \ref{fig:I_polydispersity}c), obtained with $\xi_R = 100 a$ and $l_R = a$. Interestingly, the extinguished fourth-order Bragg peak reappears in that case, through the effect of the background scattering. The case of negative spatial correlations  (see Fig. \ref{fig:polydispersed_correlated}) is not shown in Fig. \ref{fig:I_polydispersity} because it leads to Bragg peak intensities visually indistinguishable from those of the uncorrelated case.

The last case shown in Fig. \ref{fig:I_polydispersity}d is that of perfectly correlated sizes, corresponding to $\Gamma(r) \simeq 1$ over distances larger than the grains. In that case the assumptions underlying Eq. (\ref{eq:generalized_formfactor}) do not hold, and the factor $\langle V_g \rangle $ in front of the third term has to be moved into the sum and replaced by the distance-dependent $K_g(r_n)$. This eventually leads to the following scattering intensity
\begin{align} \label{eq:I_final_polygrain}
I(q) = \theta_g b_S^2 \left[ \frac{\pi H}{q} \right] 
 \Bigg\{
\langle (1-\phi_m)^2 \rangle \ \langle V_g^2\rangle P_g(q) + \frac{\langle V_g \rangle}{v} \langle F^2_m(q) \rangle_1  Z_g(q)
\Bigg\}
\end{align}
where the peak intensities are now controlled by the true form-factor $\langle F^2_m(q) \rangle_1 = \langle F^2_m(q) \rangle$. Equation (\ref{eq:I_final_polygrain}), which is obtained here as the high-correlation limit of Eq. (\ref{eq:I_final_poly}), is physically equivalent to the incoherent scattering of a collection of grains, each of which has monodispersed yet different mesopore sizes. Note how the extinct fourth order scattering peak is fully present in the scattering pattern of Fig. \ref{fig:I_polydispersity}d, because $\langle F^2_m(q) \rangle_1$ does not vanish for any finite $q$.

It also interesting to reconsider the classical mesopore size analysis of Eq. (\ref{eq:I_simple_cases}) in the more general context of Eq. (\ref{eq:I_final_poly}). It was implicit there that the mesopore sizes were spatially uncorrelated and this explains the factor $\langle F_m(q_{hkl}) \rangle^2$. As an alternative choice, one could assume that the peak intensities are controlled by the true form-factor $\langle F^2_m(q_{hkl}) \rangle$, but this is equivalent to assuming that the mesopore size polydispersity results exclusively from their inter-grain variability.

Mesopore size polydispersity has also an effect on the low-$q$ scattering, as illustrated in Fig. \ref{fig:I_OMM_disorder}b$_1$ for SBA-16 and Fig. \ref{fig:I_OMM_disorder}b$_2$ for SBA-15. The main contribution visible in this figure is an additional background scattering, resulting from the third term in Eq. (\ref{eq:I_final_poly}). The situation of uncorrelated sizes, $\Gamma=0$, leads to a continuous extra scattering that is mostly visible on the left of the main scattering peak, and is hidden behind the grain scattering at lower $q$. For negatively correlated sizes, $\Gamma < 0$ the extra scattering exhibits a weak peak corresponding to the quasi-periodicity visible in Fig. \ref{fig:polydispersed_correlated}b. In the case of positive correlations, $\Gamma > 0$, the extra scattering is pushed towards lower $q$, corresponding to the large groups of mesopores with similar sizes visible in Fig. \ref{fig:polydispersed_correlated}c. Interestingly, the background scattering immediately left of the main scattering peak is significantly reduced in that case. This results from the reduced density fluctuations, which are attenuated at that scale by the positive size correlations. 
 
\subsubsection{Lattice distortion}
\label{sec:distortion}

\begin{figure}
\centering
\includegraphics[width=7.5cm]{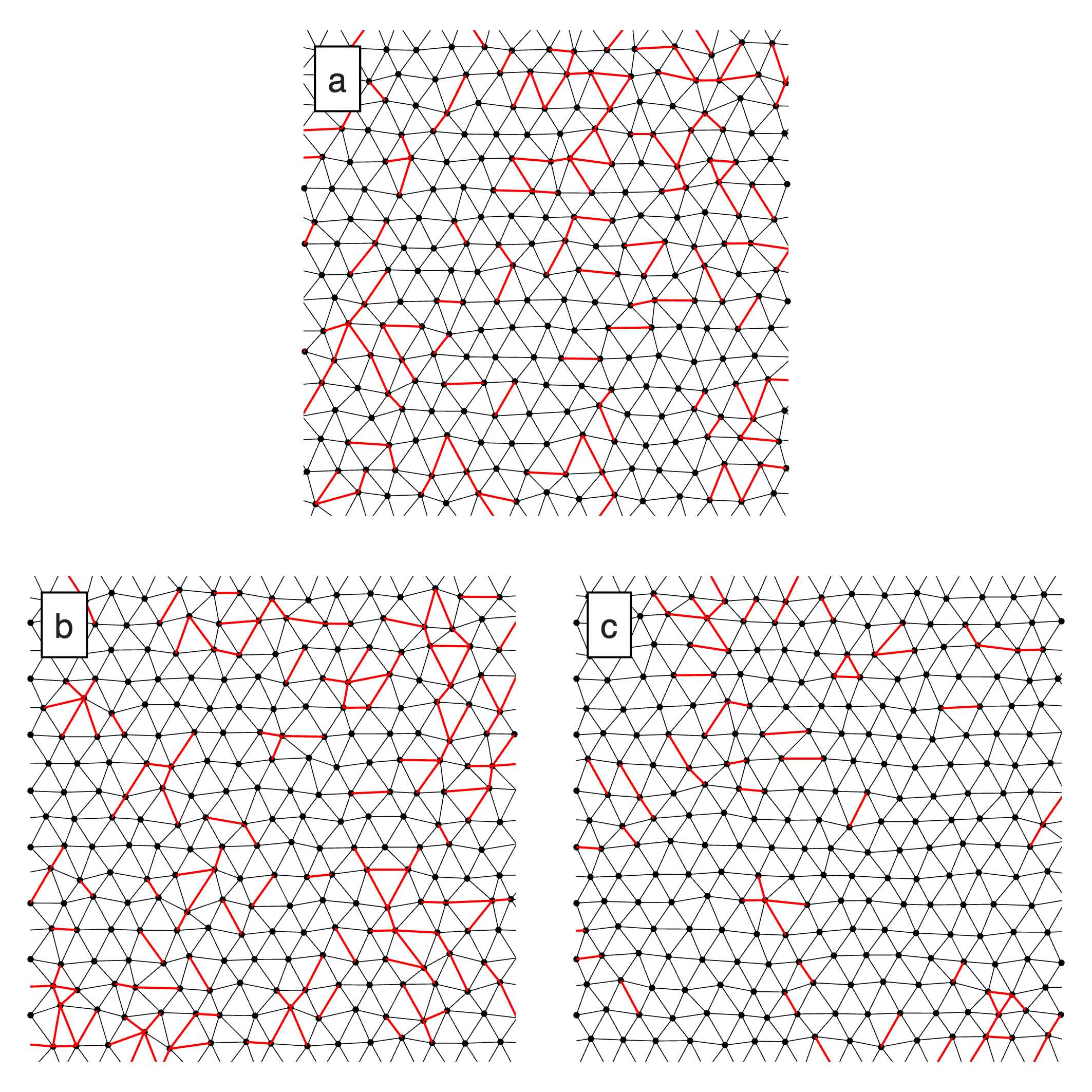}
\caption{Examples of distorted hexagonal lattices with $\sigma_a/a = 0.1$ and uncorrelated displacements corresponing to the classical Debye-Waller model (a), anti-correlated displacements (b), and positively-correlated displacements (c). The first-neighbor distances smaller than $a-2\sigma_a$ or larger than $a+2 \sigma_a$ are shown in red to highlight the lattice distortion.}
\label{fig:lattice_distortion}
\end{figure}

The third and last structural non-ideality we consider concerns the random deviations between the actual mesopore positions and the nodes of the ideal lattice. In the case of SBA-15, this type of disorder was directly evidenced by electron microscopy \cite{Gommes:2009}. The classical approach to capture the scattering consequences of this type of lattice distortion is the Debye-Waller model \cite{Kittel:2005,Imperor:2000,Forster:2005}, whereby each mesopore is randomly and independently displaced by a Gaussian deviation with zero average and standard deviation $\sigma_a$. This situation is illustrated in Fig. \ref{fig:lattice_distortion}a for a hexagonal lattice and $\sigma_a/a = 1/10$. As discussed in Eq. (\ref{eq:I_simple_cases}) this type of disorder decreases the intensity of the scattering peaks without deforming them; it also contributes to a well-understood background scattering \cite{Forster:2005}. We here generalize the discussion by considering the possibility of spatially-correlated displacements.

To put this mathematically, let us assume that each mesopore in an otherwise perfect and infinite lattice is displaced by a random vector $\mathbf{\delta}_n$, each component of which - in the $x$, $y$ and $z$ directions - is an independent Gaussian-distributed variable with average 0 and standard deviation $\sigma_a$. To allow for correlated distortions, each component of the deformation $\mathbf{\delta}$ is treated as an independent Gaussian random field, with a given spatial correlation function $\Gamma(r)$. For convenience, we later consider the same functional dependence as in Eq (\ref{eq:Gamma_r}), with parameter $l_a$ controlling the range of the correlation, and $\xi_a$ controlling the sign of the first-neighbor correlation. An example of anti-correlated displacements is provided in Fig. \ref{fig:lattice_distortion}b. In that case, the random displacements of two neighboring mesopores are likely to point in opposite directions, resulting in very distorted lattices. In the opposite case of Fig. \ref{fig:lattice_distortion}c, the displacements are positively correlated, so that regions of the lattice smaller than the correlation length $l_a$ appear to be randomly translated, but minimally distorted. This makes this type of deformation qualitatively similar to a so-called paracrystalline order \cite{Hindeleh:1991}.

The scattering consequence of this type or lattice deformation is captured directly from the definition of $Z_g^{+}(\mathbf{q})$ in Eq. (\ref{eq:Zg_0}), by replacing the inter-pore distances $\mathbf{r}_n$ in the function $\Sha(\mathbf{r})$ by $\mathbf{r}_n + \mathbf{\Delta}_n$ where $\mathbf{\Delta}_n$ is the difference of the two random displacements of individual mesopores. The so-modified function $Z_g^{+}(\mathbf{q})$ can be written as
\begin{equation} \label{eq:Z_DW_0}
\tilde Z^{+}_g (\mathbf{q}) \simeq 1 + \frac{1}{\langle V_g \rangle } \sum_{n \neq 0} e^{- i \mathbf{q} \cdot \mathbf{r}_n} \times K_g(\mathbf{r}_n) \ e^{- i \mathbf{q} \cdot \mathbf{\Delta}_n}
\end{equation}
where the term corresponding to $\mathbf{r}_n = 0$ was pulled out of the sum, because $\mathbf{\Delta}_0=0$. Moreover, we have also written $K_g(\mathbf{r}_n + \mathbf{\Delta}_n ) \simeq K_g(\mathbf{r}_n)$ because the displacements are necessarily much smaller than the grain.   

\begin{figure}
\centering
\includegraphics[width=6cm]{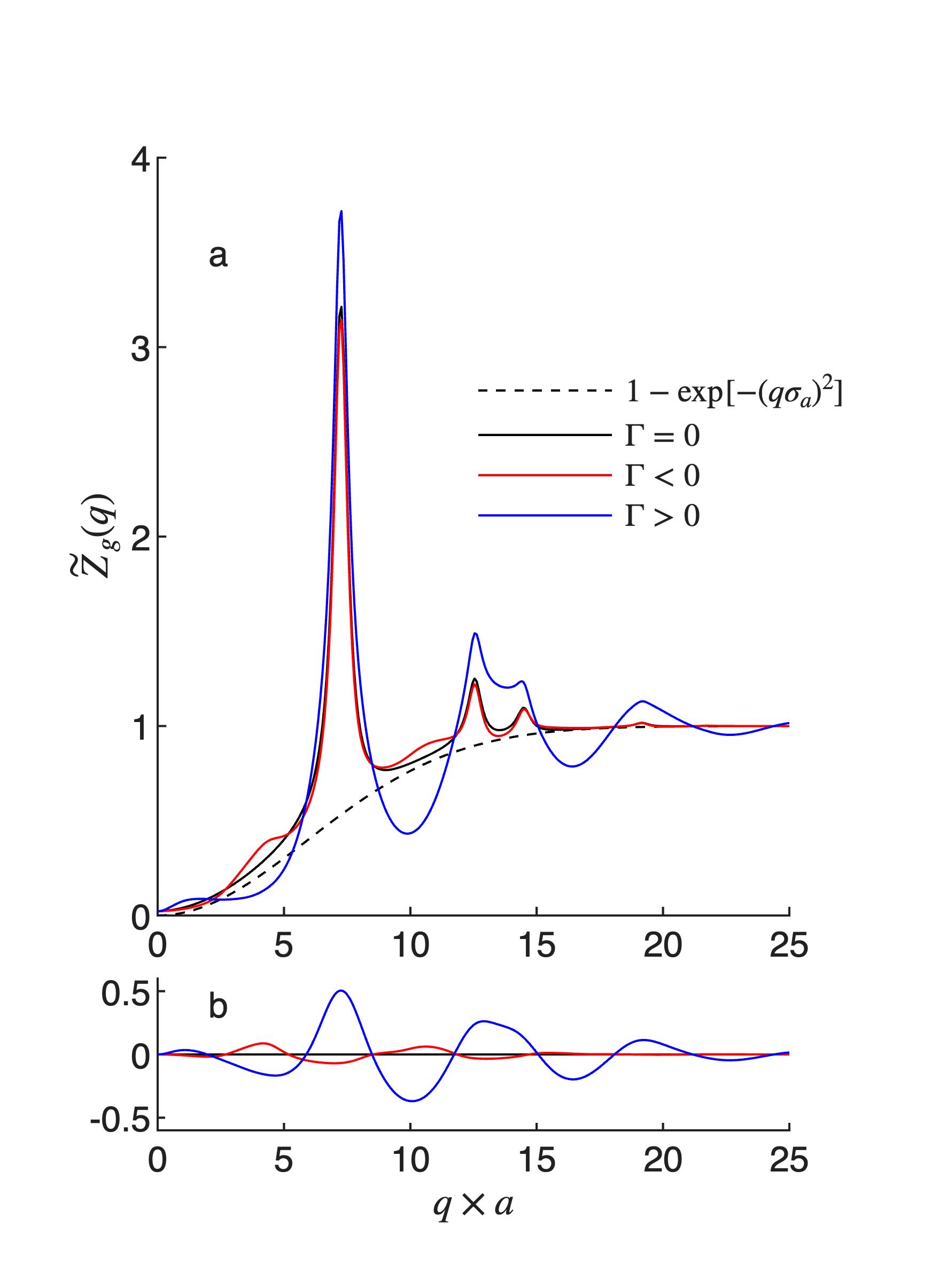}
\caption{Structure factor of a distorted hexagonal lattice with $\sigma_a/a = 0.1$ and various types of spatial correlations (a), corresponding to the realizations of Fig. \ref{fig:lattice_distortion}. The case $\Gamma = 0$ is identical to the classical Debye-Waller model, and the correction for spatial correlation (last term in Eq. \ref{eq:Z_DW_2}) are plotted in panel b.}
\label{fig:Z_lattice_distortion}
\end{figure}

Because the individual random displacements of two mesopores at distance $\mathbf{r}_n$ obey a bivariate Gaussian distribution with standard deviation $\sigma_a $ and correlation $\Gamma_n = \Gamma(\mathbf{r}_n)$, any component of the displacement difference $\mathbf{\Delta}_n$ obeys a univariate Gaussian distribution with standard deviation $\sqrt{2 (1-\Gamma_n)} \sigma_a$. This holds in particular for the component of $\mathbf{\Delta}_n$ parallel to $\mathbf{q}$, relevant to $\exp[- i \mathbf{q} \cdot \mathbf{\Delta}_n]$, which has therefore the average value 
\begin{equation}
\langle e^{- i \mathbf{q} \cdot \mathbf{\Delta}_n } \rangle = e^{- (1 - \Gamma_n) (q \sigma_a)^2}
\end{equation}
Using this average value in Eq. (\ref{eq:Z_DW_0}) leads to
\begin{equation} \label{eq:Z_DW_1}
\tilde Z^{+}_g (\mathbf{q}) \simeq 1 + \frac{1}{\langle V_g \rangle} \sum_{n \neq 0} e^{- i \mathbf{q} \cdot \mathbf{r}_n} \times K_g(\mathbf{r}_n) \ e^{- (1 - \Gamma_n) (q \sigma_a)^2}
\end{equation}
In the particular case of uncorrelated displacements, a closed-form expression is obtained. Indeed, assuming $\Gamma_n = 0$ for all $n \neq 0$, Eq. (\ref{eq:Z_DW_1}) takes the classical form of the Debye-Waller structure-factor \cite{Kittel:2005,Forster:2005}
\begin{equation} \label{eq:DW}
Z^{(DW)}_g(q)  = 1 + e^{-(q \sigma_a)^2} \times ( Z_g(q)  - 1)
\end{equation}
where $Z_g(q)$ is the structure factor of the undistorted lattice. Note that Eq. (\ref{eq:Z_DW_1}) predicts that $Z^{+}_g(\mathbf{q})$ is not affected at all by lattice distortion for small values of $q \sigma_a$. Therefore, the correction required to pass from $Z_g^{+}(q)$ to $Z_g(q)$ is identical in the ideal and distorted lattices, and equal to $(\langle V^2_g \rangle /(v \langle V_g \rangle) P_g(\mathbf{q})$, and this justifies writing Eq. (\ref{eq:DW}) for $Z_g(q)$. The Debye-Waller structure factor of the hexagonal lattice is illustrated in Fig. \ref{fig:Z_lattice_distortion} with the label $\Gamma = 0$. The Debye-Waller exponential factor in Eq. (\ref{eq:DW}) is identical to one in Eq. (\ref{eq:I_simple_cases}); it contributes to reducing the intensity of the scattering peaks, and making $Z_g(q)$ converge to 1 as soon as $q \sigma_a$ is much larger than one. 

In the general case of correlated distortion, Eq. (\ref{eq:Z_DW_1}) does not reduce to a simple analytical form, but the sum can be evaluated numerically for any lattice and any correlation function $\Gamma(r)$. The calculations are made numerically easier by subtracting the Debye-Waller value from Eq. (\ref{eq:Z_DW_1}), and writing
\begin{align} \label{eq:Z_DW_2}
\tilde Z_g (\mathbf{q}) & = [1 -  e^{-(q \sigma_a)^2} ]  + e^{-(q \sigma_a)^2} \times Z_g(q)  \cr
& + e^{- (q \sigma_a)^2}   \sum_{n \neq 0} e^{- i \mathbf{q} \cdot \mathbf{r}_n} \times \frac{K_g(\mathbf{r}_n)}{\langle V_g \rangle} \ 
\left[ e^{ (q \sigma_a)^2 \Gamma (\mathbf{r}_n) } - 1 \right]
\end{align}
where the complex exponential can be replaced by $\sin(q r_n)/(q r_n)$ for a 3D lattice and by $J_0(q r_n)$ for a 2D lattice. In Eq. (\ref{eq:Z_DW_2}) the sum is limited to values of $n$ where $\Gamma(\mathbf{r}_n)$ is significantly different than 0, which are generally far fewer than required in Eq. (\ref{eq:Z_DW_1}). Moreover, the factor $e^{-(q \sigma_a)^2}$ in front of the sum makes the expression immune to numerical instabilities at large $q$.

The structure factors calculated from Eq. (\ref{eq:Z_DW_2}) are plotted in Fig. \ref{fig:Z_lattice_distortion} for two distorted hexagonal lattices with negative and positive spatial correlations, and it is compared with the non-correlated Debye-Waller case ($\Gamma =0$). The contribution of spatial correlations to $\tilde Z_g(q)$, corresponding to the second line in Eq. (\ref{eq:Z_DW_2}) are shown in the bottom panel of the figure. The case of negatively-correlated displacements ($\Gamma < 0$) differs minimally from the Debye-Waller case. The main difference is a slight bump that appears left of the first-order peak, which results from the pseudo-periodicities inherent to any negative spatial correlation. The case of positive correlations ($\Gamma > 0$) is more interesting. Adding positive spatial correlation to the random displacements, for a given $\sigma_a$, enhances the peak amplitudes in the structure factor. This can be understood by noting that correlated displacements are equivalent to random translations, which locally preserves the periodicity (see Fig. \ref{fig:lattice_distortion}c). The peaks, however, are very much deformed and broadened.

The scattering by the entire OMM structure with distorted lattice is obtained by replacing $Z_g(q)$ in Eq. (\ref{eq:I_final}) by the distorted value $\tilde Z_g(q)$ from Eq. (\ref{eq:Z_DW_2}). The so-obtained scattering patterns are plotted in Fig. \ref{fig:I_OMM_disorder}c$_1$ and \ref{fig:I_OMM_disorder}c$_2$, for SBA-16 and SBA-15. The scattering patterns at high-$q$ are not very sensitive to spatial correlation effects, and the effect of distortion is well captured by the Debye-Waller model. Mostly, the individual peaks are blunted away and they are replaced by a smoother scattering that follows the mesopore scattering $|F_m(q)|^2$. The low-$q$ scattering is much more dependent on correlations. In particular, positive correlations lead to a very asymmetric first scattering peak (see $\Gamma > 0$ curves), which results from the combined effect of peak broadening and its multiplication by $|F_m(q)|^2$. The asymmetric peak observed in Fig. \ref{fig:I_OMM_disorder}b$_1$ for $\Gamma > 0$ is reminiscent of the one observed experimentally in SBA-16 (see Fig. \ref{fig:SAXS_model_0}a), as we discuss shortly.


\section{Discussion}
\label{sec:discussion}

Gathering all structural characteristics of ordered mesoporous materials that we considered, their small-angle scattering intensity can be written as follows. In the case of a material with a 3D lattice, like SBA-16, the scattering is
\begin{align} \label{eq:I_final_3D}
I(q) &= \theta_g \left[ b_S+\phi_\mu(b_\mu-b_S) \right]^2 
 \Bigg\{
(1- \langle \phi_m \rangle )^2 \langle V_g^2 \rangle P_g(q) \cr
& + \frac{\langle V_g \rangle}{v} \langle F^2_m(q) \rangle_0 \ \tilde Z_g(q) \cr
& + \frac{\langle V_g \rangle }{v} \sum_{n} m_n  \frac{\sin(q r_n)}{q r_n} \left[ \langle F^2_m(q) \rangle_{\Gamma(r_n)} -  \langle F^2_m(q) \rangle_0 \right]
\Bigg\} \cr
& + \theta_g \langle V_g \rangle (1- \langle \phi_m \rangle ) [b_S-b_\mu]^2 I_\mu(q)
\end{align}
where the scattering amplitude of the mesopore $F_m(q)$, is that of a spherical pore. In the case of a material with a 2D lattice, like SBA-15, the scattering is
\begin{align} \label{eq:I_final_2D}
I(q) &= \theta_g \left[ b_S+\phi_\mu(b_\mu-b_S) \right]^2 \left[ \frac{\pi H}{q} \right] 
 \Bigg\{
(1- \langle \phi_m \rangle )^2 \langle V_g^2 \rangle P_g(q) \cr
& + \frac{\langle V_g \rangle}{v} \langle F^2_m(q) \rangle_0 \ \tilde Z_g(q) \cr
& + \frac{\langle V_g \rangle }{v} \sum_{n} m_n  J_0(q r_n) \left[ \langle F^2_m(q) \rangle_{\Gamma(r_n)} -  \langle F^2_m(q) \rangle_0 \right]
\Bigg\} \cr
& + \theta_g H \langle V_g \rangle (1- \langle \phi_m \rangle) [b_S-b_\mu]^2 I_\mu(q)
\end{align}
where the all $q$-dependent quantities in the curled brackets are 2D Fourier transforms, capturing the structures within the cross-section of the grains. In particular, the scattering amplitude of the mesopores $F_m(q)$ is that of a disk. Moreover, the volumes have to be understood as areas. This holds for the area of the grain cross section $V_g$, as well as for the area of the 2D unit cell $v$; $H$ is the dimension of the grain in the direction orthogonal to the cross section. With these notations, the product $H \langle V_g \rangle$ in the last term is the true volume of the grain. Before using Eqs (\ref{eq:I_final_3D}) and (\ref{eq:I_final_2D}) to analyze the experimental scattering patterns of SBA-16 and SBA-15 from Fig. \ref{fig:SAXS_data}, we sum up hereafter the structural significance of each term, as well as their interconnections. 

The first term in the curled brackets of Eqs (\ref{eq:I_final_3D}) and (\ref{eq:I_final_2D}) accounts for the scattering of the grains as a whole. In most practical cases, the grains are much larger than the lower resolution of the scattering instrument, so that only the Porod scattering of the grain is observed, namely
\begin{eqnarray}
\left. 
\begin{array}{l}
\langle V_g^2 \rangle P_g(q) \cr
[\pi H/q] \times \langle V_g^2 \rangle P_g(q) 
\end{array} \right\} \simeq 2 \pi \langle A_g \rangle q^{-4}
\end{eqnarray}
where $\langle A_g \rangle$ is the average outer area of the grain. In our derivations, we assumed that the grains had an exponential covariogram (see 
Eq. \ref{eq:Kg_exp}) so that all characteristics of the grains are captured by a unique characteristic length $L_g$. See in particular Eq. (\ref{eq:Vg}) for 3D grains, and Eq. (\ref{eq:Vg_2D}) for the 2D cross-section of anisotropic grains.

The second term in the curled brackets of Eqs (\ref{eq:I_final_3D}) and (\ref{eq:I_final_2D}) is the one that underlies the classical pore size analysis in Fig. \ref{fig:SAXS_peaks}. The subscript 0 in the generalized form factor $\langle F^2_m(q) \rangle_0$ points to the fact that the function characterizes two mesopores with uncorrelated sizes; it is equivalent to $\langle F_m(q) \rangle^2$ in Eq. (\ref{eq:I_simple_cases}). The structure factor $\tilde Z_g(q)$ is that of a possibly distorted lattice. This includes the classical Debye-Waller type of distortion, as well as more complex deformation wherein the random displacements of the mesopores are spatially correlated. These effects are illustrated in Figs. \ref{fig:lattice_distortion} and \ref{fig:Z_lattice_distortion}, and they are quantitively captured by Eq. (\ref{eq:Z_DW_2}). The minimal set of structural parameters that enter this term are: the radius of the mesopores $R_m$, the lattice parameter $a$, and the grain size $L_g$ (which controls the width of the peaks). Note that the volume of the unit cell $v$ is not an independent parameter, as it is obtained from $a$. For polydispersed mesopores the standard deviation $\sigma_R$ is also needed. For distorted lattices, the amplitude of the deviation $\sigma_a$ is needed (Debye-Waller disorder), as well as the correlation lengths $\xi_a$ and $l_a$ for more complex deformations.

The third term in the curled brackets of Eqs. (\ref{eq:I_final_3D}) and (\ref{eq:I_final_2D}) characterizes the spatial correlations of mesopore sizes. In the classical case of non-correlated sizes, the sum contains a single term $n=0$ and is responsible for a background scattering proportional to $\langle F^2_m(q) \rangle_1 - \langle F^2_m(q) \rangle_0$ where $\langle F^2_m(q) \rangle_1$ is the form factor of the mesopores. In the case of more complicated structures, as illustrated in Fig. \ref{fig:polydispersed_correlated}, the sum extends over all relevant distances $r_n$. The simple model in Eq. (\ref{eq:Gamma_r}) enables to capture both positive and negative spatial correlations with two parameters $l_R$ and $\xi_R$. 

The fourth term in Eqs. (\ref{eq:I_final_3D}) and (\ref{eq:I_final_2D}) accounts for the microporosity of the walls between neighboring mesopores. The additional structural parameters are the porosity of the wall $\phi_\mu$ and a characteristic size of the mesopores $l_\mu$ related to their surface area through Eq. (\ref{eq:a_mu}). In case the micropores would contain a significant amount of water, this would be reflected in a non-vanishing value for the micropore scattering length density $b_\mu$. Note how $\phi_\mu$ and $b_\mu$ also enter the main factor in front of the curled brackets, because these parameters control the average scattering-length density of the mesopore wall.

\begin{figure}
\centering
\includegraphics[width=7.5cm]{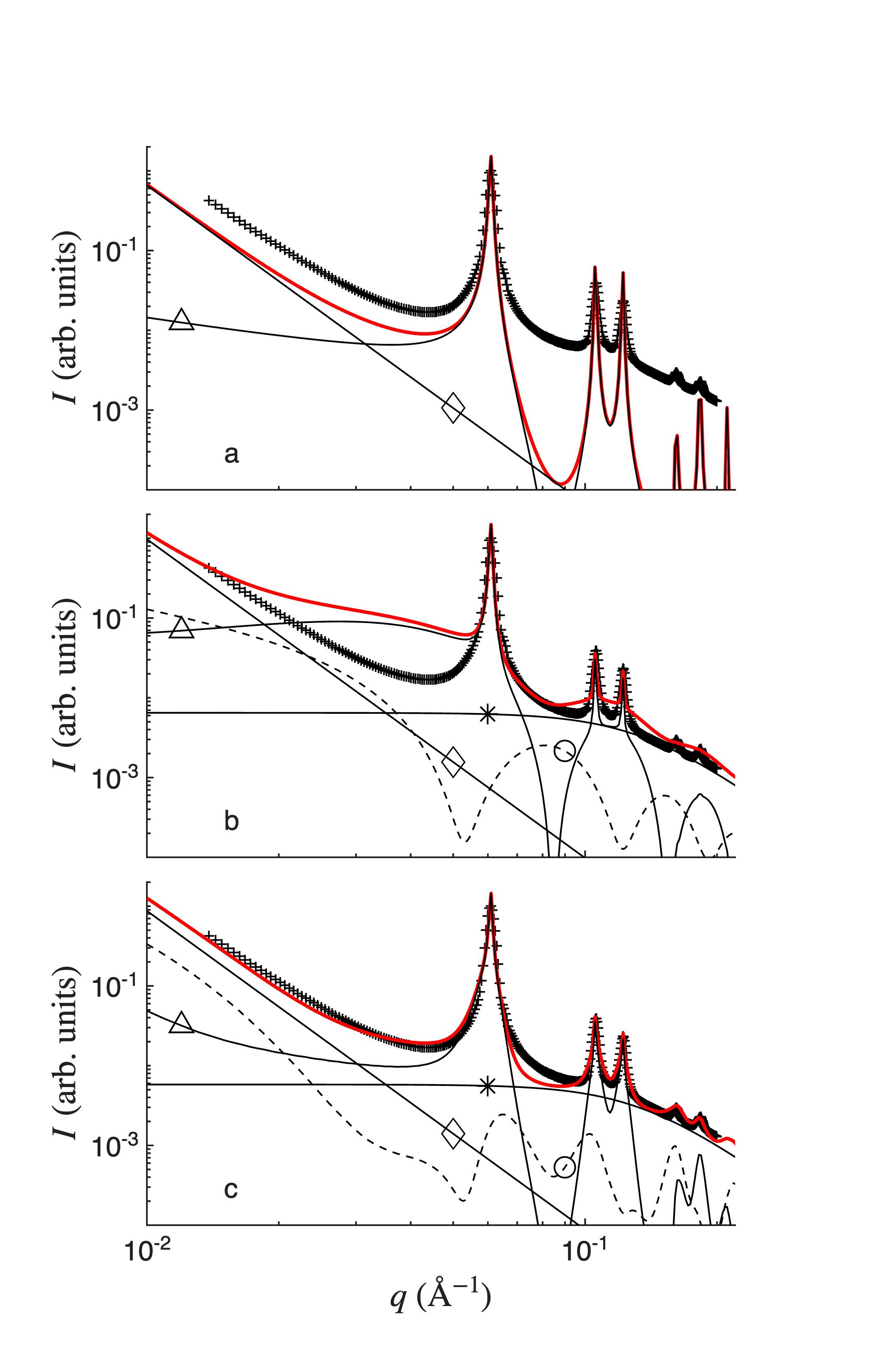}
\caption{Analysis of the SAXS of SBA-15 with increasingly sophisticated structural models. (a): ideal network of monodispersed mesopores in a finite grain (parameters $R_m$, $a$, and $L_g$) ; (b): same as (a), with lattice deformation (Debye-Waller), mesopore polydispersity, and wall microporosity (additional parameters $\sigma_R$, $\sigma_a$, $\phi_\mu$ and $l_\mu$);  (c): same as (b), with spatially-correlated lattice deformations and mesopore sizes (additional parameter $l_R$ and $l_a$). The data are shown as crosses and the model is the solid red line, with contributions from the mesopores $\langle F^2_m(q)\rangle_0 \tilde Z_g(q)$ ($\triangle$), the grain ($\diamond$), the micropores ($*$), and the size polydispersity ($\circ$).}
\label{fig:SBA15_SAXSfit}
\end{figure}

We now use Eqs. (\ref{eq:I_final_3D}) and (\ref{eq:I_final_2D}) to analyze the experimental SAXS patterns in Fig. \ref{fig:SAXS_data}. Because it is a priori unclear which structural characteristics are relevant to SBA-16 and SBA-15, it would not be constructive to perform a direct least-square fit of the data. Instead, we build on the independent characterization data presented in Sec. \ref{sec:characterization}, and proceed by progressively increasing the structural sophistication of the model.

Consider first SBA-15. The simplest model consists in assuming a perfect hexagonal network (lattice parameter $a$) of monodispersed cylindrical mesopores (radius $R_m$) limited to the boundaries of prismatic grain (size $L_g$ and height $H$). The calculated pattern shown in Fig. \ref{fig:SBA15_SAXSfit}a was obtained with the following set of parameters, taken from Tab. \ref{tab:structure}. The lattice parameter $a= 119$ \AA \ was inferred from the position of the first scattering peak. The mesopore radius $R_m = 45$ \AA \ is slightly smaller than the value obtained from nitrogen sorption assuming equilibrium condensation. The grain size $L_g = 2900$ \AA \ is the value inferred from TEM, and the order of magnitude of the grain height was taken to be $H = 5000$ \AA. Because the scattering was measured on relative scale, the first scattering peak was normalized to 1 both in the data and in the model.  As already noticed in Fig. \ref{fig:SAXS_model_0}, this simple structure is not compatible with the scattering data, particularly at high $q$.

Increasing the sophistication of the structural model of SBA-15, we now consider elements of disorder. In particular, we add microporosity with volume fraction $\phi_\mu = 0.21$ and micropore size $d_\mu = 15$ \AA, as obtained from nitrogen sorption in Tab. \ref{tab:structure}. The characteristic length $l_\mu$ of the micropore model is then inferred from Eq. (\ref{eq:d_mu}). Other elements of disorder are the mesopore size polydispersity, for which we assume $\sigma_R/R_m = 0.1$, and a Debye-Waller distortion of the lattice, for which we assume $\sigma_a/a = 0.1$. Both values are comparable both to those in Tab. \ref{tab:structure}, and to those inferred from electron microscopy \cite{Gommes:2009}. The so-calculated scattering pattern is shown in Fig. \ref{fig:SBA15_SAXSfit}b. The overall magnitude of the scattering at high $q$ is now closer to the data, but the fourth and fifth scattering peaks are completely smeared out. At low $q$ the background scattering is also strongly overestimated, by a factor as large as ten. The main contribution to the background is the Debye-Waller disorder.

The highest degree of model sophistication that we consider here consists in adding positive spatial correlation to the lattice distortion and to the mesopore size distribution. The scattering intensities shown in Fig. \ref{fig:SBA15_SAXSfit}c were calculated using the general correlation function in Eq. (\ref{eq:Gamma_r}) for both the mesopore sizes and the displacements of the lattice nodes. To induce positive correlations, large values of parameters $\xi$ were used ($\xi_a=\xi_R=100 \times a$) so as to move the negative lobe of $\Gamma(r)$ beyond the range of the correlation (see Fig. \ref{fig:polydispersed_correlated}). The values of the correlation ranges were then set $l_a = 3 \times a$ and $l_R = a$. The relatively large value of $l_a$ significantly decreases the background scattering, it slightly increases the width of the peaks through a strain-broadening effect, and it enhances the intensity of the higher-order peaks. The latter effect alone is not sufficient to bring back the intensity of the fourth peak to its experimental value. However, the spatial correlation of the mesopore sizes contributes to enhance the intensity of that scattering peak, via a mechanism similar to the one discussed in Fig. \ref{fig:I_polydispersity}. When these effects are not accounted for, the models are generally unable to correctly capture the intensities of the higher-order peaks \cite{Losito:2021}.

\begin{figure}
\centering
\includegraphics[width=7.5cm]{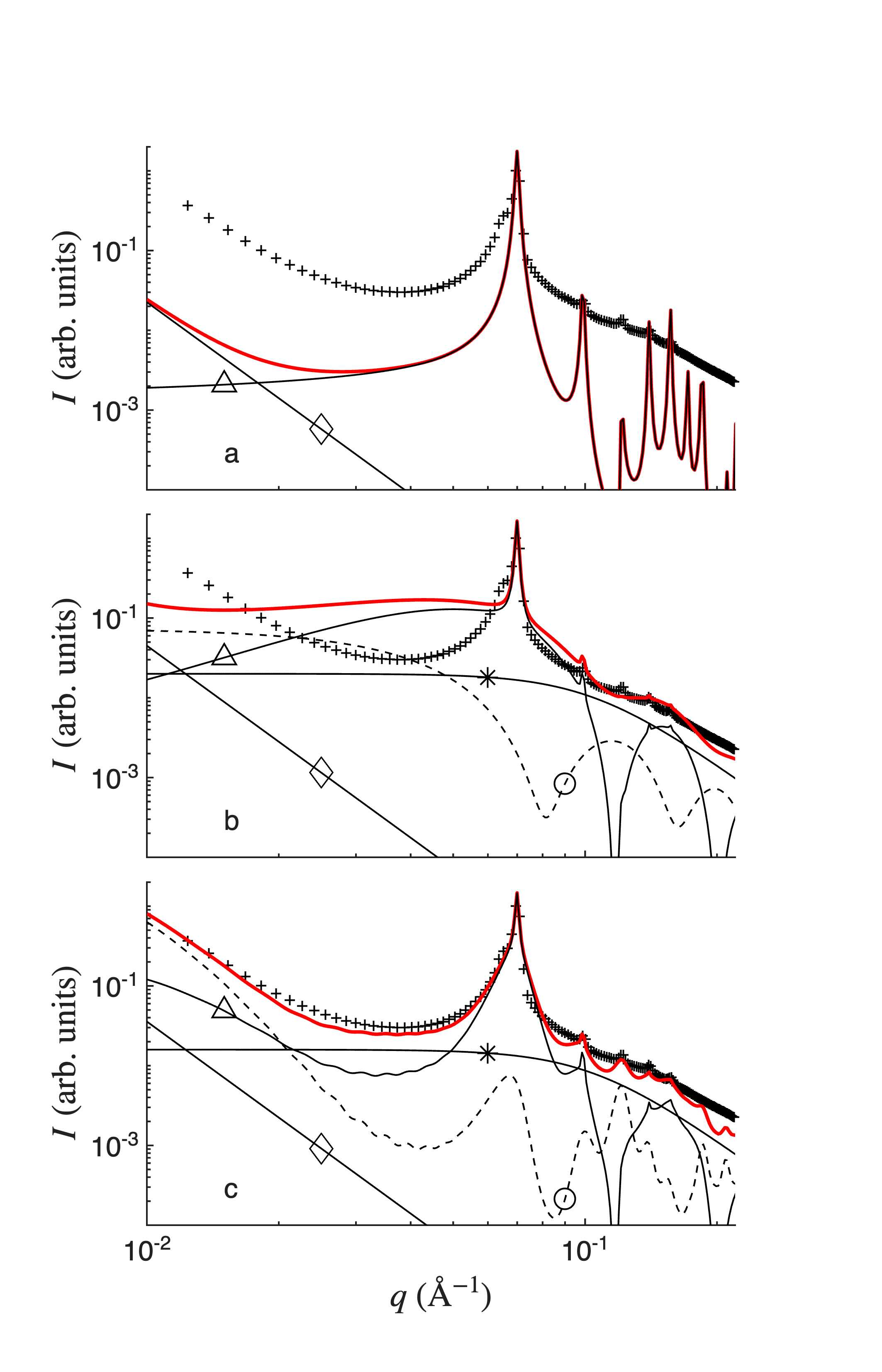}
\caption{Analysis of the SAXS of SBA-16 with increasingly sophisticated structural models. (a): ideal network of monodispersed mesopores in a finite grain (parameters $R_m$, $a$, $L_c$ and $L_g$) ; (b) : same as (a), with lattice deformation (Debye-Waller), mesopore polydispersity, and wall microporosity (additional parameters $\sigma_R$, $\sigma_a$, $\phi_\mu$ and $l_\mu$);  (c): same as (b), with spatially-correlated lattice deformations and mesopore sizes (additional parameter $l_R$ and $l_a$). The data are shown as crosses and the model is the solid red line, with contributions from the mesopores $\langle F^2_m(q)\rangle_0 \tilde Z_g(q)$ ($\triangle$), the grain ($\diamond$), the micropores ($*$), and the size polydispersity ($\circ$).}
\label{fig:SBA16_SAXSfit}
\end{figure}

The same type of analysis is applied to SBA-16 in Fig. \ref{fig:SBA16_SAXSfit}. For that figure, the mesopore radius is taken to be $R_m=38$ \AA \ which is slightly smaller than the equilibrium Brokehof-de-Boer value, and a BCC lattice is assumed with $a = 127$ \AA. As already anticipated in Fig. \ref{fig:SAXS_model_0}, the width of the scattering peak and the Porod scattering by the grain as a whole cannot be explained by a single grain size. Accordingly, we introduce a crystallite size $L_c$ in the model, and we assume that SBA-16 crystallites are agglomerated into possibly much larger polycrystalline grains with size $L_g$. The grain form-factor and all the volumes that enter Eq. (\ref{eq:I_final_3D}) are calculated from $L_g$, and the structure factor $\tilde Z_g(q)$ is calculated by replacing $L_g$ by $L_c$. The values assumed in Fig. \ref{fig:SBA16_SAXSfit}a are $L_g = 50000$ \AA, and $L_c = 2000$ \AA. The value of $L_g$ is somewhat arbitrary, and it was chosen to lead to a Porod scattering by the grain much smaller than the experimental scattering.

In Fig. \ref{fig:SBA16_SAXSfit}b, elements of disorder were added to the model. This includes Debye-Waller distortion of the mesopore lattice with $\sigma_a/a = 0.1$ and mesopore size distribution with $\sigma_R/R_m = 0.1$. Microporosity of the mesopore wall is also included with the values $\phi_\mu = 0.12$ and $d_\mu = 15$ \AA, which values are obtained from nitrogen sorption. This leads to a situation qualitatively similar to that of SBA-15, where the overall magnitude of the scattering at high-$q$ is correctly captured but the higher order peaks are smeared out. An unrealistically strong background is also predicted at low $q$, resulting mostly from the Debye-Waller distortion of the lattice. The width of the first scattering peak is also severely underestimated.

Most discrepancies between the calculated intensities and the experimental values disappear when spatial correlations are introduced in the mesopore size distribution and in the random displacements of the mesopores. The values in Fig. \ref{fig:SBA16_SAXSfit}c are obtained with $\xi_a = \xi_R = 100 \times a$ to induce positive correlations, and correlation range $l_a = l_R = 1.5 \times a$. 

It is noteworthy that the calculated scattering pattern of SBA-16 satisfactorily reproduces the complicated shape of the first scattering peak, with a broad asymmetric hump on its left side (see Fig. \ref{fig:SAXS_data} and Fig. \ref{fig:SBA16_SAXSfit}c). This peak is quite different from the ones that could be reproduced with empirical models likes the Voigt profiles \cite{Forster:2005}. It is therefore interesting to consider the contributions to the peak shape, and their structural significance. The big picture is the view from Fig. \ref{fig:Z_2D}, where each peak is seen to be a copy of the scattering pattern of the entire grain. Because of the large size of the grain, it is mostly the Porod scattering of the grain that is visible in the peaks, and this converts to a Lorentzian shape in powder scattering patterns. The actual shape of the grain may play a role very close to the maximum of the peak, but this beyond the resolution of most instruments. In that respect, our assumption of a grain with exponential covariogram in Eq. (\ref{eq:Kg_exp}) is not restrictive.

If it weren't for spatial correlations in the mesopore sizes (Fig. \ref{fig:polydispersed_correlated}) or in the mesopore displacements (Fig. \ref{fig:lattice_distortion}), the peaks shapes in the final scattering patterns would also be Lorentzian. In particular the classical Debye-Waller type of lattice distortion modifies the intensities of the peaks, but neither their shape nor their width. In the case of correlated displacements, however, there is an additional contribution to the structure factor that modifies both the shape and the width of the peaks (see Fig. \ref{fig:Z_lattice_distortion}b). The same holds for spatial correlations of mesopore sizes, which leads to an additional background that enhances and distorts the scattering peaks (see Fig. \ref{fig:I_polydispersity}). That it is the spatial correlations that modify the shape of the scattering peaks and not the disorder per se if particularly clear when comparing Fig. \ref{fig:SBA16_SAXSfit}a to Fig. \ref{fig:SBA16_SAXSfit}b, and Fig. \ref{fig:SBA16_SAXSfit}b to Fig. \ref{fig:SBA16_SAXSfit}c.

\section{Conclusion}

We have developed a comprehensive model for the small-angle scattering of ordered mesoporous materials, which accounts for the hierarchical structure of the materials comprising micropores, mesopores, and the large-scale grain structure, as well as for the mesopore size polydispersity and lattice deformation. The approach is rigorously deductive, and follows systematically from the expression of the scattering cross-section as the Fourier transform of a correlation function. This enables us to avoid any form of empiricism, neither for the continuous background scattering nor for the scattering peaks.

In addition to making explicit the various assumptions that implicitly underly many existing models, our deductive approach also offers ways to capture the scattering signature of statistical structures that are generally overlooked. For example, classical models usually assume that the sizes of mesopores are spatially uncorrelated. Here we considered the possibility of spatial correlations, whereby larger mesopores would be statistically surrounded by smaller ones, or whereby mesopores with different sizes would be spatially segretated. The same situation arises with lattice deformations, where the classical Debye-Waller disorder assumes that the random displacements of mesopores are independent from one lattice point to the next. We considered the possibility of spatially correlated displacements, which capture lattice distortions that locally preserve the crystalline order. 

From a scattering perspective, spatially-correlated disorder blurs the mental limit between diffraction peaks and background scattering. In particular, we showed in Fig. \ref{fig:I_polydispersity} that spatially correlated sizes can bring back to life a peak that was extinct because it fell on a node of the mesopore scattering amplitude. The same holds for correlated mesopore displacements in Fig. \ref{fig:Z_lattice_distortion}, which can enhance scattering features that were blurred out by a Debye-Waller type of disorder. The resulting undulations of the scattered intensities locally reduce the scattering background, and locally add up to the scattering peaks themselves, endowing them with broad, deformed, and occasionally asymmetric shapes.

Importantly, these effects are present in the experimental scattering patterns of SBA-15 and SBA-16 ordered mesoporous silica. When using structural information obtained from independent nitrogen sorption characterization, and ignoring spatial correlation effects, the calculated scattering patterns do not match the data. The low-$q$ scattering is strongly overestimated and the higher-order experimental peaks are unaccounted for. These discrepancies vanish when spatially-correlated deformations and mesopore sizes are considered. The strikingly asymmetric shape of the [110] peak of SBA-16 is also nicely accounted for.

In addition to the satisfaction of pinning down experimental scattering features to their nanometer-scale structural origin, the present work also has practical ramifications. In particular, recent work has suggested that the conditions for capillary condensation and evaporation in mesopores depends not only on their individual sizes, but also on how pores with different sizes are connected to each other \cite{Kikkinides:2022,Sollner:2024}. Our work offers the prospect of using small-angle scattering to characterize mesopore connectivity. Spatial correlations over distances larger than individual mesopores may also play a role in the scattering of OMM partially saturated with liquids or adsorbates. The present work paves the way also to the quantitative analysis of in-situ small-angle scattering data measured on this type of systems.


\begin{acknowledgements}
The authors are grateful to Mr. Artium Belet (University of Li\`ege) for providing the SBA-15 sample, to Dr. Martin Rosenthal (BM26, European Synchrotron Radiation Facility) for his assistance with the SAXS experiments, and to Dr. Bryan Carré and Dr. Philippe Compère (University of Liège) for their assistance with electron microscopy.

This research was supported by the Funds for Scientific Research (F.R.S.-FNRS, Belgium) through a Senior Research Associate position to C.J.G. and through grant PDR T.0100.22, as well as by the University of Li\`ege (Fonds Sp\'eciaux pour la Recherche FSR) and by the Fonds de Bay.
\end{acknowledgements}

\appendix

\section{Scattering by two-dimensional structures}
\label{sec:2D}

For two-dimensional structures, the general relation between the correlation function $C_b(r)$ and the scattered intensity is
\begin{equation} \label{eq:Fourier_isotropic_2D}
I^{(2D)}(q) = \int_0^\infty  J_0(q r) C_b(r) 2 \pi r \textrm{d}r
\end{equation}
where $J_0(x)$ is the Bessel function of the first kind of order 0, which appears here as the in-plane rotational average of $\exp[-i \mathbf{q} \cdot \mathbf{r}]$. This replaces the cardinal-sine function in Eq. (\ref{eq:Fourier_isotropic}).

For the two-dimensional cross section of an anisotropic grain, the small-$r$ expansion in Eq. (\ref{eq:Kg_small_r}) is replaced by \cite{Serra:1982,Torquato:2002}
\begin{equation} \label{eq:Kg_small_r_2D}
K_{2g}(r) \simeq \langle V_{2g} \rangle  - \frac{\langle A_{2g} \rangle }{\pi} r + \ldots
\end{equation}
where $\langle V_{2g} \rangle $ and $\langle A_{2g} \rangle $ are the average surface area and perimeter of the cross-section. Note that we keep the notations $V$ and $A$ because these quantities play the same role as the volume and area in the 3D case, and we use the subscript $2g$ as a reminder that they refer to two-dimensional grains. In particular, the average chord length of the 2D section is calculated as $L_{g} = \pi \langle V_{2g} \rangle/\langle A_{2g} \rangle$. Evaluating the 2D Fourier transform of the universal small-$r$ behavior of $K_{2g}(r)$ in Eq. (\ref{eq:Kg_small_r_2D}) provides the following universal large-$q$ behavior of the two-dimensional form factor
\begin{equation} \label{eq:Pg_Porod_2D}
P_{2g}(q) \simeq  \frac{1}{\langle V^2_{2g}\rangle} \ \frac{2 \langle A_{2g} \rangle}{q^3} + \ldots
\end{equation}
which replaces the 3D Porod scattering from Eq. (\ref{eq:Pg_Porod}).

In the particular case of a 2D grain with exponential covariogram, $K_{2g}(r) = \langle V_{2g} \rangle \exp[-r/L_g]$, the two-dimensional Fourier transform of $K_g(r)$ through Eq. (\ref{eq:Fourier_isotropic_2D}) provides the following normalized form factor
\begin{equation} \label{eq:Pg_2D}
P_{2g}(q)=\left[1+(q L_g)^2\right]^{-3/2}
\end{equation}
which differs from Eq. (\ref{eq:Pg_3D}) through the exponent $3/2$. The average surface area and perimeter of the cross-section are expressed in terms of $L_g$ as follows
\begin{equation} \label{eq:Vg_2D}
\langle V_{2g} \rangle = \frac{4 L_g^2}{\pi}  \quad ,  \quad \langle A_{2g} \rangle = 4 L_g \quad \textrm{and} \quad \langle V^2_{2g} \rangle = 8 L_g^4
\end{equation} 
which relations are fully motivated in Appendix \ref{sec:Poisson_polyhedra}. Note how these values ensure that Eq. (\ref{eq:Pg_2D}) satisfies the two-dimensional Porod scattering in Eq. (\ref{eq:Pg_Porod_2D}), as they should.

The 2D equivalent of a powder scattering pattern corresponds to the axial averaging sketched in Fig. \ref{fig:Z_2D_avg}b. It is calculated in a similar way to the 3D rotational averaging, with only minor modifications. In particular, the structure factor $Z^{+}_g(q)$ is calculated from the 2D equivalent of Eq. (\ref{eq:Zg_0}), which leads to 
\begin{equation} \label{eq:Zg_avg_2D}
Z^{+}_{2g}(q) = \frac{1}{\langle V_{2g} \rangle } \sum_n K_g(\mathbf{r}_n) J_0(q |\mathbf{r}_n|) 
\end{equation}
where the sum is now on the nodes of the 2D lattice. The so-calculated values are plotted in Fig. \ref{fig:Zg_model_0}b for the hexagonal lattice.

For subtracting the contribution of the central peak from $Z_{2g}^{+}(q)$ and obtaining the structure factor $Z_{2g}(q)$, the 3D procedure from Eq. (\ref{eq:Zg}) is adapted to 2D as follows
\begin{equation} \label{eq:Zg_2D}
Z_{2g}(q) = \frac{\langle V^2_{2g} \rangle }{v_2 \langle V_{2g} \rangle} \sum_{[hk] \neq 0} m_{hk} \  \Lambda_{2g}\left( q , q_{hk}\right)
\end{equation}
where $v_2$ is the area of the 2D unit cell, and $\Lambda_{2g}(q,q_{hk})$ is the average value of $P_{2g}(\mathbf{q} - \mathbf{q}_{hk})$ over a circle with radius $q$ (see Fig. \ref{fig:Z_2D}). In the particular case where the grain has an exponential covariogram, the exact value is calculated in Appendix \ref{sec:peak_shape} and takes the value
\begin{equation} 
\Lambda_{2g}(q,q_{hk}) =  \ \frac{ 1 }{\left[ 1 + (q L_g)^2 + (q_{hk} L_g)^2 \right]^{3/2}} \times  F\left[ \frac{2 (q_{hk} L_g) (q L_g)}{1 + (q L_g)^2 + (q_{hk} L_g)^2 } \right]
\end{equation}
where the function $F[x]$ is defined in Eq. (\ref{eq:F}). In the limit of large $q_{hk} L_g$, that is for either large grains or large scattering order, this is well approximated by the following Lorentzian
\begin{equation}
\Lambda_{2g}(q,q_{hk}) \simeq \frac{1}{\pi q_{hk} L_g} \frac{1}{1 + (q-q_{hk})^2 L_g^2}
\end{equation}
The so-calculated values of $Z_{2g}(q)$ are plotted in Fig. \ref{fig:Zg_model_0}b for a hexagonal lattice, and are seen to accurately capture the exact values from Eq. (\ref{eq:Zg_avg_2D}).

The rotationally-averaged structure factor $Z_{2g}(q)$ is relevant to the in-plane scattering shown in Fig. \ref{fig:Z_2D_avg}b, which we refer hereafter to as $I^{(2D)}(q_{xy})$. Two effects still have to be accounted for to evaluate the powder scattering pattern. First, the grain is not strictly two-dimensional but it has extension $H$ in the direction orthogonal to the plane. This boils down to multiplying $I^{(2D}(q_{xy})$ by $H^2$. Second, one has to spread the values of $I^{(2D)}(q_{xy})$ over the entire sphere in reciprocal space to account for the random orientation of the grains. This results in the following correction \cite{Gommes:2016}
\begin{equation} \label{eq:I_alpha}
I (q) = \alpha \times H^2 \times \frac{1}{2qH} \times I^{(2D)}(q_{xy} = q) 
\end{equation}
where the ratio $1/(2qH)$ is obtained as $(2\pi q \times 1/H)/(4 \pi q^2)$, {\it i.e.} as the the fraction of the sphere surface that intersects the $1/H$-thin layer. In reality, the scattering is not necessarily uniform across the $1/H$-thin layer, and the yet-to-be-determined dimensionless factor $\alpha$ was introduced to possibly correct for these effects.

A convenient way to determine the value of $\alpha$ consists imposing that Eq. (\ref{eq:I_alpha}) correctly converts the asymptotic Porod scattering of the 2D grain cross section $\langle V^2_{2g} \rangle P_{2g}(q) \simeq 2 \langle A_{2g} \rangle q^{-3}$ to that of the actual Porod scattering of the 3D grain $\langle V^2_{g} \rangle P_{g}(q) \simeq 2 \pi \langle A_{g} \rangle q^{-4}$. Noting that the area of the grain is related to the perimeter of its cross-section through $\langle A_g \rangle = H \times \langle A_{2g} \rangle$, one finds that the correct value if $\alpha = 2 \pi$. The same numerical value can also be obtained on different grounds, based on consideration of the total integrated intensity \cite{Gommes:2016}.

Another difference between 3D and 2D models concern the possible analytical form of the correlation function $\Gamma(r)$, used to capture correlated mesopore sizes or lattice deformations. The specific analytical form in Eq. (\ref{eq:Gamma_r}) is realizable in both 3D and 2D, and is therefore suitable also for 2D structures. However, the function in Eq. (\ref{eq:Gamma_r}) might be restrictive in 2D because it does not allow negative correlations smaller than $\Gamma \simeq -0.2172$, which is the smallest possible value for an isotropic three-dimensional random field. In 2D, the following function is also realizable and it may offer more flexibility 
\begin{equation} \label{eq:Gamma_r_2D}
\Gamma(r) = \frac{J_0(r/\xi) }{\cosh(r/ l)}
\end{equation}
It enables one to reach anti-correlations as small as $\Gamma \simeq -0.4028$, which is the smallest possible value for an isotropic two-dimensional random field \cite{Lantuejoul:2002}. In the case of positive correlations, that is for $\xi \gg l$, Eq. (\ref{eq:Gamma_r}) and Eq. (\ref{eq:Gamma_r_2D}) are indistinguishable.

\section{Exponential covariogram}
\label{sec:Poisson_polyhedra}

Assuming a grain with exponential covariogram $K_g(r) = \langle V_g \rangle \exp[-r/L_g]$ is merely a mathematical convenience, because only the values of $K_g(r)$ for small $r$ are relevant to small-angle scattering. In order to avoid any inconsistency, however, it is useful to consider here a specific grain shape that has that property.

\begin{figure}
\centering
\includegraphics[width=5cm]{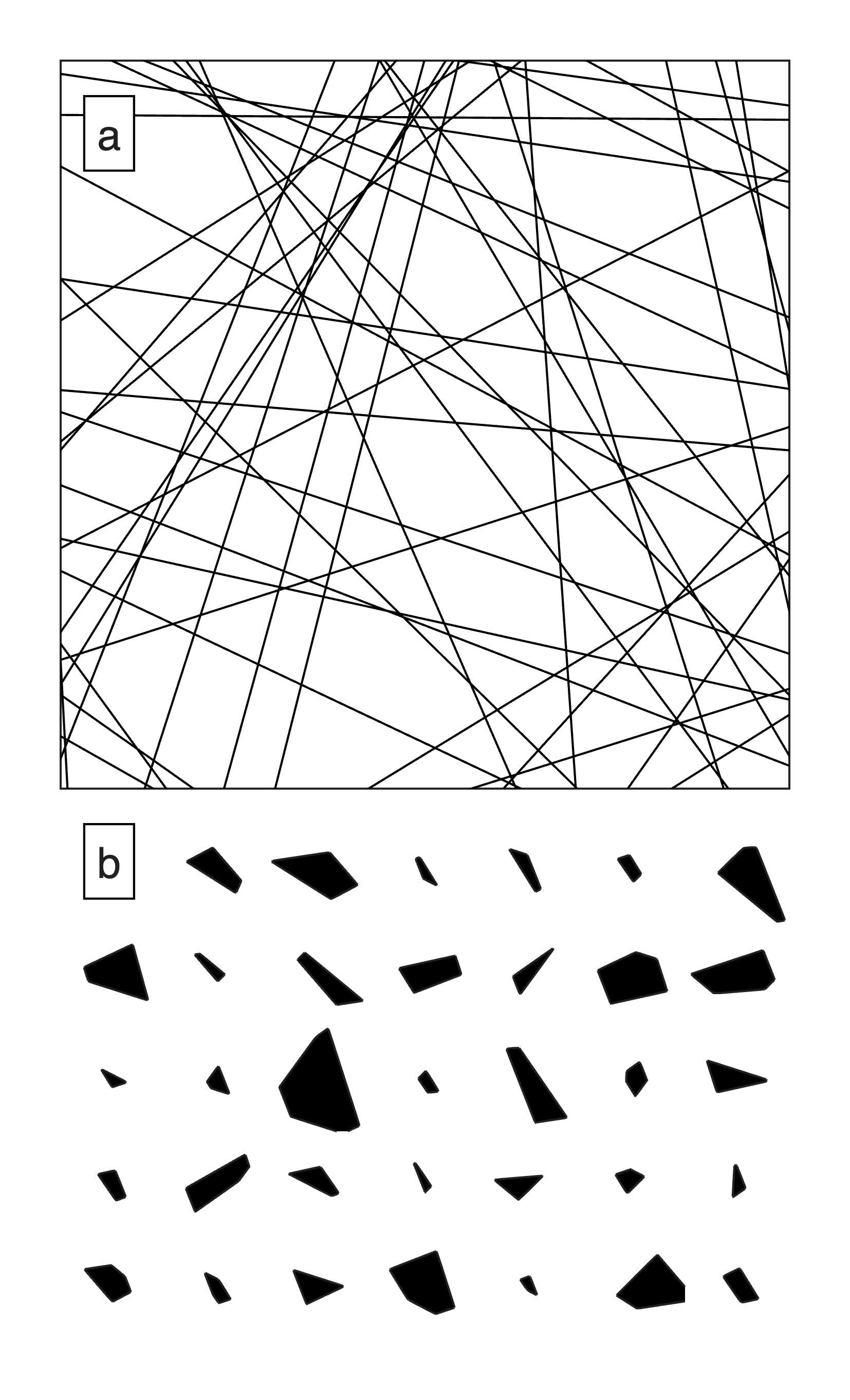}
\caption{Poisson polygons as an example of a geometrical shape with exponential covariogram. A Poisson tessellation is first created by cutting the plane with randomly oriented and positioned lines (a), and each so-obtained cell is a realization of a Poisson polyhedron (b). }
\label{fig:Poisson}
\end{figure}

In principle, one can imagine several grain shapes with exponential covariogram. For example, Eq. (\ref{eq:Kg_exp}) could be realized from a collection of polydispersed spherical grains, with an ad-hoc size distribution. This would, however, be mathematically cumbersome because different size distributions would be needed in 2D and 3D. A more practical choice consists in assuming that the grains are Poisson polyhedra (in 3D), or Poisson polygons (in 2D) \cite{Serra:1982,Lantuejoul:2002,Gommes:2020}. 

Poisson polygons are constructed by generating first Poisson lines in the plane with overall density $\lambda$ (Fig. \ref{fig:Poisson}a). This creates a tessellation, whereby space is decomposed into disconnected and convex cells. By definition, each cell of this tessellation is a Poisson polygon (Fig. \ref{fig:Poisson}b). The only parameter of the model is the density $\lambda$, defined as the average number of intersection per unit length of any line drawn across the tessellation. Dimensionally, $\lambda$ is an inverse length, and the size of polygons scales with $1/\lambda$. The construction generalizes to 3D, in which case the cells of the tessellation are Poisson polyhedra.

Many statistical properties of Poisson polyhedra are well-known in arbitrary dimension \cite{Miles:1964,Matheron:1974,Larmier:2018}. In particular, for both 2D and 3D, their covariogram is exponential, namely 
\begin{eqnarray} \label{eq:K_Poisson}
K_g(r) = \left\{
\begin{array}{lc}
\langle V \rangle  \exp[-\lambda r] & \textrm{in 3D} \cr
\langle V_2 \rangle  \exp[-\lambda r] & \textrm{in 2D} \cr
\end{array}
\right.
\end{eqnarray}
which enables one to identify the characteristic length $L_g = 1/\lambda$. We use the same notations as in Appendix \ref{sec:2D}, where $V$ is the volume of a three-dimensional object and $A$ is its outer area; $V_2$ is the area of a two-dimensional object and $A_2$ is its perimeter. In 3D, the average volume and the outer area of Poisson polyhedra are 
\begin{equation}
\langle V \rangle = \frac{6}{\pi \lambda^3} \quad \textrm{and} \quad \langle A \rangle = \frac{24}{\pi \lambda^2}
\end{equation}
In 2D, the average area and perimeter of Poisson polygons are 
\begin{equation}
\langle V_2 \rangle = \frac{4}{\pi \lambda^2} \quad \textrm{and} \quad \langle A_2 \rangle = \frac{4}{\lambda}
\end{equation}
Integrating the covariograms through Eq. (\ref{eq:Vg2_integral}) provides the following second moments of the volume distributions
\begin{equation}
\langle V^2 \rangle = \frac{48}{\lambda^6} 
\end{equation}
for the volume of the 3D Poisson polyhedron, and
\begin{equation}
\langle V^2_2 \rangle = \frac{8}{\lambda^4} 
\end{equation}
for the surface of a 2D Poisson polygon. 

\section{Scattering peak shapes for small crystallites}
\label{sec:peak_shape}

\begin{figure}
\begin{center}
\includegraphics[width=5cm]{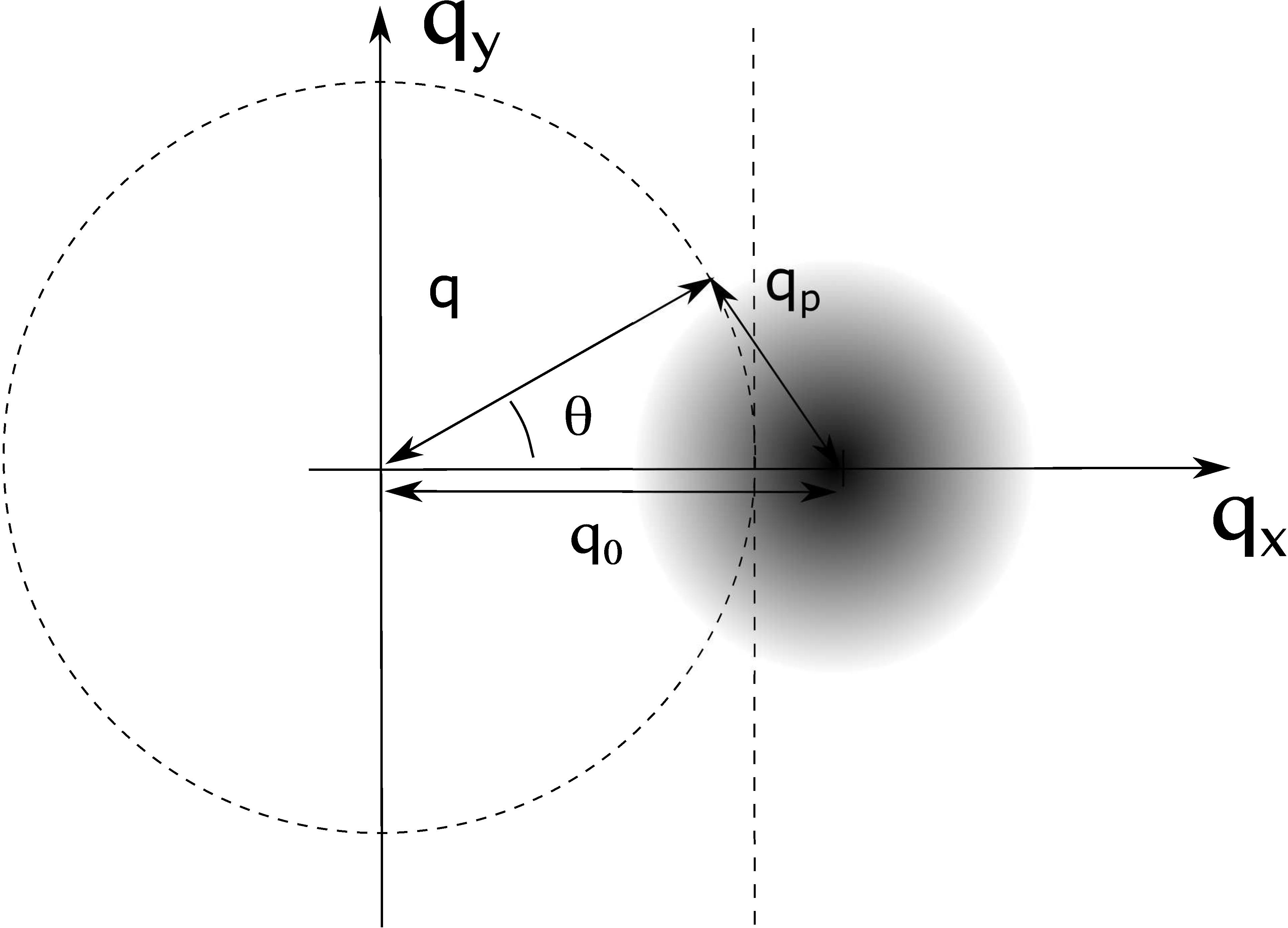}
\caption{Sketch of a scattering peak in reciprocal space and notations relevant to its integration. The gray area symbolizes one copy of the structure factor of the grain $P_g(\mathbf{q})$ centered on $q_x= q_0$ (see Fig. \ref{fig:Z_2D}). In the case of a 3D lattice, the scattering is symmetric around axis $q_x$.}
\label{fig:sketch_integration}
\end{center}
\end{figure}

To evaluate the structure factor $Z_g(q)$, one has to evaluate the function $\Lambda_g(q,q_0)$ defined as the average value of $P_g(\mathbf{q}-\mathbf{q}_0)$ over a sphere with radius $q$ in reciprocal space. The situation is sketched in Fig. \ref{fig:sketch_integration}, where the gray area symbolizes one of the replicas of the grain form factor centered on $q_x= q_0$. For the purpose of integrating over a sphere in reciprocal space spherical coordinates are used, where the radial position to the origin is $q$ and the angle to the axis $q_x$ is $\theta$. In the situation of Fig. \ref{fig:sketch_integration}, the intensity depends only on the distance $q_p$ to the centre of the peak, which is calculated as
\begin{equation}
q_p^2 = q^2 + q_0^2 - 2 q q_0 \cos(\theta)
\end{equation}
Assuming that the grains have the exponential covariogram in Eq. (\ref{eq:Kg_exp}), the intensity profile around each peak is the following
\begin{equation} \label{eq:L_Lorentz}
P_g(q_p) = \left[ 1 + (q_p L_g)^2 \right]^{-\alpha}
\end{equation}
where $\alpha = 2$ in 3D, and $\alpha = 3/2$ in 2D. 

\begin{figure}
\centering
\includegraphics[width=7cm]{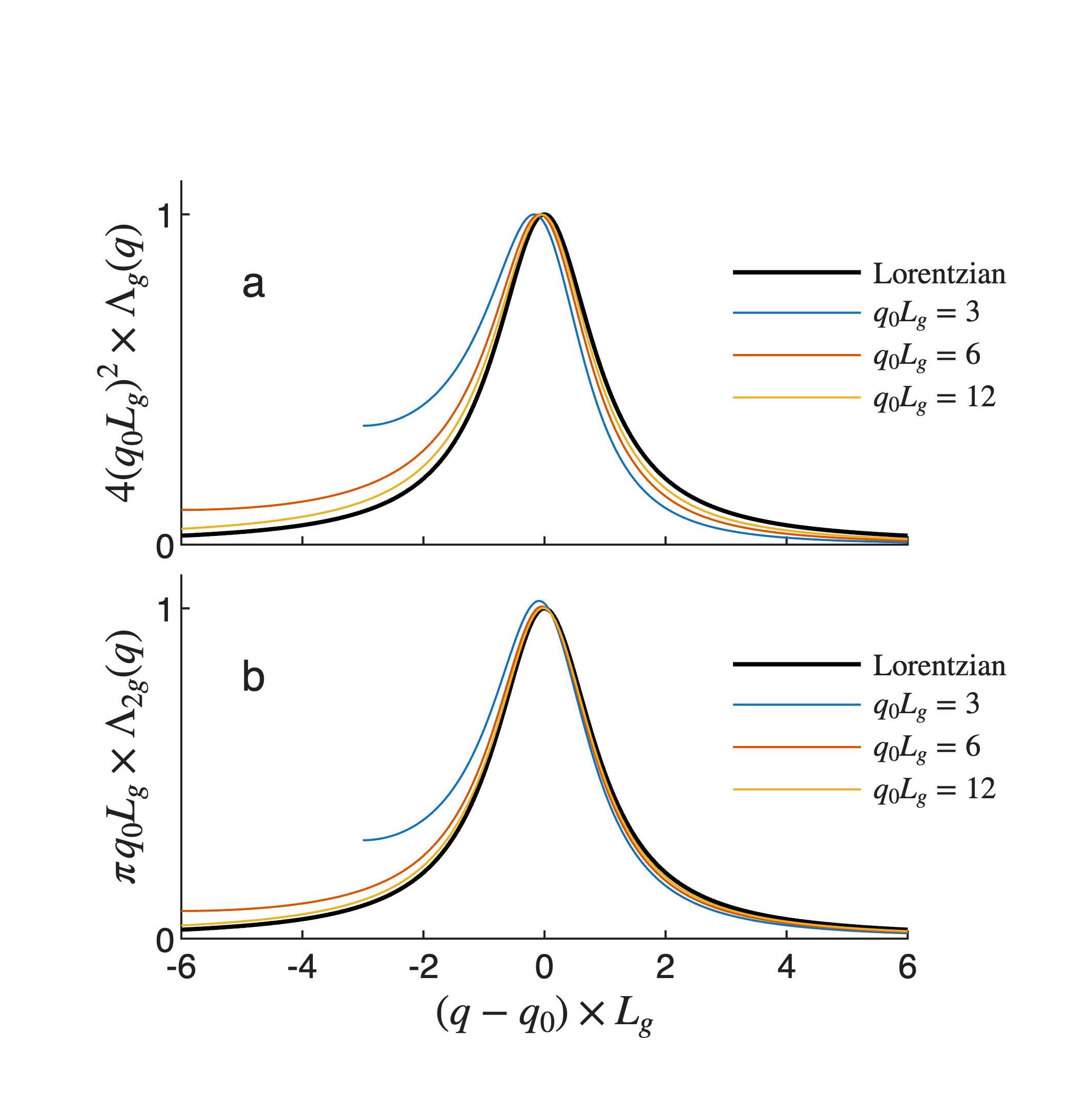}
\caption{Shape of the scattering peaks in the case of crystallites with finite sizes, for 3D (a) and 2D (b) lattices.}
\label{fig:peak_distorted}
\end{figure}

In 3D, the function $\Lambda_g(q,q_0)$ is defined as
\begin{equation} \label{eq:I_average_3D}
\Lambda_g(q,q_0) = \frac{1}{4 \pi q^2} \int_{0}^{+\pi} 2 \pi q^2 \sin(\theta) \textrm{d}\theta \ P_g\left( \sqrt{q^2 + q_0^2 - 2 q q_0 \cos(\theta)} \right)
\end{equation}
where the integral is over the surface of the sphere with radius $q$, and $4\pi q^2$ is its area. Using the form factor in Eq. (\ref{eq:L_Lorentz}) with $\alpha = 2$, this results in
\begin{equation} \label{eq:peak_3D}
\Lambda_g(q,q_0) =  \frac{1}{\left[ 1 + (qL_g)^2 + (q_0L_g)^2 \right]^2 - 4 (qL_g)^2 (q_0 L_g)^2 }
\end{equation}
This peak shape is plotted in Fig. \ref{fig:peak_distorted}a in the form of $4 (q_0 L_g)^2 \times \Lambda_g(q,q_0)$ for various values of $q_0 L_g$. For values of $q_0 L_g$ larger than about 10, the peak shape is extremely close to the Lorentzian, but significant distortions are observed at smaller $q_0 L_g$. In particular, the peaks are asymmetric towards small $q$, and for very small $q_0L_g$ the scattering maximum is even observed at $q$ slightly smaller than $q_0$.

In the case of a 2D lattice, the spherical average in Eq. (\ref{eq:I_average_3D}) is replaced by an average over a circle, namely
\begin{equation} \label{eq:I_average_2D}
\Lambda_{2g}(q) = \frac{1}{2\pi q} \int_{-\pi}^{+\pi} q \textrm{d}\theta \ P_g\left( \sqrt{q^2 + q_0^2 - 2 q q_0 \cos(\theta)} \right)
\end{equation}
where we use the notation $\Lambda_{2g}(q)$ to discriminate it from the 3D function $\Lambda_g(q)$. From Eq. (\ref{eq:L_Lorentz}) with $\alpha = 3/2$, the following peak shape is obtained
\begin{equation} \label{eq:peak_2D}
\Lambda_{2g}(q) =  \ \frac{ 1 }{\left[ 1 + (q L_g)^2 + (q_0 L_g)^2 \right]^{3/2}} \times  F\left[ \frac{2 (q_0 L_g) (q L_g)}{1 + (q L_g)^2 + (q_0 L_g)^2 } \right]
\end{equation}
where the function $F[x]$ is defined as
\begin{equation} \label{eq:F}
F[x] = \frac{1}{2 \pi} \int_{-\pi}^{+\pi} \frac{\textrm{d}\theta}{\left[ 1 - x \cos(\theta) \right]^{3/2}}
\end{equation}
which is well approximated by
\begin{equation}
F[x] \simeq 1 + \frac{15}{16} x^2 + \frac{2 \sqrt{2}}{\pi} \frac{x^4}{1-x^2}
\end{equation}
This approximation captures the exact asymptotic behaviors of $F[x]$ for $x \to 0$ and for $x \to 1$, and empirically interpolates them with an error smaller than 1 \%. The peak shape calculated from Eq. (\ref{eq:peak_2D}) is plotted in Fig. \ref{fig:peak_distorted}b as $\pi q_0 L_g \times \Lambda_{2g}(q,q_0)$ for various values of $q_0 L_g$, and it is qualitatively similar to the 3D case. In particular, the Lorentzian shape is also recovered for large values of $q_0 L_g$.

Note that the smallest values of $q_0 L_g $ discussed in the main text is $q_0 L_g \simeq 40$, corresponding to the first peak of SBA-16 in Fig. \ref{fig:SBA16_SAXSfit}. So the grain size per se is not expected to induce any significant distortion of the SAXS peaks, for any of the materials discussed in the paper.

\section{Generalized form factor $\langle F^2_m(q) \rangle_\Gamma$}
\label{sec:Mehler}

The generalized form factor $\langle F^2_m(q) \rangle_\Gamma$ is defined in Eq. (\ref{eq:generalized_formfactor}), where $f_\Gamma(R_1,R_2)$ is the bivariate size distribution with correlation coefficient $\Gamma$. This general definition particularizes to the form factor for $\Gamma=1$ and it reduces to $\langle F_m(q) \rangle^2$ for $\Gamma=0$.

We here consider the general form of $\langle F^2_m(q) \rangle_\Gamma$ for a bivariate Gaussian size distribution, with arbitrary correlation $\Gamma$. The density of the bivariate Gaussian is the following
\begin{align}
f_\Gamma(R_1,R_2) = \frac{1}{2 \pi \sigma_R^2 \sqrt{1-\Gamma^2}} \exp\Big\{ & - \frac{1}{2 (1- \Gamma^2) \sigma_R^2} \Big[ (R_1-R_m)^2 
 + (R_2 -R_m)^2  \cr
 & - 2 \Gamma (R_1-R_m)(R_2-R_m) \Big] \Big\}
\end{align}
from which $\langle F^2_m(q) \rangle_\Gamma$ can in principle be calculated through Eq. (\ref{eq:generalized_formfactor}) via a double numerical integration. In practice the calculation is simplified with Mehler's formula, which expresses the bivariate Gaussian distribution as the following expansion \cite{Feller:1971,Lantuejoul:2002,Gommes:2013}
\begin{equation} \label{eq:Mehler}
f_\Gamma(R_1,R_2) =  \sum_{n = 0}^\infty \frac{\Gamma^n}{n !} f(R_1) f(R_2)  H_n \left( \frac{R_1-R_m}{\sigma_R} \right) H_n \left( \frac{R_2-R_m}{\sigma_R}\right)
\end{equation}
where 
\begin{equation}
f(R) = \frac{1}{ \sqrt{2 \pi} \sigma_R} \exp\left\{ - \frac{(R-R_m)^2}{2 \sigma_R^2} \right\}
\end{equation}
is the univariate Gaussian distribution, and $H_n(x)$ is the probabilist's Hermite polynomial of order $n$, defined through the following recursion
\begin{equation}
H_{n+1}(x) = x H_{n}(x) - n H_{n-1}(x)
\end{equation}
starting with values $H_0(x)=1$ and $H_1(x) = x$. 


With Mehler's expression of the bivariate Gaussian distribution, the generalized form factor in Eq. (\ref{eq:generalized_formfactor}) can be written as the following series
\begin{equation} \label{eq:series}
\langle F_m^2(q) \rangle_\Gamma = \sum_{n = 0}^\infty \frac{\Gamma^n}{n !} \left[ \alpha_n(q) \right]^2
\end{equation}
with
\begin{equation}
\alpha_n(q) = \int F_m(q,R) f(R) H_n\left( \frac{R-R_m}{\sigma_R}\right)  ~ \textrm{d}R 
\end{equation}
For $\Gamma = 0$, the sum in Eq. (\ref{eq:series}) reduces to its first term with $n=0$, and $\alpha_0(q) = \langle F_m(q) \rangle$ as it should. 

This procedure can be generalized to arbitrary (non-Gaussian) bivariate size distributions if necessary. In that case, however, Mehler's formula in Eq. (\ref{eq:Mehler}) contains a double sum because Hermite's polynomials are orthogonal only with respect to a Gaussian weight function. This results in an expression of the generalized form factor in Eq. (\ref{eq:series}) that also contains a double sum. 

\begin{figure}
\centering
\includegraphics[width=8cm]{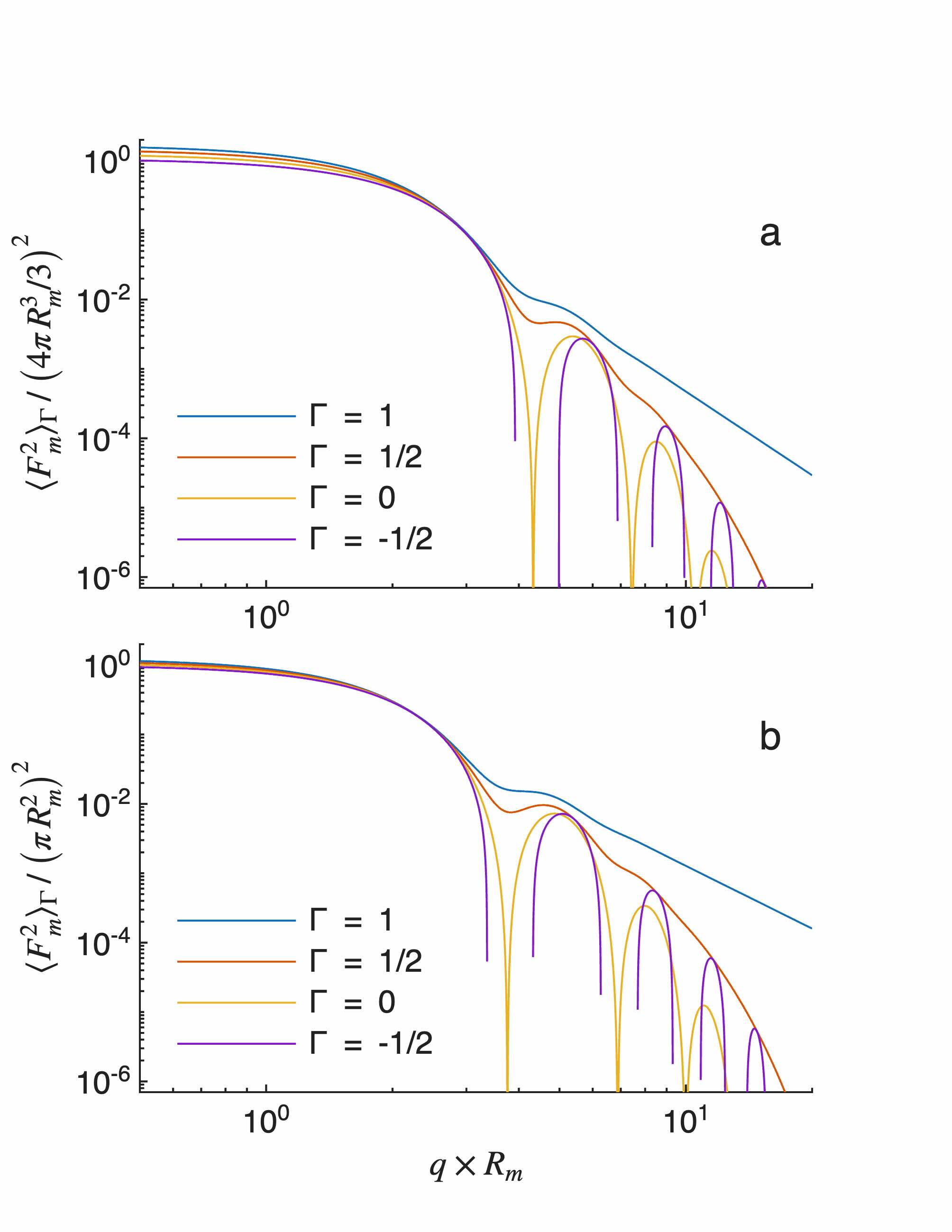}
\caption{Generalized form factors calculated from Eq. (\ref{eq:series}) with bivariate Gaussian size distribution with $\sigma_R/R_m = 0.2$ and various correlations $\Gamma$, for spheres (a) and cylinders (b). Note that $\langle F_m^2(q) \rangle_\Gamma$ takes alternatively positive and negative values for $\Gamma < 0$; only the positive lobes are shown on this logarithmic scale.}
\label{fig:generalized_formfactor}
\end{figure}

\bibliography{OMMSASnew}

\end{document}